\documentclass[acmsmall]{acmart}

\setcopyright{none}
\title{GNNs, Logics, and Query Languages Compared}

\author{Michael Benedikt}
\affiliation{%
  \institution{University of Oxford}
  \city{Oxford}
  \country{United Kingdom}
}
\email{michael.benedikt@cs.ox.ac.uk}

\author{Chia-Hsuan Lu}
\affiliation{%
  \institution{University of Oxford}
  \city{Oxford}
  \country{United Kingdom}
}
\email{chia-hsuan.lu@cs.ox.ac.uk}

\author{Tony Tan}
\affiliation{%
  \institution{University of Liverpool}
  \city{Liverpool}
  \country{United Kingdom}
}
\email{tonytan@liverpool.ac.uk}

\usepackage{macro}
\usepackage{mytikz}

\begin{document}

\begin{abstract}
This paper deals with characterizations of graph learning architectures, variations of aggregate-combine Graph Neural Networks -- for short, GNNs.
Each GNN is associated with a function whose input is a finite directed colored graph, and whose output is an assignment of nodes in the input
graph to Booleans or numbers. We refer to this as a \emph{node query} below and refer
to the inputs as simply \emph{graphs}.
Prior work \cite{ourtocl, mplang, mplangext} has provided effective translations between certain variations of GNN and declarative formalisms: either \emph{Presburger logics}, a logical formalism with quantifiers corresponding to linear inequalities between counts,  or $\mplang$,  a query language over graphs.
But for several important variants of GNNs the picture was not complete,  particularly those that use the standard $\relu$ function as activation.
In this work we provide new  characterizations of $\relu$ GNNs, using a new numerical logic, connected both to Presburger logic and $\mplang$. We use these characterizations to provide a more complete picture of  expressiveness and static analysis for Presburger logics, query languages, and GNNs, including new separation and decidability results.
\end{abstract}

\maketitle

\section{Introduction}

This paper deals with characterizations of graph learning architectures with declarative languages.
The architectures we consider are variations of aggregate-combine Graph Neural Networks -- for short, GNNs.
Each GNN is associated with a function whose input is 
a finite directed graph with nodes having a fixed set of colors  
-- going forward we abuse terminology by calling these \emph{graphs}. 
The output is an assignment of either Booleans or numerical values to nodes in the input
graph. We refer to such a function as a \emph{node query}.
GNNs are specified in layers, with each layer defining an \emph{embedding}: a mapping taking a graph as input and outputting an association of nodes in the input to real vectors of some dimension $\gnndim{\ell}$
that is fixed for each layer $\ell$.  
Each GNN layer involves an aggregation function, which takes an unbounded finite multiset of $d$-tuples of reals and returns a single tuple; and  a combination function, which takes a fixed set of $d$-tuples and returns a $d$-tuple. 

Following prior work \cite{barceloGNN,mplang,ourtocl} we focus on the case where the aggregation function is either \emph{local summation} over 
previous-layer vectors associated to the neighbors of a node,  
or \emph{global summation}, also summing previous-layer vectors but now over all vertices. The combination function is a neural network formed using a specified set of activation functions: e.g. the standard $\relu$ function, or its truncated version $\trrelu$.

As noted in many prior works, there are close connections between GNNs and other declarative formalisms that use aggregation, either coming from logic or coming from query languages.
\cite{ourtocl} gives an equivalence between certain GNNs and \emph{Presburger logic}, a logical formalism with quantifiers corresponding to linear inequalities between counts.  
An exact characterization is given for GNNs with $\trrelu$ activations, in terms of ``local Presburger logic'', where the counts are over neighbors.
For the standard $\relu$ activation, the most important case, characterization via logic has been open.
In \cite{ourtocl} lower and upper bounds on expressiveness are provided, in terms of \emph{multi-hop Presburger logics} where we can count the number of walks
of a given length from a node.
\cite{geerts2022expressiveness, mplang,mplangext}
map between GNNs and variations of $\mplang$ -- a numerical query language on graphs that is parameterized by a class of real-valued functions (activation functions).
Separations are proven between several variations of $\mplang$, along with mappings to GNNs. Together these provide a more fine-grained look at expressiveness of GNNs. Note that $\mplang$ was investigated only on undirected graphs, with only local aggregation. Further,  $\mplang$ and GNNs are already quite close syntactically -- they are both  parameterized by activation functions, and use summation as an operator.  In contrast, Presburger logics --- both those in prior works, and those introduced here --- have core syntax that is not specific to an activation function, and they are based on counting.  Roughly (and arguably), it is easier to compare between GNNs and $\mplang$ for a given set of activation functions,  but  logics give
a simpler expressivity benchmark for comparing many activation functions, and give a better basis for establishing properties like static analysis.
In this work we provide a more complete picture, dealing with expressiveness among GNNs, logics, and query languages, and also spelling out the consequences of mappings between languages for decidability. Specifically our contributions are:

\begin{compactitem}
\item We provide new declarative languages, fragments of \emph{multi-hop modal Presburger logic} that characterize GNNs -- and thus, via \cite{mplang}, characterize the query language
$\mplang$ over undirected graphs. Our results include GNNs that use the standard $\relu$ function as activation. Our characterizations apply to equivalence for numerical values (e.g. GNNs that perform embeddings of nodes) and for Boolean functions (GNNs used as node classifiers).
\item We establish relationships between multi-hop Presburger logics  and the ``hard-gating'' and ``skip connection'' ($\id$ activation) mechanisms introduced in \cite{geerts2022expressiveness, mplang}. Surprisingly, 
we show that these mechanisms have natural  correspondences at the level of logic. 
\item 
We exploit our mappings to logics to prove separations, mapping out a more complete picture of the expressiveness with previously-considered combination mechanisms.
That is, we separate at the level of logic, and via our translations we get separations between varieties of GNNs and (over undirected graphs) between flavors  of $\mplang$.
\item We use the expressiveness characterizations to show new static analysis results, positive and negative, on GNNs and query languages.
\end{compactitem}

\section{Preliminaries}

Let $\bbN$, $\bbNpos$, $\bbZ$, and $\bbQ$ be the sets of 
natural numbers, positive natural numbers, integers, and rational numbers, respectively.
For $p, q \in \bbZ$ with $p \le q$, $\intinterval{p}{q}$ is the set of integers between $p$ and $q$, 
including $p$ and $q$. When $p$ is $1$, we omit it and simply write $\intsinterval{q}$.

We first recall the definitions of several standard functions used throughout this paper.
\begin{definition}[$\relu$, truncated $\relu$ ($\trrelu$), unit step function ($\unit$), and identity ($\id$)] \label{def:act}
    We define the following functions from $\bbQ$ to $\bbQ$:
    $\relup{x} := \max(x, 0)$;
    $\trrelup{x} := \min(\max(x, 0), 1)$;
    $\unitp{x} := 1$ if $x \ge 0$ and $0$ otherwise;
    and $\idp{x} := x$.
\end{definition}

\begin{lemma} \label{lemma:act_equiv}
    We observe that the following equalities hold for every $a \in \bbQ$:
    \begin{inparaenum}
        \item
            $\relup{a} = \unitp{a} \cdot a$;
        \item
            $\trrelup{a} = \relup{a} - \relup{a - 1} = \relup{1 - \relup{1 - a}}$.
        \item
            $\idp{a} = \relup{a} - \relup{-a}$
    \end{inparaenum},
    where $\unit$ is the unit step function defined in Definition~\ref{def:act}.
\end{lemma}


We fix a vocabulary $\vocab$ consisting of unary predicates and a single binary predicate $E$.
We mainly consider \emph{finite structures} in this paper.
We use the terms ``$\vocab$-structure'' and ``$\vocab$-graph'' interchangeably.
More precisely, a $\vocab$-structure $\cG$ consists of a set of vertices $V$,
together with an interpretation $U^\cG \subseteq V$ for each unary predicate $U$ in $\vocab$
and an interpretation $E^\cG \subseteq V \times V$.
The former specifies the vertices satisfying $U$,
while the latter specifies the pairs of vertices satisfying $E$.
Equivalently, $\cG$ can be viewed as a vertex-labeled directed graph whose edges are given by $E^\cG$
and whose vertices are labeled by the unary predicates they satisfy.
A \emph{pointed structure} (or \emph{pointed graph}) is a pair $(\cG, v)$,
with $\cG$ a structure and $v$ a vertex of $\cG$.

\begin{definition}[$\dir$-neighbor] \label{def:neighbor}
    Let $(\cG, v)$ be a pointed structure.
    For $\dir \in \set{\modalself, \modalout, \modalinc, \modalglobal}$, 
    the $\dir$-neighbors of $v$,
    denoted by $\nbr{\dir}(v)$,
    are defined as follows:
    $\nbr{\modalself}(v) := \set{v}$;
    $\nbr{\modalout}(v)  := \setc{u \in V}{(v, u) \in E^\cG}$;
    $\nbr{\modalinc}(v)  := \setc{u \in V}{(u, v) \in E^\cG}$;
    $\nbr{\modalglobal}(v) := V$.
\end{definition}

\myparagraph{Multi-hop Modal Presburger Logics}

We introduce \emph{multi-hop modal Presburger quantifiers},
which generalize the Presburger quantifiers of~\cite{pres},
or more precisely, their modal variant introduced in~\cite{ourtocl}
by generalizing constraints on the number of neighbors of a vertex $v$ satisfying
certain properties to constraints on the number of \emph{walks starting from $v$} that satisfy certain properties.

\begin{definition}[Multi-hop Presburger modal quantifiers]\label{def:multi-hop-quantifier}
    A \emph{multi-hop Presburger modal quantifier} is an expression of the form
    \begin{equation*}
        P(x)
        \ :=\ 
        \sum_{t \in \intsinterval{k}}
        \lambda_t \cdot \#_{y_1, \ldots, y_{\ell_t}}
        \left[
            \epsilon^t_1(x, y_1)  \land \varphi^t_1(y_1) \land
            \bigwedge_{i \in \intinterval{2}{\ell_t}}
            \epsilon^t_i(y_{i - 1}, y_i) \land \varphi^t_i(y_i)
        \right]
        \ \ge\ \delta,
    \end{equation*}
    where $\lambda_t, \delta \in \bbZ$;
    each $\ell_t\in\bbNpos$;
    each $\epsilon^t_i(z, w) \in \set{E(z, w), E(w, z), \top}$;
    each $\varphi^t_i$ is either $\top$ or a formula with at most one free variable.

    We define the notion of free variable in the usual way, except that we declare that $P(x)$ above  has exactly one free variable, namely $x$.

    The semantics of multi-hop Presburger quantifiers are defined in the obvious way.
    We write $\cG \models P(v)$ if the following linear inequality holds:
    \begin{equation*}
        \sum_{t \in \intsinterval{k}}
        \lambda_t \cdot 
        \abs{
            \setc{
                (u_1, \ldots, u_{\ell_t}) \in V^{\ell_t}
            }{
                \cG \models
                \bigwedge_{i \in \intsinterval{\ell_t}}
                \epsilon^t_i(u_{i - 1}, u_i)   \land \varphi^t_i(u_i)
            }
        }
        \ \ge\ \delta,
    \end{equation*}
    where $u_0 := v$.
\end{definition}

\begin{definition}[One-sorted syntax of $\bgMMP$]\label{def:one-sort-syntax}
    The one-sorted syntax of \emph{multi-hop modal Presburger logic} ($\bgMMP$)
    is obtained by extending modal logic with incoming and global modalities,
    as well as multi-hop modal Presburger quantifiers.
\end{definition}

An alternative view of $\bgMMP$ uses a grammar with two types of syntactic objects:
\emph{terms}, which take in a pointed graph and return a number,
and \emph{formulas} that take in a pointed graph and return a Boolean.
\begin{definition}[Two-sorted syntax of $\bgMMP$]\label{def:bgMMP}
    The two-sorted syntax of $\bgMMP$ consists of two parts:
    \emph{terms} ($T$) and \emph{formulas} ($\varphi$).
    We define them simultaneously over a vocabulary $\vocab$.
    \begin{equation*}
        \begin{aligned}
            T
            \ ::=\ &
            c \mid 
            c \cdot T \mid
            T + T \mid 
            \atomterm{\dir}{\varphi} \concat T \\
            \varphi
            \ ::=\ &
            \top \mid
            U \mid
            \neg \varphi \mid
            \varphi \land \varphi \mid
            T \ge 0,
        \end{aligned}
    \end{equation*}
    where $c \in \bbQ$,  $\dir \in \set{\modalself, \modalout, \modalinc, \modalglobal}$,
    and $U$ is a unary predicate in the vocabulary $\vocab$.

    We also consider succinct representations of formulas and terms as \emph{finite directed acyclic graphs} (DAGs).
    Each node represents a syntactic constructor, and its outgoing edges point to its immediate subexpressions.
    Whenever the same subexpression occurs multiple times,
    we may represent all its occurrences by a single shared node.
    DAG representations have also been employed in previous logical characterizations of GNNs; see, e.g.,
    \cite{ijcai2024p391}.

    A term or formula is \emph{outgoing-only} -- or simply ``outgoing'' --  if none of its subterms use modality $\modalinc$;
    a term or formula is \emph{local} if none of its subterms use modality $\modalglobal$.
\end{definition}

\begin{remark}[Conventions for two-sorted $\bgMMP$]
    We write $\sum_{i \in \intsinterval{k}} T_i$ as an abbreviation for $T_1 + \cdots + T_k$.
    We also adopt the standard abbreviations for Boolean connectives.
    In particular,
    $\psi_1 \lor \psi_2$ abbreviates $\neg(\neg\psi_1 \land \neg\psi_2)$,
    and $\psi_1 \to \psi_2$ abbreviates $\neg\psi_1 \lor \psi_2$.

    We use the following abbreviations, where $T$ is a term and $\delta \in \bbQ$:
    \begin{inparaenum}
        \item
            $(T \ge \delta)$ abbreviates $(T + (-\delta) \ge 0)$;
        \item
            $(T = \delta)$ abbreviates $(T \ge \delta) \land ((-1) \cdot T \ge -\delta)$;
        \item
            $(T > \delta)$ abbreviates $(T \ge \delta) \land \neg(T = \delta)$.
    \end{inparaenum}
    We adopt analogous abbreviations for $\le$, $<$, and $\neq$.

    We also use the following abbreviations for the classical modal quantifiers,
    where $\varphi$ is a formula and $\dir$ is a modality:
    \begin{inparaenum}
        \item
            $\forall^\dir \varphi$ abbreviates $(\atomterm{\dir}{\varphi} \concat 1 = \atomterm{\dir}{\top} \concat 1)$;
        \item
            $\exists^\dir \varphi$ abbreviates $(\atomterm{\dir}{\varphi} \concat 1 > 0)$.
    \end{inparaenum}
\end{remark}

We define the \emph{size}, \emph{unit-cost size}, and \emph{modal depth} of $\bgMMP$ expressions.
The size and unit-cost size measure the number of distinct syntactic components,
while modal depth measures the maximum length of a walk described by a term.

\begin{definition}[Size, unit-cost size, and modal depth] \label{def:sizeunitcosthopmodaldepth}
    Let $\alpha$ be an $\bgMMP$ expression.
    The \emph{size} of $\alpha$, denoted by $\size{\alpha}$,
    is the total encoding length 
    including the binary encodings of all numerical constants and coefficients.
    If $\alpha$ is DAG-represented, it is the total encoding length of the DAG including the binary encodings of all numerical constants and coefficients.
    The \emph{unit-cost size} of $\alpha$, denoted by $\ucsize{\alpha}$,
    is the number of nodes in the representation of $\alpha$ (DAG, if relevant)
    treating each numerical constant and coefficient as a single node,
    regardless of its encoding length. 

    The \emph{modal depth} of $\alpha$, denoted by $\mdepth{\alpha}$,
    is defined recursively for expressions as follows.
    Truth constants, atomic formulas, and constant terms have modal depth $0$.
    Negation, tests, and constant multiplication preserve modal depth,
    while a conjunction or a summation takes the maximum of the modal depth of its operands.
    For a walk concatenation $\atomterm{\dir}{\varphi}\concat T$,
    the modal depth is the maximum of the modal depths of $\varphi$ and $T$,
    increased by $1$.
\end{definition}

The semantics for the two-sorted syntax of $\bgMMP$ is defined inductively through the \emph{interpretations} of terms and formulas.
Intuitively, the interpretation of a term at a vertex represents a weighted sum over multi-hop walks.
In particular, the interpretation of $\atomterm{\dir}{\varphi} \concat T$ at a vertex $v$
is the sum of the interpretations of $T$ at all $\dir$-neighbors of $v$ satisfying $\varphi$.
By nesting walk concatenations, terms can describe weighted sums over walks of arbitrary finite length,
with the possibility of imposing conditions on intermediate vertices.

\begin{definition}[Interpretation of $\bgMMP$]
    Let $(\cG, v)$ be a pointed structure.
    The \emph{interpretations} of expressions at $v$ in $\cG$
    are defined simultaneously by structural induction.

    The interpretation of a term $T$, denoted by $\interp{T}{\cG}{v}$,
    is a rational number defined as follows:
    \begin{inparaenum}[]
        \item \itemtitle{Constant term}
            $\interp{c}{\cG}{v} := c$;
        \item \itemtitle{Constant multiplication}
            $\interp{c \cdot T}{\cG}{v} := c \cdot \interp{T}{\cG}{v}$;
        \item \itemtitle{Summation}
            $\interp{T_1 + T_2}{\cG}{v} := \interp{T_1}{\cG}{v} + \interp{T_2}{\cG}{v}$;
        \item \itemtitle{Walk concatenation}
            $\interp{\atomterm{\dir}{\varphi} \concat T}{\cG}{v} := \sum_{u \in \nbr{\dir}(v)} \interp{\varphi}{\cG}{u} \cdot \interp{T}{\cG}{u}$.
    \end{inparaenum}

    The interpretation of a formula $\varphi$,
    denoted by $\interp{\varphi}{\cG}{v}$,
    is a Boolean defined as follows:
    \begin{inparaenum}[]
        \item \itemtitle{Truth constant}
            $\interp{\top}{\cG}{v} := 1$;
        \item \itemtitle{Atomic formula}
            $\interp{U}{\cG}{v} := 1$ if $v \in U^\cG$, and $0$ otherwise;
        \item \itemtitle{Negation}
            $\interp{\neg \psi}{\cG}{v} := 1 - \interp{\psi}{\cG}{v}$;
        \item \itemtitle{Conjunction}
            $\interp{\psi_1 \land \psi_2}{\cG}{v} := \interp{\psi_1}{\cG}{v} \cdot \interp{\psi_2}{\cG}{v}$;
        \item \itemtitle{Test}
            $\interp{T \ge 0}{\cG}{v} := \unitp{\interp{T}{\cG}{v}}$,
            where $\unit$ is the unit step function in Definition~\ref{def:act}.
    \end{inparaenum}

\end{definition}

\begin{definition}[Satisfaction and satisfiability of $\bgMMP$ formulas]
    Let $\varphi$ be an $\bgMMP$ formula and $(\cG, v)$ a pointed graph.
    We say that $(\cG, v)$ \emph{satisfies} $\varphi$,
    denoted by $(\cG, v) \models \varphi$,
    if $\interp{\varphi}{\cG}{v} = 1$.
    In this case, $(\cG, v)$ is called a \emph{model} of $\varphi$.
    We say that $\varphi$ is \emph{satisfiable}
    if there exists a pointed graph $(\cG, v)$ such that $(\cG, v) \models \varphi$.
\end{definition}

We can establish the expressive equivalence of the one-sorted and two-sorted syntaxes of $\bgMMP$. 
\begin{restatable}{lemma}{onetwoeq} \label{lemma:one_two_eq}
    Every one-sorted $\bgMMP$ formula has
    an expressively equivalent two-sorted $\bgMMP$ formula of polynomial size.
    Conversely, every two-sorted $\bgMMP$ formula has
    an expressively equivalent one-sorted $\bgMMP$ formula,
    possibly with an exponential increase in size.
\end{restatable}

The blow-up in the conversion will not impact our complexity results for static analysis, since there we will work directly over unnormalized
two-sorted expressions. But it will be useful in establishing separation results. 

We also show that, for every $\bgMMP$ expression,
a common denominator for the interpretation of all its subexpressions can be computed in polynomial time,
independently of the underlying pointed structure.
\begin{restatable}{lemma}{commondenominator}\label{lemma:common_denominator}
    For every two-sorted $\bgMMP$ expression $\alpha$,
    there exists $D_\alpha \in \bbNpos$, computable in time polynomial in $\size{\alpha}$,
    such that for every subexpression $\alpha'$ of $\alpha$ and every pointed structure $(\cG, v)$,
    it holds that $D_\alpha \cdot \interp{\alpha'}{\cG}{v}$ is an integer.
\end{restatable}

Although the two-sorted syntax of $\bgMMP$ allows a rich collection of term and formula constructions,
we show that it suffices to consider formulas in the following \emph{normal form}.
\begin{restatable}[Normal form of two-sorted $\bgMMP$ formula]{definition}{normalform} \label{def:normalform}
    We say that a two-sorted $\bgMMP$ formula is in normal form
    if every test in it has the form
    $\sum_{i \in \intsinterval{k}} \lambda_i \cdot T_i + \delta \ge 0$,
    where $\lambda_i, \delta \in \bbZ$ and
    each $T_i := \atomterm{\dir^i_1}{\varphi^i_1} \concat \cdots \concat \atomterm{\dir^i_{t_i}}{\varphi^i_{t_i}}$.
    Here, each $\varphi^i_j$ is a formula,
    and each $\dir^i_j$ is a modality.
\end{restatable}

\begin{restatable}{lemma}{normalmmp} \label{lemma:normal_mmp}
    \begin{inparaenum}
        \item
            Every two-sorted $\bgMMP$ formula has an expressively equivalent formula in normal form.
            If it is tree-represented, the resulting formula has polynomial size;
            for a DAG representation, the translation may incur an exponential blowup.
        \item
            Every two-sorted $\bgMMP$ formula has an expressively equivalent formula in normal form that does not use the $\modalself$ modality 
            possibly with an exponential increase in size.
    \end{inparaenum}
\end{restatable}
As with conversion from two-sorted to one-sorted, the size blow-up will not impact complexity results.

We next consider fragments of $\bgMMP$ obtained by restricting the use of walk concatenation.
Recall that the interpretation of a general walk concatenation $\atomterm{\dir}{\varphi} \concat T$
sums the interpretations of $T$ over all $\dir$-neighbors satisfying $\varphi$.
A natural restriction is to limit the conditions that can be imposed by $\varphi$.
We consider three  such restrictions:
\emph{basic walk concatenation}, where $T$ is the constant $1$;
\emph{simple walk concatenation}, where the condition formula $\varphi$ is always $\top$;
and \emph{correlated-filter walk concatenation},
where the condition formula $\varphi$ tests the non-negativity of $T$.

\begin{definition}[Basic, simple, correlated-filter walk concatenations and expressions] \label{def:fterm_and_sterm}
    \begin{inparaenum}[]
        \item \itemtitle{Basic walk concatenation}
            A walk concatenation is called \emph{basic}
            if it has the form $\atomterm{\dir}{\varphi} \concat 1$,
            where $\varphi$ is an arbitrary formula.
            We abbreviate this term as $\atomterm{\dir}{\varphi}$.
        \item \itemtitle{$\prefixS$-walk concatenation}
            A walk concatenation is called a \emph{simple walk concatenation}
            if it has the form $\atomterm{\dir}{\top} \concat T$.
        \item \itemtitle{$\prefixF$-walk concatenation}
            A walk concatenation is called a \emph{correlated filter walk concatenation}
            if it has the form $\atomterm{\dir}{T \ge 0} \concat T$.
            That is, a $\prefixF$-walk concatenation tests the non-negativity of the term being concatenated.
    \end{inparaenum}

    We call an expression \emph{basic} if every walk concatenation occurring in it is basic.
    It is an \emph{$\prefixS$-expression}
    if every walk concatenation occurring in it is either basic or an $\prefixS$-walk concatenation.
    Similarly,  an expression is a \emph{$\prefixF$-expression}
    if every walk concatenation occurring in it is basic, $\prefixS$-, or $\prefixF$-walk concatenation.
   Note that these three classes of expressions form a hierarchy.
\end{definition}

\begin{remark}[Interpretation of basic walk concatenation]
    The interpretation of a basic walk concatenation
    can be equivalently expressed as
    $\interp{\atomterm{\dir}{\varphi}}{\cG}{v}
    =
    \abs{
        \setc{u \in \nbr{\dir}(v)}{(\cG, u) \models \varphi}
    }$.
    That is, it counts the number of $\dir$-neighbors of $v$ that satisfy $\varphi$.
\end{remark}

\begin{definition}[$\onebgMMP$, $\bgSMMP$, and $\bgFMMP$ fragments]
    \begin{inparaenum}[]
    \item \itemtitle{$\onebgMMP$}
             \emph{One-hop modal Presburger logic}
            is the fragment 
            in which only basic expressions are allowed.
        \item \itemtitle{$\bgSMMP$}
            \emph{Simple multi-hop modal Presburger logic}
            is the fragment of $\bgMMP$ in which only $\prefixS$-expressions are allowed.
        \item \itemtitle{$\bgFMMP$}
            \emph{Correlated-filter multi-hop modal Presburger logic}
            is the fragment 
            in which only $\prefixF$-expressions are allowed.
    \end{inparaenum}
\end{definition}

\begin{definition}[Fragments of $\bgMMP$]\label{def:fragment_MMP}
    We use the prefixes $\cO$ and $\cL$ to denote the outgoing-only and local fragments of $\bgMMP$, respectively.
    The same convention applies to $\bgFMMP$, $\bgSMMP$, and $\onebgMMP$.
\end{definition}

\begin{remark}[One-hop fragment of $\bgMMP$] \label{remark:mp2_equiv}
    The logic $\MPtwo$ introduced in~\cite{ourtocl} is expressively equivalent to $\onebgMMP$ over Boolean semantics.
\end{remark}

\begin{example}[Examples of the language] \label{example:term}
    Let $\cG_0$ be the structure illustrated in Figure~\ref{fig:example}.
    Suppose that the vocabulary contains two unary predicates $R$ and $B$,
    representing red and blue, respectively,
    and that every vertex satisfies exactly one of them.
    Consider the following terms:
    \begin{equation*}
        T_1\ :=\ \atomterm{\modalout}{R},
        \quad
        T_2\ :=\ 2 \cdot \atomterm{\modalinc}{R} - 3 \cdot \atomterm{\modalout}{B},
        \quad\text{and}\quad
        T_3\ :=\ \atomterm{\modalglobal}{B},
    \end{equation*}
    All three terms contain only basic walk concatenations, so they are all in the most restrictive fragment $\onebgMMP$.
    The term $T_1$ is both local and outgoing-only.
    The term $T_2$ is local but not outgoing-only, since it uses $\modalinc$.
    Finally, $T_3$ is outgoing-only but not local, since it uses $\modalglobal$.

    The interpretation of $T_1$ at a vertex counts
    its outgoing red neighbors,
    while that of $T_2$ is a weighted sum of
    the numbers of incoming red neighbors and outgoing blue neighbors.
    We can evaluate the interpretation of $T_1$ and $T_2$ at $u_1$ and $u_2$ as follows.
    \begin{equation*}
        \begin{alignedat}{2}
            \interp{T_1}{\cG_0}{u_1}
            \ =\ & \abs{\set{w_1}}
            \ =\ 1
            \quad&
            \interp{T_1}{\cG_0}{u_2}
            \ =\ & \abs{\set{w_2}}
            \ =\ 1
            \\
            \interp{T_2}{\cG_0}{u_1}
            \ =\ & 2 \cdot \abs{\set{w_2}} - 3 \cdot \abs{\emptyset}
            \ =\ 2
            \quad&
            \interp{T_2}{\cG_0}{u_2}
            \ =\ & 2 \cdot \abs{\set{w_1}} - 3 \cdot \abs{\set{w_3, w_4}}
            \ =\ -4.
        \end{alignedat}
    \end{equation*}
    The interpretation of $T_3$ counts the total number of blue vertices in $\cG_0$.
    Hence, it is independent of the choice of vertex,
    and for every vertex $u$ in $\cG_0$,
    $\interp{T_3}{\cG_0}{u} = \abs{\set{u_2, w_3, w_4}} = 3$.

    Next, consider the following terms:
    \begin{equation*}
        T_4\ :=\ \atomterm{\modalout}{\top} \concat T_2,
        \quad
        T_5\ :=\ \atomterm{\modalout}{T_2 \ge 0} \concat T_2,
        \quad\text{and}\quad
        T_6\ :=\ \atomterm{\modalout}{B} \concat T_2.
    \end{equation*}
   The outer concatenation in $T_4$ is simple, but neither basic nor
$\prefixF$; $T_4$ is an $\cS$-expression and hence also a $\prefixF$-expression. The outer concatenation in
$T_5$ is $\prefixF$ but not simple, and $T_5$ is a $\prefixF$-expression.
    In contrast, $T_6$ is a general walk concatenation
    that is neither an $\prefixS$- nor a $\prefixF$-walk concatenation,
    since its condition formula is $B$.

    All three terms aggregate the interpretations of $T_2$ over outgoing neighbors,
    but differ in the conditions imposed on these neighbors.
    Specifically, $T_4$ includes all outgoing neighbors,
    $T_5$ includes only those at which the interpretation of $T_2$ is nonnegative,
    and $T_6$ includes only blue outgoing neighbors.
    Their interpretations at vertex $v$ are as follows.
    \begin{equation*}
        \begin{aligned}
            \interp{T_4}{\cG_0}{v}
            \ =\ &
            \interp{\top}{\cG_0}{u_1} \cdot \interp{T_2}{\cG_0}{u_1} + \interp{\top}{\cG_0}{u_2} \cdot \interp{T_2}{\cG_0}{u_2}
            \ =\ 1 \cdot 2 + 1 \cdot (-4)
            \ =\ -2 \\
            \interp{T_5}{\cG_0}{v}
            \ =\ &
            \interp{T_2 \ge 0}{\cG_0}{u_1} \cdot \interp{T_2}{\cG_0}{u_1} + \interp{T_2 \ge 0}{\cG_0}{u_2} \cdot \interp{T_2}{\cG_0}{u_2}
            \ =\ 1 \cdot 2 + 0 \cdot (-4)
            \ =\ 2 \\
            \interp{T_6}{\cG_0}{v}
            \ =\ &
            \interp{B}{\cG_0}{u_1} \cdot \interp{T_2}{\cG_0}{u_1} + \interp{B}{\cG_0}{u_2} \cdot \interp{T_2}{\cG_0}{u_2}
            \ =\ 0 \cdot 2 + 1 \cdot (-4)
            \ =\ -4.
        \end{aligned}
    \end{equation*}
   
    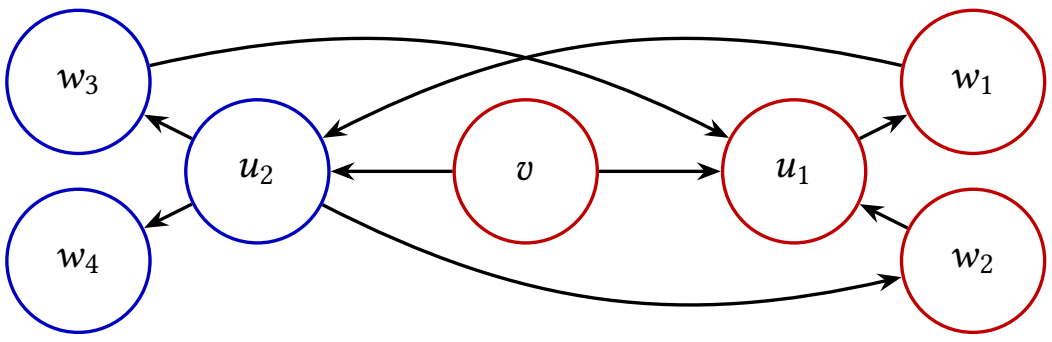
\begin{figure}[ht]
        \centering
        \begin{adjustbox}{max width=0.5\linewidth}
            \begin{tikzpicture}
    \RNode{v}{(0,0)}{v}

    \RNode{u1}{( 1.5, 0)}{u_1}
    \BNode{u2}{(-1.5, 0)}{u_2}

    \RNode{w1}{(2.5,  0.5)}{w_1}
    \RNode{w2}{(2.5, -0.5)}{w_2}
    \BNode{w3}{(-2.5, 0.5)}{w_3}
    \BNode{w4}{(-2.5,-0.5)}{w_4}

    \GraphEdge{v}{u1}
    \GraphEdge{v}{u2}

    \GraphEdge{u1}{w1}
    \GraphEdge{w2}{u1}
    \GraphEdgeL{w3}{u1}

    \GraphEdgeR{w1}{u2}
    \GraphEdgeR{u2}{w2}
    \GraphEdge{u2}{w3}
    \GraphEdge{u2}{w4}
\end{tikzpicture}
        \end{adjustbox}
        \caption{Illustration of $\cG_0$ in Example~\ref{example:term}}
        \label{fig:example}
    \end{figure}
\end{example}

We conclude this section by showing that the unit step function
and $\relu$ can be expressed using walk concatenation.

\begin{restatable}{lemma}{termencodeact}\label{lemma:term_encode_act}
    Let $T$ be an $\bgMMP$ term and $\varphi$ be an $\bgMMP$ formula.
    For every pointed structure $(\cG, v)$,
    the following equalities hold:
    \begin{inparaenum}
        \item
            $\interp{T \ge 0}{\cG}{v} = \unitp{\interp{T}{\cG}{v}}$;
        \item
            $\interp{\atomterm{\dir}{T \ge 0} \concat T}{\cG}{v} = \sum_{u \in \nbr{\dir}(v)} \relup{\interp{T}{\cG}{u}}$;
        \item
            $\interp{\varphi}{\cG}{v} = \unitp{\interp{\varphi}{\cG}{v} - 1}$,
    \end{inparaenum}
    where $\unit$ is the unit step function defined in Definition~\ref{def:act}.
\end{restatable}

\myparagraph{Graph Neural Networks}
We consider graph neural networks with sum aggregation and a \emph{gating mechanism}.
Informally, gating mechanisms control information flow by adaptively combining different representations.
A prominent example is the \emph{gated recurrent unit} (GRU)~\cite{GRU},
which employs learnable gates to control the contribution of different hidden representations.
Formally, for $x, y \in \bbR$, consider the gating operator
$G(x, y; g) = g \cdot x + (1 - g) \cdot y$,
where $g \in [0, 1]$ is the gating variable.
In the \emph{soft-gating} setting, $g$ determines a convex combination of $x$ and $y$, allowing continuous interpolation between the two inputs.
Related gating mechanisms have also been introduced in graph neural networks~\cite{GGNN}.

In contrast, \emph{hard-gating} restricts the gating variable to $g \in \set{0, 1}$~\cite{hardGGNN},
thereby replacing continuous interpolation with discrete selection. Hard-gating is inspired by similar ``hard variations'' of transformers
\cite{hardattention,barcelo2024logical, bergstrasser2024power}.
In particular, $G(x, y; 1) = x$ and $G(x, y; 0) = y$.

Note that the  $\relu$ activation can be viewed as a special case of hard-gating.
Indeed, setting $x = a$, $y = 0$, and $g = \unitp{a}$ yields
$G(a, 0; \unitp{a}) = \unitp{a} \cdot a = \relup{a}$,  where $\unit$ is the unit step function defined in Definition~\ref{def:act}: the final equality follows from Lemma~\ref{lemma:act_equiv}.
Thus, $\relu$ admits an exact representation as a hard-gating operation that selects between the identity and zero maps.

We adopt the GNN architecture studied in~\cite{ourtocl} and extend it to incorporate \emph{hard-gating mechanisms}.
Specifically, in addition to conventional activation functions, we allow element-wise hard-gating as an additional source of nonlinearity.
This provides a unified framework for the theoretical analysis of both activation-based and hard-gating GNNs.

\begin{definition}[Syntax of GNNs]\label{def:gnn}
    A \emph{graph neural network} (GNN) is a tuple
    \begin{equation*}
        \tuple{
            \set{\gnndim{\ell}}_{\ell \in \intinterval{0}{L}},
            \set{\coefC{\ell}}_{\ell \in \intsinterval{L}},
            \set{\coefA{\ell}{\dir}}_{\substack{
                \ell \in \intsinterval{L}\\
                \dir \in \set{\out, \inc}}},
            \set{\coefR{\ell}}_{\ell \in \intsinterval{L}},
            \set{\coefb{\ell}}_{\ell \in \intsinterval{L}},
            \set{\act{\ell}}_{\ell \in \intsinterval{L}}
        },
    \end{equation*}
    where $L \in \bbNpos$ is the number of layers, and the components are specified as follows.
    \begin{compactitem}
        \item
            For each $0 \le \ell \le L$, $\gnndim{\ell} \in \bbN$ is the
            \emph{dimension} of layer $\ell$.
            We require $\gnndim{0} = n$,
            where $n$ is the number of unary predicates in the vocabulary $\vocab$,
            and $\gnndim{L} = 1$.

        \item
            For each $1 \le \ell \le L$,
            $\coefC{\ell}, \coefA{\ell}{\out}, \coefA{\ell}{\inc}, \coefR{\ell} \in \bbQ^{\gnndim{\ell} \times\gnndim{\ell-1}}$
            are the \emph{coefficient matrices} of layer $\ell$,
            and $\coefb{\ell} \in \bbQ^{\gnndim{\ell}}$ is the \emph{bias vector} of layer $\ell$.

        \item
            For each $1 \le \ell \le L$, $\act{\ell}$ specifies
            the \emph{nonlinearity mechanism} of layer $\ell$,
            which is one of the following.
            \begin{compactitem}
                \item \itemtitle{Activation}
                    An activation function $\act{\ell}: \bbQ \to \bbQ$, applied element-wise.

                \item \itemtitle{Hard-gating}
                    A collection of additional coefficient matrices
                    $\coefCg{\ell}, \coefAg{\ell}{\out}, \coefAg{\ell}{\inc}, \coefRg{\ell} \in \bbQ^{\gnndim{\ell} \times\gnndim{\ell-1}}$,
                    and a bias vector $\coefbg{\ell} \in \bbQ^{\gnndim{\ell}}$,
                    which determine the element-wise hard-gating mechanism.
            \end{compactitem}
    \end{compactitem}

    A GNN is \emph{outgoing-only} if, for every $1 \le \ell \le L$,
    $\coefA{\ell}{\inc}$ is the zero matrix and,
    whenever layer $\ell$ uses hard-gating,
    $\coefAg{\ell}{\inc}$ is also the zero matrix.
    A GNN is \emph{local} if, for every $1 \le \ell \le L$,
    $\coefR{\ell}$ is the zero matrix and,
    whenever layer $\ell$ uses hard-gating,
    $\coefRg{\ell}$ is also the zero matrix.
\end{definition}

The computation of GNNs is defined as follows.
\begin{definition}[Pre-features, gate source, and features of a GNN] \label{def:prefeaturegatescorefeature}
    Let $\cA$ be a GNN with $L$ layers and let $(\cG, v)$ be a pointed structure.

    The \emph{feature at layer $0$} of $\cA$ on $v$,
    denoted by $\feat{0}(v)$,
    has its $i^{th}$ coordinate  $1$  when $v$ satisfies $U_i$ in $\cG$, and zero otherwise.

    For $1 \le \ell \le L$,
    the \emph{pre-feature at layer $\ell$} of $\cA$ on $v$,
    denoted by $\prefeat{\ell}(v)$, is defined as 
    \begin{equation*}
        \prefeat{\ell}(v)
        \ :=\ 
        \coefC{\ell} \feat{\ell-1}(v) +
        \sum_{\dir \in \set{\out, \inc}}
        \left(
            \coefA{\ell}{\dir}
            \sum_{u \in \nbr{\dir}(v)}
            \feat{\ell-1}(u)
        \right) +
        \coefR{\ell} \sum_{u \in G} \feat{\ell-1}(u) +
        \coefb{\ell}.
    \end{equation*}
    The subsequent computation depends on the nonlinearity mechanism of layer $\ell$.
    \begin{compactitem}
        \item \itemtitle{Activation}
            If the nonlinearity source of the $\ell^{th}$ layer is an activation, then
            the \emph{feature at layer $\ell$} of $\cA$ on $v$,
            denoted by $\feat{\ell}(v)$,
            is obtained by applying the activation function:
            $\feat{\ell}(v) := \actp{\ell}{\prefeat{\ell}(v)}$.
        
        \item \itemtitle{Hard-gating}
            If the nonlinearity source of the $\ell^{th}$ layer is the hard-gating mechanism, then
            the \emph{gate source at layer $\ell$} of $\cA$ on $v$,
            denoted by $\gate{\ell}(v)$, is defined as
            \begin{equation*}
                \gate{\ell}(v)
                \ :=\ 
                \coefCg{\ell} \feat{\ell-1}(v) +
                \sum_{\dir \in \set{\out, \inc}}
                \left(
                    \coefAg{\ell}{\dir}
                    \sum_{u \in \nbr{\dir}(v)}
                    \feat{\ell-1}(u)
                \right) +
                \coefRg{\ell} \sum_{u \in G} \feat{\ell-1}(u) +
                \coefbg{\ell}.
            \end{equation*}
            The \emph{feature at layer $\ell$} of $\cA$ on $v$,
            denoted by $\feat{\ell}(v)$, is defined as
            $\feat{\ell}(v) := \unitp{\gate{\ell}(v)} \hadamard \prefeat{\ell}(v)$,
            where $\hadamard$ denotes the Hadamard (entrywise) product.
            Recall that $\sigma$ is the unit step function.

            Intuitively, for each $1 \le i \le \gnndim{\ell}$,
            the $i^{th}$ component of the gate source $\gate{\ell}(v)$ decides
            whether the entry $\prefeat{\ell}_i(v)$ of the pre-feature is kept or set to $0$.
            The entry is kept if $\gate{\ell}_i(v) \ge 0$ and set to $0$ otherwise
            via the application of the unit step function $\sigma$.

    \end{compactitem}
\end{definition}

Note that hard-gating can simulate both the $\relu$ and  $\id$ activations.
The latter is commonly used to realize \emph{skip connections} in GNNs~\cite{XuLTSKJ18}, where information is passed to a later layer: these
are essential for deep architectures.

We consider two semantics for GNNs: \emph{Boolean semantics} and \emph{numerical semantics}.
\begin{definition}[Semantics and satisfiability of GNNs] \label{def:numericalbooleansemanticsgnn} 
    Let $\cA$ be a GNN and $(\cG, v)$ a pointed graph.
    We distinguish between the following two semantics:
    \begin{inparaenum}[]
        \item \itemtitle{Boolean}
            Under \emph{Boolean semantics}, $\cA$ defines a Boolean node query.
            We say that $\cA$ \emph{accepts} $(\cG,v)$ if $\feat{L}_1(v) \ge 0.5$.
        \item \itemtitle{Numerical}
            Under \emph{numerical semantics}, $\cA$ defines a numerical node query
            whose output on $(\cG,v)$ is $\cA(\cG,v) := \prefeat{L}_1(v)$. That is, we use a distinguished component of the final-layer pre-feature.
    \end{inparaenum}

    We say that $\cA$ is \emph{satisfiable} if there exists a pointed graph $(\cG, v)$ such that $\cA$ accepts $(\cG, v)$.
\end{definition}

The following notation for families of GNNs extends that of \cite{ourtocl}.

\begin{definition}[GNN notation]\label{def:hgnn}
    By default, our GNNs are bidirectional and use global and local aggregation, with the activation function or hard-gating employed made explicit in the prefix.
    We use $\cH$ to indicate the hard-gating mechanism, while activation functions are indicated by their abbreviation (e.g. $\relu$). Additional prefixes will establish
    limitations of a GNN:
    $\cO$ denotes outgoing-only, while
    $\cL$ denotes local GNNs.

    For example, $\oltrliGNN$ denotes outgoing-only local GNNs with $\trrelu$ and $\id$ activations,
    whereas $\bghGNN$ denotes bi-directional GNNs having local and global aggregation, employing the hard-gating mechanism.
\end{definition}

\myparagraph{The $\mplang$ query languages}
We now briefly introduce the family of query languages from \cite{geerts2022expressiveness,mplang,mplangext}.
Following the terminology of \cite{mplang} we refer to $\mplang$.

\begin{definition}[$\mplang$]\label{def:mplang}
For any finite set $\Sigma$ of activation functions -- functions from rationals to rationals --  we define the query language
$\Sigma$-$\mplang$ via the grammar: 
$1 \mid ~ P_i \mid r \cdot E \mid \localsum ~ E \mid f(E): f \in \Sigma \mid E + E'$.
Here $r$ is a rational number and $P_i$ a unary predicate. Each of these denotes a numerical term with one implicit free node variable $x$. A query is interpreted over undirected graphs.
$1$ is the constant function one, $P_i$ returns $1$ for nodes with color $P_i$, $0$ otherwise. $r \cdot E$ is scalar multiplication by $r$, $f(E)$ is applying function $f$, $E+E'$ is usual
binary summation, and $\localsum ~ E$ 
denotes local summation at a node: sum  $E(y)$ for each neighbor $y$. 
\end{definition}

The semantic function maps each node in a graph to a real number, and is given by straightforward induction.
Note that \cite{mplang} defines the language only for \emph{undirected graphs}, although the semantics extends straightforwardly to the directed case.
The collections $\Sigma$ that will be relevant for us are $\set{\relu}$-$\mplang$ and $\set{\trrelu}$-$\mplang$.

\begin{fact} \cite{geerts2022expressiveness} \cite[Proposition 3.1]{mplang}
    For a set of functions $\Sigma$, $\Sigma$-$\mplang$ and $\Sigma \cup \set{\id}$-$\cL$-$\mathsf{GNN}$s are equivalent in expressiveness over undirected graphs, where $\id$ is the identity map.
\end{fact} 

As mentioned in the introduction, $\mplang$ syntax is quite close to local summation GNNs. Both are parameterized by activation functions, and both use (local) summation, as opposed to our Presburger logics, which are based on counting.
Note that in \cite{geerts2022expressiveness, mplang} scalar multiplication by reals, not just rationals, is supported. In that setting, there is still equivalence with GNNs having real coefficients. But our correspondences with Presburger logics, as well as our results on effective static analysis, require both $\mplang$ and GNNs to use only rationals.

\myparagraph{Summary of Results}
The Boolean and numerical semantics of GNNs allow us to compare the expressive power of GNNs and logics or query languages.
\begin{definition}[Expressive equivalence]
    Let $\cA$ be a GNN,
    $\varphi$ a $\bgMMP$ formula, and
    $T$ a $\bgMMP$ term. 
    \begin{inparaenum}[]
        \item \itemtitle{Boolean}
            We say that $\cA$ and $\varphi$ are \emph{Boolean expressively equivalent} if,
            for every pointed graph $(\cG, v)$, $\cA$ accepts $(\cG, v)$ if and only if
            $(\cG, v) \models \varphi$.
        \item \itemtitle{Numerical}
            We say that $\cA$ and $T$ are \emph{numerically expressively equivalent} if,
            for every pointed graph $(\cG, v)$, $\cA(\cG, v) = \interp{T}{\cG}{v}$.
    \end{inparaenum}
\end{definition}

\begin{definition}[Expressive power]
    Let $A$ and $B$ be classes of GNNs or fragments of $\bgMMP$.
    \begin{inparaenum}
        \item
            We say that $A$ is \emph{at most as expressive as} $B$,
            denoted by $A \exple B$,
            if every member of $A$ has an
            expressively equivalent member of $B$.
        \item
            We say that $A$ is
            \emph{strictly less expressive than} $B$,
            denoted by $A \expl B$,
            if $A \exple B$ but not $B \exple A$.
        \item
            Finally, we say that $A$ and $B$ have
            the \emph{same expressive power},
            denoted by $A \expeq B$,
            if $A \exple B$ and $B \exple A$.
    \end{inparaenum}

    These notions apply to both numerical and Boolean expressive equivalence,
    with the corresponding semantics understood from the context.
\end{definition}

In Section~\ref{sec:exp_eq}, we establish logical characterizations of GNNs with $\relu$ activations and hard-gated mechanisms
for both Boolean and numerical expressive power,
as summarized in Figure~\ref{fig:summary_exp_char}, with the equivalences in \textcolor{blue}{blue} being previously established over undirected graphs, for local-sum only, in
\cite{mplang}.
 Boolean expressiveness equivalence between $\bgtrlGNN$ and $1\text{-}\bgMMP$
was already established in~\cite[Corollary 4.15]{ourtocl}.
\begin{figure}[ht]
    \centering
        \begin{equation*}
            \begin{alignedat}{3}                
                \textcolor{blue}{\set{\trrelu} \mplang\ \expeq\ }& \bgtrliGNN\ &\expeq\ &\bgSMMP,
                \quad&
                \bgtrlGNN\ \expeq\ &\onebgMMP,
                \\
                \textcolor{blue}{\set{\relu} \mplang\ \expeq\ }& \bgrlGNN \ &\expeq\ &\bgFMMP,
                \quad &
                \bghGNN \ \expeq\ &\bgMMP.
            \end{alignedat}
        \end{equation*}
    \caption{Summary of logical characterization of GNNs, logics, and query languages: all except those in \textcolor{blue}{Blue} are from Theorem \ref{thm:GNN_eq_MMP}.}
    \label{fig:summary_exp_char}
\end{figure}

Thus we have four classes of GNNs/logics/query languages with increasing expressiveness. It is surprising that the hard-gating mechanism turns out to be equivalent to the natural Presburger logic $\bgMMP$. 
In Section \ref{sec:exp_sep_local} we investigate separations of these four classes, in \emph{four} distinct regimes, depending on whether we restrict to only local aggregation, and independently whether we allow aggregation in both directions. Each regime involves
 three potential separations among the four families, labeled in Figure \ref{fig:summary_exp_local} as (A), (B), and (C).
A priori, no family of separations follows from the other.
In some cases the separations follow from prior results or techniques used to prove them, while in several others we require new arguments. Figure \ref{fig:summary_exp_local} summarizes.
While our separations apply to classes which (by Section \ref{sec:exp_eq}) have characterizations
in terms of GNNs and query languages, we will use logics for the separation results.

\begin{figure}[ht]
    \centering
    \begin{adjustbox}{max width=\linewidth}
        \input{fig/summary_exp_local}
    \end{adjustbox} \\
   (A) Local:~\cite[Prop. 5.7]{mplang}. 
Other combinations:~\textcolor{red}{Thm~\ref{thm:sep_onebgMMP_bgSMMP}}. \\
(B) Local:~\cite[Rem. 3.4]{mplangext} and~\cite[Prop. 6.2]{mplang}.
Other combinations: \textcolor{red}{Thm \ref{thm:SMMP_le_FMMP}}.\\
(C) Outgoing-local: \textcolor{red}{Thm.~\ref{thm:blFMMP_le_blMMP}}. Other regimes: open. 
\caption{Summary of expressiveness separation results for fragments of $\bgMMP$.
}
    \label{fig:summary_exp_local}
\end{figure}

Finally, we investigate the satisfiability problem for these four classes in Section~\ref{sec:sat}.
The results are summarized in Table~\ref{table:summary_sat}, with new results in \textcolor{red}{red}.
\begin{table}[ht]
    \centering
    \begin{adjustbox}{max width=\linewidth}
        \begin{tblr}{
    colspec={r|c|c|c|c},
    hline{2, 3, 4, 5, 6},
    cell{1}{1} = {r=2}{m},
    cell{1}{2} = {c=2}{c},
    cell{1}{4} = {c=2}{c},
    cell{3}{2} = {c=2}{c},
    cell{3}{5} = {r=4}{m},
    cell{5}{3} = {r=2}{m},
    cell{5}{4} = {r=2}{m},
    }
    & Local ($\cL$)    &               & Global \\
    & Outgoing ($\cO$) & Bidirectional & Outgoing ($\cO$) & Bidirectional \\
    $\onebgMMP$ / $\bgtrlGNN$ &
    \makecell[c]{$\pspace$-complete \\ \cite[Thm.~5.1]{ourtocl}} & &
    \makecell[c]{$\nexp$ \\ \cite[Thm.~100]{ourarxiv}} & 
    \makecell[c]{Undecidable \\ \cite[Thm.~4.19]{ourtocl}} \\
    $\bgSMMP$ / $\bgtrliGNN$ &
    \makecell[c]{\textcolor{red}{$\nexp$-complete} \\
    \textcolor{red}{(Thm.~\ref{thm:nexp_olMMP} and~\ref{thm:nexp_hard_olSMMP})}} &
    \makecell[c]{\textcolor{red}{Undecidable} \\ 
    \textcolor{red}{(Thm.~\ref{thm:undec}(\ref{thm:undec_blSMMP}))}} &
    \makecell[c]{\textcolor{red}{Undecidable} \\ \textcolor{red}{(Thm.~\ref{thm:undec}(\ref{thm:undec_ogSMMP}))}} \\
    $\bgFMMP$ / $\bgrlGNN$ & 
    \makecell[c]{$\nexp$-complete \\
    \cite[Thm.~6.20]{ourtocl}} &
    \makecell[c]{Undecidable \\ \cite[Thm.~6.10]{ourtocl}} &
    \makecell[c]{Undecidable \\ \cite[Thm.~6.9]{ourtocl}} \\
    $\bgMMP$ / $\bghGNN$  &
    \makecell[c]{\textcolor{red}{$\nexp$-complete} \\
    \textcolor{red}{(Thm.~\ref{thm:nexp_olMMP} and~\ref{thm:nexp_hard_olSMMP})}} &
\end{tblr}

    \end{adjustbox}
    \caption{Complexity and decidability results for the satisfiability problem for fragments of GNNs.
    }
    \label{table:summary_sat}
\end{table}

\section{Expressiveness Equivalences} \label{sec:exp_eq}
We will present translations between GNNs and logics, which will preserve both the outgoing-only and local restrictions.
We focus on the full (bidirectional and global) fragment in these translations throughout this section.


\begin{restatable}{theorem}{GNNeqMMP}\label{thm:GNN_eq_MMP}
    The following expressive equivalences hold  under both Boolean and numerical semantics:
    \begin{inparaenum}
        \item
            $\bghGNN \expeq \bgMMP$,
            with polynomial-time translations in both directions.
        \item
            $\bgrlGNN \expeq \bgFMMP$,
            with polynomial-time translations in both directions.
        \item
            $\bgtrliGNN \expeq \bgSMMP$,
            with a polynomial-time translation from logic to GNNs
            and an effective translation from GNNs to logic.
        \item
            $\bgtrlGNN \expeq 1\text{-}\bgMMP$,
            with a polynomial-time translation from logic in tree representation to GNNs,
            and an effective translation from GNNs to logic.
    \end{inparaenum}

    Note that the Boolean expressive equivalence between $\bgtrlGNN$ and $1\text{-}\bgMMP$
    was previously established in~\cite[Corollary 4.15]{ourtocl}.
\end{restatable}

\subsection{Translation from GNN to logic}\label{sec:trans_gnn_to_logic}

Note that, at each layer, the computation of a given $\bghGNN$ on each vertex
depends only on a linear combination of its feature,
the features of its neighbors, and the sum of the features of all vertices.
We can therefore construct appropriate terms for the pre-feature and gate source of each vertex.
The hard-gating mechanism can be expressed by a term of the form
$\atomterm{\modalself}{T \ge 0} \concat T'$ for some terms $T,T'$.

Moreover, we can construct all the terms in DAG representation
where shared subterms are represented by a single DAG node rather than duplicated at each occurrence.
Using DAG representation, the construction takes only time polynomial in the size of the GNN $\cA$.

The translation from $\bgrlGNN$ to $\bgFMMP$, $\bgtrliGNN$ to $\bgSMMP$, and $\bgtrlGNN$ to $\onebgMMP$ can be constructed analogously.
See Appendix~\ref{appx:trans_gnn_to_logic}.

\subsection{Translation from logic to GNN}\label{sec:trans_logic_to_gnn}

For this direction, we follow the  techniques of~\cite{barceloGNN,ourtocl},
translating formulas and terms into GNN feature coordinates.
The key observation is that the construction of the GNN uses hard-gating only for general walk concatenations
and $\relu$ only for $\prefixF$-walk concatenations.
Thus, restricting the syntax to $\bgFMMP$
eliminates the need for hard-gating,
while further restricting it to $\bgSMMP$
also eliminates the need for $\relu$.
This yields the desired translations into the corresponding GNN classes, with polynomial-size overhead.
See Appendix~\ref{appx:trans_logic_to_gnn}.

\section{Expressiveness Separations of  Fragments of $\bgMMP$} \label{sec:exp_sep_local}

In this section
we will establish the strictly increasing expressiveness of our four classes of logics
under certain regimes, focusing particularly on local and outgoing-only local.
Referring to Figure \ref{fig:summary_exp_local}, 
we need to consider three separation results: 
in GNN terms, $\bgtrlGNN$ vs $\bgtrliGNN$,
$\bgtrliGNN$ vs $\bgrlGNN$ and $\bgrlGNN$ vs $\bghGNN$.
We will proceed ``from left to right''.
We prove the first two separations for the bidirectional local regime, the outgoing-only local regime, and without any restrictions.
The last separation we prove  only for outgoing-only and local.

We start with the strict separation between fragments of $\onebgMMP$ and $\bgSMMP$.

\begin{restatable}{theorem}{seponeMMPSMMP}\label{thm:sep_onebgMMP_bgSMMP}
    The following strict expressive separations hold under both Boolean and numerical semantics:
    \begin{inparaenum}
        \item
            $\onebgMMP \expl \bgSMMP$;
        \item
            $\oneogMMP \expl \ogSMMP$;
        \item
            $\oneblMMP \expl \blSMMP$;
        \item
            $\oneolMMP \expl \olSMMP$.
    \end{inparaenum}
\end{restatable}

 Note that the separation between $\oneblMMP$ and $\blSMMP$ over undirected graphs was previously established in  \cite[Proposition 5.7]{mplang} both for Boolean and numerical expressiveness.

Under the local and outgoing-only local restrictions,
Theorem~\ref{thm:sep_onebgMMP_bgSMMP} can be proven via the technique of~\cite{mplang,ourtocl}.
In short, we define a $\blSMMP$ term and an infinite class of graphs 
on which this term takes infinitely many distinct values,
whereas every $\oneblMMP$ term takes only finitely many.

When the global modality is allowed,
we observe that, on a fixed finite structure,
the interpretation of a global walk concatenation does not depend on the choice of vertex.
This allows us to \emph{localize} $\bgMMP$ expressions while preserving the values 
(Lemma~\ref{lemma:localize})
and then argue as in the local setting.

\begin{restatable}{lemma}{localize} \label{lemma:localize}
    Let $\alpha$ be an $\bgMMP$ expression and $\cG$ be a finite structure.
    There exists an $\blMMP$ expression $\alpha_\cG$ satisfying the following conditions:
    \begin{inparaenum}
        \item
            For every vertex $v$ of $\cG$,
            $\interp{\alpha}{\cG}{v} = \interp{\alpha_\cG}{\cG}{v}$;
        \item
            $\ucsize{\alpha_\cG} \le \ucsize{\alpha}$;
        \item
            If $\alpha$ is outgoing, then so is $\alpha_\cG$,
            similarly for basic, $\prefixS$- and $\prefixF$-expressions.
    \end{inparaenum}
\end{restatable}

Next, we state the strict separation between fragments of $\bgSMMP$ and $\bgFMMP$.

\begin{restatable}{theorem}{sepSMMPFMMP}\label{thm:SMMP_le_FMMP}
    The following strict expressive separations hold under both Boolean and numerical semantics:
    \begin{inparaenum}
        \item
            $\bgSMMP \expl \bgFMMP$,
        \item
            $\ogSMMP \expl \ogFMMP$,
        \item
            $\blSMMP \expl \blFMMP$,
        \item
            $\olSMMP \expl \olFMMP$.
    \end{inparaenum}
    Note that the separation between $\blSMMP$ and $\blFMMP$ over undirected graphs was previously established in~\cite{mplang, mplangext}.
\end{restatable}

The separation in Theorem~\ref{thm:SMMP_le_FMMP} is a bit more complicated than the previous one,
even in the local regime.
We introduce \emph{locally finite structures}, which may have infinitely many vertices,
but in which every vertex has finitely many incoming and outgoing neighbors.
The interpretation of local $\bgMMP$ expressions naturally extends
to such structures, since every walk concatenation involves only a finite summation.
We then define an $\blFMMP$ term $T$ and show that 
it is not expressible by an $\blSMMP$ term of modal depth $\ell$ for every $\ell$.
We prove it by considering the $\ell$-neighborhood of the vertices
on which the term $T$ takes different values,
but an $\blSMMP$ term of modal depth $\ell$ takes constant value.
When the global modality is allowed,
we proceed as in Theorem~\ref{thm:sep_onebgMMP_bgSMMP}:
use Lemma~\ref{lemma:localize} to localize the expression
and argue as in the local setting exploiting
the fact that an $\blSMMP$ term takes constant value.

The final result in this section is   separation 
between the local fragments of $\bgFMMP$ and $\bgMMP$.

\begin{restatable}{theorem}{sepFMMPMMP} \label{thm:blFMMP_le_blMMP}
    The following strict expressive separation holds under both Boolean and numerical semantics:
            $\olFMMP \expl \olMMP$.
\end{restatable}

\section{Satisfiability of logics, GNNs, and query languages} \label{sec:sat}

Here we analyze satisfiability problems for the four classes we identified 
in Figure~\ref{fig:summary_exp_char}, under various restrictions (e.g. local only, local and outgoing).
Many satisfiability results follow from earlier work, and we contribute here three new results.

Recall that~\cite{ourtocl} established $\nexp$-completeness for
the satisfiability problem of outgoing-only local summation $\relu$ GNNs, as well as
 undecidability when dropping one of the restrictions
outgoing-only, local-only -- that is, for $\ogrlGNN$ and for $\blrlGNN$.
By the results of Section \ref{sec:exp_eq}, these GNN classes correspond to fragments of the logic $\bgFMMP$.

In this section, we extend both the decidability result and the undecidability results, using the techniques of~\cite{ourtocl}.
On the positive side, we ``extend upwards'' decidability, and indeed $\nexp$-completeness, for the outgoing-only local case from $\relu$-GNNs to $\cH$-GNNs. That is, hard-gating does not break the upper bound.
On the negative side, we ``extend downwards'' undecidability: showing that the prior undecidability results for $\relu$-GNNs also apply to
$\{\trrelu, \id\}$-GNNs.
In the process, we establish analogous undecidability results for the logical fragment  $\bgSMMP$.
Our negative results also apply to $\mplang$, but we defer a discussion of this to Appendix \ref{app:undirected}.

\subsection{Undecidability of Satisfiability for $\ogtrliGNN$s and for $\bltrliGNN$s, via $\ogSMMP$ and $\blSMMP$}\label{sec:undec} 

The undecidability proofs rely on the classical result that \emph{Hilbert's tenth problem is undecidable}.
The encodings of constant and addition constraints are straightforward.
The key idea for encoding multiplication comes from~\cite{ourtocl}.
We briefly explain the intuition.

Let $(\cG, v)$ be a pointed structure.
Suppose that we want to compute the product $a \cdot b$ for some $a, b \in \bbNpos$.
If we can construct a term $T$ such that exactly $a$ outgoing neighbors $u$ of $v$
satisfy $\interp{T}{\cG}{u} = b$, while all other outgoing neighbors satisfy $\interp{T}{\cG}{u} = 0$,
then $\interp{\atomterm{\modalout}{\top}\concat T}{\cG}{v} = a \cdot b$.
We show how to achieve this using either the global modality or by combining the outgoing and incoming modalities in Appendix~\ref{appx:undec}.

\begin{restatable}{theorem}{thmundec} \label{thm:undec}
    \begin{inparaenum}
        \item \label{thm:undec_ogSMMP}
            The satisfiability problem for 
            $\ogSMMP$ is undecidable.
        \item \label{thm:undec_blSMMP}
            The satisfiability problem 
            for $\blSMMP$ is undecidable.
    \end{inparaenum}
\end{restatable}

Note that in Theorem~\ref{thm:GNN_eq_MMP},
we establish that there exists an effective translation from $\ogSMMP$ to $\ogtrliGNN$
as well as an effective translation from $\blSMMP$ to $\bltrliGNN$.
Therefore we have the following undecidability result of GNNs.
\begin{corollary}
    \begin{inparaenum}
        \item
            The satisfiability problem for $\ogtrliGNN$ is undecidable.
        \item
            The satisfiability problem for $\bltrliGNN$ is undecidable.
    \end{inparaenum}
\end{corollary}

\subsection{Satisfiability upper bounds for outgoing-only local $\cH$-GNNs, via $\olMMP$,
and lower bounds for outgoing-only local $\{\trrelu,\id\}$-GNNs, via $\olSMMP$}\label{sec:nexp}

The goal of this section is to establish an $\nexp$ upper bound for the satisfiability problem of outgoing-only local $\cH$-GNNs,
via the corresponding logic $\olMMP$, while also providing
an $\nexp$ lower bound even for  $\{\trrelu, \id\}$-GNN and the simpler  $\olSMMP$.

\begin{restatable}{theorem}{nexpolMMP} \label{thm:nexp_olMMP}
    The satisfiability problem for $\olhGNN$ and $\olMMP$ is in $\nexp$.
    Moreover, it is in $\np$ when the modal depth is fixed.
\end{restatable}

\begin{restatable}{theorem}{nexphardolsmmp} \label{thm:nexp_hard_olSMMP}
    The satisfiability problem for $\oltrliGNN$ and $\olSMMP$ is $\nexp$-hard. 
    Moreover, it is $\np$-hard even when the modal depth is fixed.
\end{restatable}

\emph{We emphasize that in upper bounds for this section
we allow DAG-represented formulas as inputs.}

\begin{corollary}\label{corollary:nexp_all}
    The satisfiability problems for $\olMMP$, $\olFMMP$, $\olSMMP$, $\olhGNN$, $\olrlGNN$, and $\oltrliGNN$
    are all $\nexp$-complete.
    Moreover, they are $\np$-complete when the modal depth is fixed for the logical fragments, or when the number of GNN layers is fixed.
\end{corollary}

\begin{proof}
    For $\nexp$-completeness, recall that Section~\ref{sec:exp_eq}
    establishes polynomial-time translations
    \begin{inparaenum}
        \item from $\olSMMP$ to $\oltrliGNN$;
        \item from $\oltrliGNN$ to $\olrlGNN$;
        \item from $\olrlGNN$ to $\olhGNN$;
        \item from $\olhGNN$ to $\olMMP$.
    \end{inparaenum}
    Together with the inclusions
    $\olSMMP\subseteq\olFMMP\subseteq\olMMP$,
    Theorems~\ref{thm:nexp_olMMP}
    and~\ref{thm:nexp_hard_olSMMP}
    establish $\nexp$-completeness for all six classes.

    For fixed modal depth, $\np$ membership of the
    logical fragments follows from the same inclusions
    and the fixed-depth bounds in the two theorems. $\np$-hardness can be seen directly, since these fragments subsume propositional logic.

    For GNNs with a fixed number of layers, $\np$ membership
    follows from the translation from $\olhGNN$ to $\olMMP$,
    which maps a fixed number of layers to a fixed modal depth. 
    For $\np$-hardness, recall that
    $\oltrlGNN$ is already $\np$-hard
    even with a fixed number of layers~\cite[Theorem~5.1]{ourtocl}.
    Since $\oltrlGNN$ is a fragment of $\oltrliGNN$,
    the lower bound extends to all three GNN classes.
\end{proof}

We begin by recalling the standard unraveling construction from modal logic.
\begin{definition}[Unraveling]
    Let $(\cG, v)$ be a pointed structure and $\ell \in \bbN$.
    The \emph{$\ell$-unraveling} of $\cG$ at $v$,
    denoted by $\urv{\ell}{\cG}{v}$,
    is a tree structure defined recursively as follows.
    \begin{inparaenum}
        \item \itemtitle{$\ell = 0$}
            The structure $\urv{0}{\cG}{v}$ consists of a single root vertex $v_r$
            satisfying exactly the same unary predicates as $v$ in $\cG$.
        \item \itemtitle{$\ell>0$}
            The structure $\urv{\ell}{\cG}{v}$ is obtained by taking a fresh root vertex $v_r$,
            satisfying exactly the same unary predicates as $v$ in $\cG$,
            together with disjoint copies of $\urv{\ell - 1}{\cG}{u}$ for every $u \in \nbr{\modalout}(v)$.
            For each such $u$, we add an edge from $v_r$ to the root $u_r$ of the corresponding copy.
    \end{inparaenum}
    Note that the depth of $\urv{\ell}{\cG}{v}$ is bounded by $\ell$.
\end{definition}

We next show that unraveling preserves the interpretations of outgoing-only local formulas and terms,
provided that the unraveling depth is sufficiently large,
which implies that every satisfiable $\olMMP$ formula has a tree model whose depth is bounded by its modal depth.
\begin{restatable}{lemma}{unravelling} \label{lemma:unravelling}
    Let $(\cG, v)$ be a pointed structure.
    For every $\olMMP$ expression $\alpha$ and every $\ell \ge \mdepth{\alpha}$,
    we have
    $\interp{\alpha}{\cG}{v} = \interp{\alpha}{\urv{\ell}{\cG}{v}}{v_r}$.
\end{restatable}

\begin{corollary} \label{cor:tree_model}
    Let $\varphi$ be an $\olMMP$ formula.
    If $\varphi$ is satisfiable, then there exists a tree $\cG$ of depth at most $\mdepth{\varphi}$, with root $v$,
    such that $(\cG, v) \models \varphi$.
\end{corollary}



The $\nexp$ arguments rely on \emph{existential Presburger arithmetic with stars} ($\epastar$)
\cite{kleenestar}.
\begin{definition}[Existential Presburger arithmetic with stars]
    We give the syntax of \emph{existential Presburger arithmetic with stars} ($\epastar$):
    \begin{inparaenum}[]
        \item \itemtitle{Linear inequality}
            For $m, n \in \bbNpos$, $\bfx$ be a tuple of $n$ variables,
            $\bfA \in \bbZ^{m \times n}$, and $\bfb \in \bbZ^{m}$,
            $\bfA\bfx \ge \bfb$ is an $\epastar$ formula.
        \item \itemtitle{Boolean connective}
            If $\Phi(\bfx)$ and $\Psi(\bfy)$ are $\epastar$ formulas,
            then so are $\Phi(\bfx) \land \Psi(\bfy)$ and $\Phi(\bfx) \lor \Psi(\bfy)$.
        \item \itemtitle{Existential quantifier}
            If $\Phi(\bfx)$ is an $\epastar$ formula and $\bfy \subseteq \bfx$,
            then so is $\exists \bfy\ \Phi(\bfx)$.
        \item \itemtitle{Kleene star}
            If $\Phi(\bfx)$ is an $\epastar$ formula,
            then so is $\mstar{\Phi(\bfx)}$.
    \end{inparaenum}

    The semantics of the linear inequalities, Boolean connectives, and existential quantifiers is as usual,
    and the semantics of the Kleene star is defined as follows.
    Considering $\epastar$ formula $\Psi(\bfx) := \mstar{\Phi(\bfx)}$ and $\bfa \in \bbZ^n$,
    we say that $\Psi(\bfa)$ holds if there exist
    $\bfa_1, \ldots, \bfa_k \in \bbZ^n$ for $k \in \bbN$ such that
    $\bfa = \sum_{i \in \intsinterval{k}} \vecidx{\bfa}{i}$
    and for $1 \le i \le k$,
    $\Phi\left(\vecidx{\bfa}{i}\right)$ holds.
    When $k = 0$, we take the sum to be $\bfzero$.

    Note also that for every $\epastar$ formula $\varphi(\bfx, \bfy)$,
    the formulas
    $\exists \bfy\ \mstar{\varphi(\bfx, \bfy)}$ and $\mstar{\exists \bfy\ \varphi(\bfx, \bfy)}$
    are semantically equivalent.
    Thus, by pulling out all the existential quantifiers, 
    we can assume that the formula is in prenex normal form.
    The \emph{star height} of an $\epastar$ formula is the depth of nesting of the Kleene star operator. 
    It is zero for formulas that have no Kleene star,
    and the star height of the formula $\mstar{\varphi(\bfx)}$ is the star height of the formula $\varphi(\bfx)$ plus 1.
\end{definition}

Throughout this section, we use uppercase Greek letters, such as $\Phi$ and $\Psi$, for $\epastar$ formulas,
and lowercase Greek letters, such as $\varphi$, $\psi$, and $\alpha$, for $\olMMP$ formulas.

\begin{theorem}[{\cite[Theorem III.1.]{kleenestar}}] \label{thm:epastar}
    The satisfiability problem of $\epastar$ is $\nexp$-complete, and it becomes $\np$-complete for fixed star height.
\end{theorem}

In this paper, we also allow \emph{rational} coefficients in $\epastar$ formulas.
The semantics of linear inequalities $\bfA \bfx \ge \bfb$ is defined as usual, with $\bfx$ ranging over integer assignments.
This extension does not affect the complexity of satisfiability:
by multiplying each inequality by a positive common denominator of its coefficients and constants,
we obtain an equivalent formula with integer coefficients and constants.
Since the resulting encoding size increases by at most a polynomial factor, the existing complexity bounds remain unchanged.

\begin{definition}[Normal form of $\epastar$ formulas]
    A quantifier-free $\epastar$ formula is said to be in \emph{normal form}
    if either it is star-free or it has the form $\psi_1(\bfx) \land \mstar{\psi_2(\bfx)}$,
    where $\psi_1(\bfx)$ is quantifier-free and star-free,
    and $\psi_2(\bfx)$ is a quantifier-free $\epastar$ formula in normal form.

    An arbitrary $\epastar$ formula is said to be in \emph{normal form}
    if it has the form $\exists \bfy\ \psi(\bfx, \bfy)$,
    where $\psi(\bfx, \bfy)$ is a quantifier-free $\epastar$ formula in normal form.
\end{definition}

\begin{lemma}[{\cite[Lemma 6.30]{ourtocl}}] \label{lemma:epastar_to_normal_form}
    There is a polynomial time algorithm that converts an $\epastar$ formula
    into a semantically equivalent $\epastar$ formula in normal form with the same star height.
\end{lemma}

\myparagraph{Proof of Theorem~\ref{thm:nexp_olMMP}: satisfiability for $\olMMP$ is in $\nexp$}
Let $\psi$ be an $\bgMMP$ formula.
We enumerate all distinct subformulas and subterms of $\psi$ as $\alpha_1, \ldots, \alpha_L$.
Since $\psi$ is represented as a DAG,
the number of distinct subexpressions $L$ is polynomially bounded by the size of the original formula $\psi$.

We first introduce the notion of \emph{$\psi$-profile},
which records the interpretations of all subformulas and subterms of $\psi$ at a given vertex.
\begin{restatable}[$\psi$-profile]{definition}{psiprofile}
    For every $1\le i\le L$, let $s_i:=1$ if $\alpha_i$ is a formula,
    and $s_i:=D_\psi$ otherwise,
    where $D_\psi$ is the constant obtained by applying Lemma~\ref{lemma:common_denominator} to $\psi$.

    Let $(\cG, v)$ be a pointed structure.
    We say that $(\bfa, \bfb) \in \bbZ^L \times \bbZ^L$ is the \emph{$\psi$-profile} of $(\cG, v)$,
    if for every $1 \le i \le L$,
    $\vecidx{\bfa}{i} = s_i \cdot \interp{\alpha_i}{\cG}{v}$.
    Moreover, whenever $\alpha_i := \atomterm{\dir}{\alpha_{j_1}} \concat \alpha_{j_2}$,
    we require
    $\vecidx{\bfb}{i} = D_\psi \cdot \interp{\alpha_{j_1}}{\cG}{v} \cdot \interp{\alpha_{j_2}}{\cG}{v}$.
\end{restatable}

\begin{restatable}{lemma}{invariantpsiprofile} \label{lemma:invariant_psi_profile}
For every $\ell \in \bbN$, there exists $\Psi_\ell(\bfx, \bfy)$,
which can be constructed in  polynomial time in the size of $\psi$ and $\ell$, which
characterizes exactly the set of $\psi$-profiles arising from trees of depth at most $\ell$:
    For every $\ell \in \bbN$ and every $(\bfa, \bfb) \in \bbZ^L \times \bbZ^L$,
    the following are equivalent:
    \begin{inparaenum}
        \item
            $\Psi_\ell(\bfa, \bfb)$ holds.
        \item
            There exists a tree $\cG$ of depth at most $\ell$, with root $v$,
            such that $(\bfa, \bfb)$ is the $\psi$-profile of $(\cG, v)$.
    \end{inparaenum}
\end{restatable}

Then by Corollary ~\ref{cor:tree_model},
a satisfiable $\psi$ has a tree model whose depth is bounded polynomially in the modal depth of $\psi$.
Applying Theorem~\ref{thm:epastar} completes the proof of Theorem~\ref{thm:nexp_olMMP}.
See Appendix~\ref{appx:nexp_olMMP}.

\myparagraph{Proof of Theorem~\ref{thm:nexp_hard_olSMMP}: $\nexp$-hardness of satisfiability for $\olSMMP$}

We reduce from the satisfiability problem for $\epastar$.
By Lemma~\ref{lemma:epastar_to_normal_form}, we may assume that the input $\epastar$ formula is in normal form.
The key observation is that the star-free part can be encoded directly using tests,
while each application of the Kleene star can be simulated by aggregating values over outgoing neighbors
using simple walk concatenations.
This yields a polynomial-time reduction from $\epastar$ satisfiability to $\olSMMP$ satisfiability.
See Appendix~\ref{appx:nexphard}.

\section{Discussion} \label{sec:conc}
In this work we provide logics that correspond to different flavors of graph neural network, including those that
use ordinary $\relu$ activations. For each variation, we provide a logic that captures  numerical expressiveness and  a logic that captures Boolean expressiveness, both locally and globally. For undirected graphs and local aggregation, we obtain an equivalence with
query languages in the $\mplang$ family, via prior results.  The resulting landscape includes four classes which have both logic-based and GNN-based characterizations.  We then provided new separation results for these classes, which can be read either at the level  of GNNs or logics. We also use the expressiveness equivalences to get new decidability results for static analysis problems.

Note that while we provide some equivalences that hold with both local and global summation, we do not provide a full picture of separation  for GNNs
with $\relu$ activation and global aggregation. We also leave open some  natural questions about separation. In particular, while we believe that all of our separation techniques can be extended to undirected graphs, the setting where $\mplang$ has been defined, we have not verified this in every case. We provide a discussion of the undirected case in Appendix \ref{app:undirected}.
Also note that our work deals only with colored graphs, or equivalently Boolean features. But languages like $\mplang$ and our walk-based two-sorted language extend naturally to rational- or real-valued features, an area where uniform expressiveness has seen less work (but see
\cite{ahvonen2024logical,grohe2024descriptive}).

Just prior to the submission of this article, we were made aware of recent unpublished work \cite[Section 4.2]{lutzetalsurvey} that also provides logical characterizations of $\relu$ GNNs, focusing mainly on Boolean expressiveness. In fact they give two languages, a modal logic
that exactly corresponds to $\relu$ GNNs in Boolean expressiveness, and a numerical logic, very similar to our full walk Presburger logic, that is shown to subsume $\relu$ GNNs in expressiveness.
It remains to do a full comparison of our $\prefixF$-walk approach with the logics proposed in \cite{lutzetalsurvey}.

\bibliographystyle{alpha}
\bibliography{references}

\newpage
\appendix
\section{Proof of Lemma~\ref{lemma:one_two_eq}: equivalence of the one and two-sorted presentations of the logic}

We recall the statement in the body that the one- and two-sorted languages are equivalent:

\restatelemma{\onetwoeq}

We first observe the following correspondence between semantics of one-sorted $\bgMMP$ and interpretation of two-sorted $\bgMMP$.
\begin{lemma}\label{lemma:one_two_trans_pres}
    Let $\ell \in \bbNpos$.
    For each $1 \le i \le \ell$, let $\varphi_i(x)$ and $\psi_i$
    be expressively equivalent one-sorted and two-sorted $\bgMMP$ formulas, respectively.

    Let $\epsilon_i(z, w) \in \set{E(z, w), E(w, z), \top}$
    and let $\dir_i$ be the corresponding modality,
    defined by:
    $\dir_i = \modalout$ if $\epsilon_i(z, w) = E(z, w)$;
    $\dir_i = \modalinc$ if $\epsilon_i(z, w) = E(w, z)$;
    $\dir_i = \modalglobal$ if $\epsilon_i(z, w) = \top$.

    Then, for every pointed structure $(\cG, v)$, we have
    \begin{equation*}
        \interp{
            \atomterm{\dir_1}{\psi_1}
            \concat \cdots \concat
            \atomterm{\dir_\ell}{\psi_\ell}
        }{\cG}{v} 
        \ =\ 
        \abs{
            \setc{
                (u_1, \ldots, u_\ell) \in V^\ell
            }{
                \cG \models
                \bigwedge_{i \in \intsinterval{\ell}}
                \epsilon_i(u_{i - 1}, u_i) \land \varphi_i(u_i)
            }
        },
    \end{equation*}
    where $u_0 := v$.
\end{lemma}

\begin{proof}
    The lemma follows from this calculation:
    \begin{equation*}
        \begin{aligned}
            &
            \abs{
                \setc{
                    (u_1, \ldots, u_\ell) \in V^\ell
                }{
                    \cG \models
                    \bigwedge_{i \in \intsinterval{\ell}}
                    \epsilon_i(u_{i - 1}, u_i) \land \varphi_i(u_i)
                }
            } \\
            \ =\ &
            \sum_{\setc{u_1 \in V}{\cG \models \epsilon_1(u_0, u_1) \land \varphi_1(u_1)}}
            \abs{
                \setc{
                    (u_2, \ldots, u_\ell) \in V^{\ell - 1}
                }{
                    \cG \models
                    \bigwedge_{i \in \intinterval{2}{\ell}}
                    \epsilon_i(u_{i - 1}, u_i) \land \varphi_i(u_i)
                }
            } \\
            \ =\ &
            \sum_{u_1 \in \nbr{\dir_1}(u_0)}
            \interp{\psi_1}{\cG}{u_1} \cdot
            \abs{
                \setc{
                    (u_2, \ldots, u_\ell) \in V^{\ell - 1}
                }{
                    \cG \models
                    \bigwedge_{i \in \intinterval{2}{\ell}}
                    \epsilon_i(u_{i - 1}, u_i) \land \varphi_i(u_i)
                }
            } \\
            \ =\ &
            \sum_{u_1 \in \nbr{\dir_1}(u_0)}
            \interp{\psi_1}{\cG}{u_1}
            \cdots
            \sum_{u_\ell \in \nbr{\dir_\ell}(u_{\ell - 1})}
            \interp{\psi_\ell}{\cG}{u_\ell} \\
            \ =\ &
            \interp{\atomterm{\dir_1}{\psi_1} \concat \cdots \concat \atomterm{\dir_\ell}{\psi_\ell}}{\cG}{v}.
        \end{aligned}
    \end{equation*}
\end{proof}

We are ready to prove Lemma~\ref{lemma:one_two_eq}.

\begin{proof}
    We prove both directions by translating formulas between the two syntaxes.

    \myparagraph{One-sorted to two-sorted}
    We proceed by structural induction on one-sorted $\bgMMP$ formulas.
    The cases of the truth constant, atomic formulas, and Boolean connectives are straightforward.
    For multi-hop modal Presburger quantifiers,
    we translate each counting expression into the corresponding walk concatenation,
    as established in Lemma~\ref{lemma:one_two_trans_pres}.
    The resulting two-sorted formula is expressively equivalent to the original formula.
    Since each counting expression is translated into a walk concatenation of linear size,
    the overall translation has polynomial size.

    \myparagraph{Two-sorted to one-sorted}
    Let $\psi$ be a two-sorted $\bgMMP$ formula.
    By Lemma~\ref{lemma:normal_mmp}, there exists an expressively equivalent
    $\modalself$-free two-sorted $\bgMMP$ formula $\psi'$ in normal form.

    In this normal form, every term is a linear combination of walk concatenations.
    By Lemma~\ref{lemma:one_two_trans_pres},
    each walk concatenation can be translated into the corresponding counting expression in the one-sorted syntax.
    The remaining Boolean connectives are translated directly.
    Thus, we obtain a one-sorted $\bgMMP$ formula expressively equivalent to $\psi'$,
    and hence to $\psi$.

    Since the $\modalself$-free normalization in Lemma~\ref{lemma:normal_mmp}
    may cause an exponential increase in size,
    the resulting one-sorted formula may be exponentially larger than $\psi$.
\end{proof}

\newpage
\section{Proof of Lemma~\ref{lemma:common_denominator}: Common denominator of interpretations}

Recall the lemma:
\restatelemma{\commondenominator}

\begin{proof}
    For every $\bgMMP$ expression $\alpha$,
    let $D_\alpha$ be the product of the denominators of all rational coefficient occurrences in $\alpha$,
    with the empty product being $1$. Here, by a rational coefficient occurrence, we mean in any constant term or scalar product term $c \cdot T$. For a DAG represented $\alpha$,  we are taking a product for each node in the DAG representation, not duplicating for each incoming edge.

    We start by showing that $D_\alpha \interp{\alpha}{\cG}{v}$ is an integer
    for every $\bgMMP$ expression $\alpha$ and every pointed structure $(\cG, v)$.
    The proof proceeds by structural induction on $\alpha$.
    The claim holds trivially if $\alpha$ is a formula or a constant term.
    If $\alpha = c \cdot T$ with $c = p / q$,
    then $D_\alpha = q D_T$.
    By the induction hypothesis, we have
    $\interp{T}{\cG}{v} = (k/ D_T)$ for some $k \in \bbZ$.
    Therefore
    \begin{equation*}
        D_\alpha \cdot \interp{\alpha}{\cG}{v}
        \ =\ 
        qD_T \cdot (p / q) \cdot (k/ D_T)
        \ =\ 
        pk
    \end{equation*}
    is an integer.
    The cases of summation and walk concatenation follow directly from the induction hypothesis.

    The bit length of $D_\alpha$ is bounded by the total bit length of the rational constant occurrences in $\alpha$.
    Thus, $D_\alpha$ can be computed in time polynomial in $\size{\alpha}$.

\end{proof}

\newpage
\section{Proof of Lemma~\ref{lemma:normal_mmp}: normal form of two-sorted $\bgMMP$ formula}

We recall the normal form for formulas of $\bgMMP$ in the two-sorted syntax:

\normalform*

We also recall the statement of the normal form results from the body:

\restatelemma{\normalmmp}

We recall a standard notion of \emph{term equivalence}.

\begin{definition}[Term equivalence]
    Two terms $T_1$ and $T_2$ are \emph{equivalent},
    denoted by $T_1 \equiv T_2$,
    if for every pointed structure $(\cG, v)$,
    $\interp{T_1}{\cG}{v} = \interp{T_2}{\cG}{v}$.
\end{definition}

\begin{lemma} \label{lemma:term_eq}
    The following term equivalences hold.
    \begin{compactitem}
        \item \itemtitle{Constant multiplication}
            \begin{equation*}
                c_1 \cdot (c_2 \cdot T)
                \ \equiv\ 
                (c_1c_2) \cdot T
                \quad\text{and}\quad
                c \cdot (T_1 + T_2)
                \ \equiv\ 
                c \cdot T_1 + c \cdot T_2.
            \end{equation*}

        \item \itemtitle{Walk concatenation}
            \begin{equation*}
                \begin{aligned}
                    \atomterm{\dir}{\varphi} \concat c
                    \ \equiv\ &
                    c \cdot \atomterm{\dir}{\varphi} \\
                    \atomterm{\dir}{\varphi} \concat (c \cdot T)
                    \ \equiv\ &
                    c \cdot (\atomterm{\dir}{\varphi} \concat T) \\
                    \atomterm{\dir}{\varphi} \concat (T_1 + T_2)
                    \ \equiv\ &
                    (\atomterm{\dir}{\varphi} \concat T_1) + (\atomterm{\dir}{\varphi} \concat T_2).
                \end{aligned}
            \end{equation*}

        \item \itemtitle{Walk concatenation of modality $\modalself$}
            \begin{equation*}
                \atomterm{\dir}{\varphi_1} \concat (\atomterm{\modalself}{\varphi_2} \concat T)
                \ \equiv\ 
                \atomterm{\dir}{\varphi_1 \land \varphi_2} \concat T.
            \end{equation*}
    \end{compactitem}
    Here $c, c_1, c_2 \in \bbQ$, $\varphi, \varphi_1, \varphi_2$ are formulas, $T, T_1, T_2$ are terms, and $\dir$ is a modality.
\end{lemma}

\begin{proof}
    We only show the equivalences of walk concatenation of modality $\modalself$,
    and others are straightforward.

    Let $(\cG, v)$ be a pointed structure.
    By definition of interpretation, it holds that
    \begin{equation*}
        \begin{aligned}
            \interp{\atomterm{\dir}{\varphi_1} \concat (\atomterm{\modalself}{\varphi_2} \concat T)}{\cG}{v}
            \ =\ &
            \sum_{u \in \nbr{\dir}(v)} \interp{\varphi_1}{\cG}{u} \cdot \interp{\atomterm{\modalself}{\varphi_2} \concat T}{\cG}{u} \\
            \ =\ &
            \sum_{u \in \nbr{\dir}(v)} \interp{\varphi_1}{\cG}{u} \cdot \left(\interp{\varphi_2}{\cG}{u} \cdot \interp{T}{\cG}{u}\right) \\
            \ =\ &
            \sum_{u \in \nbr{\dir}(v)} \interp{\varphi_1 \land \varphi_2}{\cG}{u} \cdot \interp{T}{\cG}{u} \\
            \ =\ &
            \interp{\atomterm{\dir}{\varphi_1 \land \varphi_2} \concat T}{\cG}{v}.
        \end{aligned}
    \end{equation*}
\end{proof}

By repeatedly applying term equivalences in Lemma~\ref{lemma:term_eq},
we obtain the following normal form of terms.
\begin{lemma}[Normal form of terms] \label{lemma:normal_term}
    Every term $T$ can be transformed into an equivalent term in the following \emph{normal form}:
    \begin{equation*}
        \sum_{i \in \intsinterval{k}}
        \lambda_i \cdot T_i + \delta,
    \end{equation*}
    where $k \in \bbN$, $\lambda_i, \delta \in \bbQ$, and $T_i := \atomterm{\dir^i_1}{\varphi^i_1} \concat \cdots \concat \atomterm{\dir^i_{t_i}}{\varphi^i_{t_i}}$,
    with each $\varphi^i_j$ being a formula,
    and each $\dir^i_j$ being a modality.
    Moreover, the modality $\modalself$ may occur only as the first modality in each concatenation.
    In particular, $\dir^i_j \in \set{\modalout, \modalinc, \modalglobal}$
    for every $1 \le i \le k$ and $2 \le j \le t_i$.

    Moreover, if $T$ is represented as a syntax tree,
    the construction can be carried out in polynomial time.
\end{lemma}

Finally, we are ready to prove Lemma \ref{lemma:normal_mmp}.

\begin{proof}
    Recall that, by Lemma~\ref{lemma:normal_term},
    we may assume without loss of generality that each test is of the form
    \begin{equation*}
        \sum_{i \in \intsinterval{k}}
        \lambda_i \cdot T_i
        + \delta
        \ \ge\ 0,
    \end{equation*}
    where $\lambda_i, \delta \in \bbQ$ and $T_i := \atomterm{\dir^i_1}{\varphi^i_1} \concat \cdots \concat \atomterm{\dir^i_{t_i}}{\varphi^i_{t_i}}$,
    with each $\varphi^i_j$ being a formula,
    and each $\dir^i_j$ being a modality.
    Moreover, the modality $\modalself$ may occur only as the first modality in each concatenation.

    We next eliminate the denominators by multiplying all coefficients and the constant term by a common positive denominator.
    Let $D \in \bbNpos$ be the least common multiple of the denominators of $\lambda_i$ for all $1 \le i \le k$ and $\delta$.
    Since $D > 0$, the test is equivalent to
    \begin{equation*}
        \sum_{i \in \intsinterval{k}}
        \lambda'_i \cdot T_i
        + \delta'
        \ \ge\ 0,
    \end{equation*}
    where $\lambda'_i := D\lambda_i$ and $\delta' := D\delta$.
    Clearly, all coefficients $\lambda'_i$ and the constant $\delta'$ are integers.

    Finally, we eliminate occurrences of the modality $\modalself$ one by one using the following equivalence,
    possibly with an exponential increase in size.
    Without loss of generality, suppose that $\dir^1_1$ is $\modalself$.
    If $t_1 = 1$, then the test is equivalent to
    \begin{equation*}
        \left(
            \varphi^1_1 \to
            \left(
                \lambda'_1
                +
                \sum_{i \in \intinterval{2}{k}} \lambda'_i \cdot T_i
                + \delta'
                \ \ge\ 0
            \right)
        \right)
        \land
        \left(
            \neg\varphi^1_1 \to
            \left(
                \sum_{i \in \intinterval{2}{k}} \lambda'_i \cdot T_i
                + \delta'
                \ \ge\ 0
            \right)
        \right).
    \end{equation*}
    Otherwise if $t_1 > 1$,
    the test is equivalent to
    \begin{equation*}
        \left(
            \varphi^1_1 \to
            \left(
                \lambda'_1 \cdot
                (\atomterm{\dir^1_2}{\varphi^1_2} \concat \cdots \concat \atomterm{\dir^1_{t_1}}{\varphi^1_{t_1}})
                +
                \sum_{i \in \intinterval{2}{k}} \lambda'_i \cdot T_i
                + \delta'
                \ \ge\ 0
            \right)
        \right)
        \land
        \left(
            \neg\varphi^1_1 \to
            \left(
                \sum_{i \in \intinterval{2}{k}} \lambda'_i \cdot T_i
                + \delta'
                \ \ge\ 0
            \right)
        \right).
    \end{equation*}
    By repeatedly applying this equivalence,
    we obtain an equivalent formula in which every test is in the normal form.
\end{proof}

\newpage
\section{Proof of Lemma~\ref{lemma:term_encode_act}: representing functions by walk concatenation}


Recall that Lemma \ref{lemma:term_encode_act} stated a basic property related to encoding functions by operators in $\bgMMP$:

\restatelemma{\termencodeact}

\begin{proof}
    \hfill
    \begin{compactenum}
        \item
            For the first equality,
            it follows from the definition of interpretation directly.

        \item
            For the second equality,
            by the definition of interpretation, the first equality, and Lemma~\ref{lemma:act_equiv},
            it holds that
            \begin{equation*}
                \begin{aligned}
                    \interp{\atomterm{\dir}{T \ge 0} \concat T}{\cG}{v}
                    \ =\ &
                    \sum_{u \in \nbr{\dir}(v)} \interp{T \ge 0}{\cG}{u} \cdot \interp{T}{\cG}{u} \\
                    \ =\ &
                    \sum_{u \in \nbr{\dir}(v)} \unitp{\interp{T}{\cG}{u}} \cdot \interp{T}{\cG}{u} \\
                    \ =\ &
                    \sum_{u \in \nbr{\dir}(v)} \relup{\interp{T}{\cG}{u}}.
                \end{aligned}
            \end{equation*}

        \item
            For the third equality, by the definition of interpretation,
            $\interp{\varphi}{\cG}{v} \in \set{0, 1}$.
            We distinguish two cases.
            If $\interp{\varphi}{\cG}{v}=0$, then
            \begin{equation*}
                \unitp{\interp{\varphi}{\cG}{v} - 1}
                \ =\ 
                \unitp{-1}
                \ =\ 
                0.
            \end{equation*}
            Otherwise, $\interp{\varphi}{\cG}{v} = 1$, and hence
            \begin{equation*}
                \unitp{\interp{\varphi}{\cG}{v} - 1}
                \ =\ 
                \unitp{0}
                \ =\ 1.
            \end{equation*}
            Thus, the desired equality holds in both cases.
    \end{compactenum}
\end{proof}

\newpage
\section{Proofs in Section~\ref{sec:trans_gnn_to_logic}: translation from GNN to logic} \label{appx:trans_gnn_to_logic}

Recall the statement in the body that GNNs are equivalent in expressiveness to logics:

\GNNeqMMP*

In this section we focus on the translation from GNNs to logic.

\subsection{Translation from $\bghGNN$ to $\bgMMP$} \label{appx:trans_bghGNN_to_bgMMP}

Let $\cA$ be an $\bghGNN$ with coefficients as in Definition~\ref{def:gnn}.
We will construct $\bgMMP$ terms whose interpretations coincide with 
pre-features, gate sources, and features computed by $\cA$. 
The translation to $\bgMMP$ is provided in the following definition.

\begin{restatable}[$\transtermh{\ell}{i}$, $\transtermg{\ell}{i}$, and $\transterm{\ell}{i}$ for the translation from $\bghGNN$ to $\bgMMP$]{definition}{transtommp}\label{def:trans_MMP}
    For every $0 \le \ell \le L$, and for every $1 \le i \le \gnndim{\ell}$,
    we define terms $\transtermh{\ell}{i}$ (only for $\ell > 0$), $\transtermg{\ell}{i}$ (only for $\ell > 0$), and $\transterm{\ell}{i}$ inductively.
   
    For the base case $\ell = 0$, we set $\transterm{0}{i} := \atomterm{\modalself}{U_i}$.
    For the induction step $1 \le \ell \le L$,
    we define $\transtermh{\ell}{i}$ by
    \begin{equation*}
        \sum_{j \in \intsinterval{\gnndim{\ell - 1}}}
        \left(
            \matidx{\coefC{\ell}}{i}{j} \cdot \transterm{\ell - 1}{j} 
            +
            \sum_{\dir \in \set{\out, \inc}}
            \matidx{\coefA{\ell}{\dir}}{i}{j} \cdot \atomterm{\dir}{\top} \concat \transterm{\ell - 1}{j}
            +
            \matidx{\coefR{\ell}}{i}{j} \cdot \atomterm{\modalglobal}{\top} \concat \transterm{\ell - 1}{j}
        \right)
        +
        \vecidx{\coefb{\ell}}{i}.
    \end{equation*}
    We obtain $\transtermg{\ell}{i}$ from $\transtermh{\ell}{i}$ by replacing
    $\coefC{\ell}$, $\coefA{\ell}{\dir}$, $\coefR{\ell}$, and $\coefb{\ell}$ with
    $\coefCg{\ell}$, $\coefAg{\ell}{\dir}$, $\coefRg{\ell}$, and $\coefbg{\ell}$, respectively.
    Finally, we set $\transterm{\ell}{j} := \atomterm{\modalself}{\transtermg{\ell}{j} \ge 0} \concat \transtermh{\ell}{j}$.

    Note that, in the DAG representation, for every
    $1 \le \ell' < \ell$ and $1 \le j \le \gnndim{\ell'}$,
    each $\transterm{\ell'}{j}$ is represented by a single shared node.
    Consequently, the size of $\transterm{\ell}{i}$ is polynomial
    in the size of the GNN $\cA$. 
    Thus, the construction takes only time polynomial in the size of the GNN $\cA$.
\end{restatable}

We emphasize that although the construction is simple, the result is still surprising: we are translating from a  language that includes
a summation operator that can take unbounded values, to a language where we only take counts of walks.

The construction in Definition~\ref{def:trans_MMP} guarantees the following invariant.
\begin{restatable}{lemma}{transtommpinv}\label{lemma:trans_to_MMP}
    For every pointed structure $(\cG, v)$,
    $0 \le \ell \le L$, and
    $1 \le i \le \gnndim{\ell}$,
    it holds that
    \begin{equation*}
        \interp{\transtermg{\ell}{i}}{\cG}{v}
        \ =\ 
        \gate{\ell}_i(v),
        \quad
        \interp{\transtermh{\ell}{i}}{\cG}{v}
        \ =\ 
        \prefeat{\ell}_i(v),
        \quad\text{and}\quad
        \interp{\transterm{\ell}{i}}{\cG}{v}
        \ =\ 
        \feat{\ell}_i(v),
    \end{equation*}
    where the first two equalities hold only for $\ell > 0$,
    and $\feat{\ell}_i(v)$ is the $i^{th}$ component of the $\ell^{th}$ feature vector of $v$ from Def. \ref{def:prefeaturegatescorefeature}.
\end{restatable}

\begin{proof}
    We prove the lemma by induction on $\ell$.
    The base case $\ell = 0$ is straightforward.
    For the induction step $1 \le \ell \le L$,
    by induction hypothesis,
    we have
    \begin{equation*}
        \begin{aligned}
            &
            \interp{\transtermh{\ell}{i}}{\cG}{v} \\
            \ =\ &
            \sum_{j \in \intsinterval{\gnndim{\ell - 1}}}
            \left(
                \matidx{\coefC{\ell}}{i}{j} \interp{\transterm{\ell - 1}{j}}{\cG}{v}
                +
                \sum_{\dir \in \set{\out, \inc}}
                \matidx{\coefA{\ell}{\dir}}{i}{j} \sum_{u \in \nbr{\dir}(v)} \interp{\transterm{\ell - 1}{j}}{\cG}{u}
                +
                \matidx{\coefR{\ell}}{i}{j} \sum_{u \in G} \interp{\transterm{\ell - 1}{j}}{\cG}{u}
            \right)
            +
            \vecidx{\coefb{\ell}}{i} \\
            \ =\ &
            \sum_{j \in \intsinterval{\gnndim{\ell - 1}}}
            \left(
                \matidx{\coefC{\ell}}{i}{j} \feat{\ell - 1}_j(v)
                +
                \sum_{\dir \in \set{\out, \inc}}
                \matidx{\coefA{\ell}{\dir}}{i}{j} \sum_{u \in \nbr{\dir}(v)} \feat{\ell - 1}_j(u)
                +
                \matidx{\coefR{\ell}}{i}{j} \sum_{u \in G} \feat{\ell - 1}_j(u)
            \right)
            +
            \vecidx{\coefb{\ell}}{i} \\
            \ =\ &
            \vecidx{
                \coefC{\ell} \feat{\ell - 1}(v)
                +
                \sum_{\dir \in \set{\out, \inc}}
                \coefA{\ell}{\dir} \sum_{u \in \nbr{\dir}(v)} \feat{\ell - 1}(u)
                +
                \coefR{\ell} \sum_{u \in G} \feat{\ell - 1}(u)
                +
                \coefb{\ell}
            }{i} \\
            \ =\ &
            \prefeat{\ell}_i(v).
        \end{aligned}
    \end{equation*}
    An analogous calculation shows that
    $\interp{\transtermg{\ell}{i}}{\cG}{v} = \gate{\ell}_i(v)$.
    Moreover, by Lemma~\ref{lemma:term_encode_act}, we have
    \begin{equation*}
        \interp{\transterm{\ell}{i}}{\cG}{v}
        \ =\ 
        \interp{\atomterm{\modalself}{\transtermg{\ell}{i} \ge 0}}{\cG}{v} \cdot \interp{\transtermh{\ell}{i}}{\cG}{v}
        \ =\ 
        \unitp{\gate{\ell}_i(v)} \cdot \prefeat{\ell}_i(v)
        \ =\ 
        \feat{\ell}_i(v).
    \end{equation*}
\end{proof}

Finally we have the following lemma, 
which implies $\bghGNN \exple \bgMMP$ both for Boolean and numerical semantics.
\begin{restatable}{lemma}{hgnnlemmp}\label{lemma:HGNN_le_MMP}
    For every pointed structure $(\cG, v)$,
    it holds that:
    \begin{inparaenum}
        \item
            $\cA$ accepts $(\cG, v)$ if and only if $(\cG, v) \models (\transterm{L}{1} \ge 0.5)$.
        \item
            $\cA(\cG, v) = \interp{\transtermh{L}{1}}{\cG}{v}$;
    \end{inparaenum}
\end{restatable}
\begin{proof}
    By Lemma~\ref{lemma:trans_to_MMP},
    we have
    \begin{equation*}
        \cA \text{ accepts } (\cG,v)
        \quad\Longleftrightarrow\quad
        \feat{L}_1(v) \ge 0.5 
        \quad\Longleftrightarrow\quad
        (\cG, v) \models (\transterm{L}{1} \ge 0.5).
    \end{equation*}
    Moreover,
    \begin{equation*}
        \cA(\cG, v)
        \ =\ 
        \prefeat{L}_1(v)
        \ =\ 
        \interp{\transtermh{L}{1}}{\cG}{v}.
    \end{equation*}
\end{proof}

\subsection{Translation from $\bgrlGNN$ to $\bgFMMP$}
We next consider a $\bgrlGNN$ $\cA'$ and construct terms whose interpretations coincide with pre-features and features computed by $\cA'$.
\begin{definition}[$\transtermhp{\ell}{i}$ and $\transtermp{\ell}{i}$ for the translation from $\bgrlGNN$ to $\bgFMMP$] \label{def:trans_FMMP}
    We define $\transtermhp{\ell}{i}$ analogous to $\transtermh{\ell}{i}$ in Definition~\ref{def:trans_MMP}.
    For $\transtermp{\ell}{i}$, the base case is also the same as $\transterm{\ell}{i}$ in Definition~\ref{def:trans_MMP}.
    For the induction step $1 \le \ell \le L$, we define
    $\transtermp{\ell}{i} := \atomterm{\modalself}{\transtermhp{\ell}{i} \ge 0} \concat \transtermhp{\ell}{i}$.

    Clearly $\transtermhp{\ell}{i}$ and $\transtermp{\ell}{i}$ are $\prefixF$-terms.
\end{definition}

We can prove the following property of $\transtermp{\ell}{i}$ analogous to Lemma~\ref{lemma:trans_to_MMP}.
\begin{lemma}
    For every pointed structure $(\cG, v)$,
    $0 \le \ell \le L$, and
    $1 \le i \le \gnndim{\ell}$,
    it holds that
    \begin{equation*}
        \interp{\transtermhp{\ell}{i}}{\cG}{v}
        \ =\ 
        \prefeat{\ell}_i(v)
        \quad\text{and}\quad
        \interp{\transtermp{\ell}{i}}{\cG}{v}
        \ =\ 
        \feat{\ell}_i(v),
    \end{equation*}
    where the first equality holds only for $\ell > 0$.
\end{lemma}

\begin{proof}
    The proof follows an argument similar to that of Lemma~\ref{lemma:trans_to_MMP}.
    For the inductive step $1 \le \ell \le L$,
    by an argument similar to that of Lemma~\ref{lemma:trans_to_MMP},
    we obtain $\interp{\transtermhp{\ell}{i}}{\cG}{v} = \prefeat{\ell}_i(v)$.
    By Lemma~\ref{lemma:term_encode_act} and the induction hypothesis, we have
    \begin{equation*}
        \interp{\transtermp{\ell}{i}}{\cG}{v}
        \ =\ 
        \interp{\atomterm{\modalself}{\transtermhp{\ell}{i} \ge 0} \concat \transtermhp{\ell}{i}}{\cG}{v}
        \ =\ 
        \relup{\prefeat{\ell}_i(v)}
        \ =\ 
        \feat{\ell}_i(v).
    \end{equation*}
\end{proof}

Thus by an argument analogous to the translation from $\bghGNN$ to $\bgMMP$,
we obtain
\begin{equation*}
    \bgrlGNN \exple \bgFMMP,
\end{equation*}
with a polynomial-time  translation.

\subsection{Translation from $\bgtrliGNN$ to $\bgSMMP$}
In the previous two cases we constructed terms whose interpretations coincide with the corresponding feature values.
In this case, for each fixed feature value, we construct a formula that holds if and only if the corresponding feature takes that value.
The correctness of this construction relies on the fact that \emph{the feature values computed by a fixed $\bgtrliGNN$ lie on a discrete lattice}. This is a rough analog of the fact (from \cite{ourtocl})  that for the simplest class --- $\trrelu$ GNNs or $\onebgMMP$ --- the set of possible values is finite.
Extending the argument of~\cite[Lemma 4.4]{ourtocl},
we obtain the following lemma.
\begin{lemma} \label{lemma:weak_spectrum}
    For every $\bgtrliGNN$ with $L$ layers,
    there exist positive integers $\capa{1},\ldots,\capa{L}$ such that,
    for every graph $\cG$, vertex $v$ in $\cG$, and layer $1 \le \ell \le L$,
    $\capa{\ell} \cdot \prefeat{\ell}(v)$
    is an integer vector.
\end{lemma}

\begin{definition}[$\transtermhpp{\ell}{i}$ and $\transtermpp{\ell}{i}$ for the translation from $\bgtrliGNN$ to $\bgSMMP$] \label{def:trans_SMMP}
    We define $\transtermhpp{\ell}{i}$ analogously to $\transtermh{\ell}{i}$ in Definition~\ref{def:trans_MMP}.
    For $\transtermpp{\ell}{i}$, the base case is also the same as $\transterm{\ell}{i}$ in Definition~\ref{def:trans_MMP}.
    For the induction step $1 \le \ell \le L$, we define it according to $\act{\ell}$, the activation function of layer $\ell$.
    \begin{compactitem}
        \item \itemtitle{$\id$}
            We define
                $\transtermpp{\ell}{i}
                \ :=\ 
                \transtermhpp{\ell}{i}$.

        \item \itemtitle{$\trrelu$}
            For each $1 \le t < \capa{\ell}$, let $q_t := t / \capa{\ell}$.
            We define
            \begin{equation*}
                \transtermpp{\ell}{i}
                \ :=\ 
                \sum_{t \in \intsinterval{\capa{\ell} - 1}}
                \left(
                    q_t \cdot
                    \atomterm{\modalself}{
                        \transtermhpp{\ell}{i}=q_t
                    }
                \right)
                +
                \atomterm{\modalself}{
                    \transtermhpp{\ell}{i}\ge 1
                }.
            \end{equation*}
    \end{compactitem}

    Clearly $\transtermhpp{\ell}{i}$ and $\transtermpp{\ell}{i}$ are $\prefixS$-terms.
\end{definition}

We can prove the following property of $\transtermpp{\ell}{i}$, analogous to Lemma~\ref{lemma:trans_to_MMP}.
\begin{lemma}
    For every pointed structure $(\cG, v)$,
    $0 \le \ell \le L$, and
    $1 \le i \le \gnndim{\ell}$,
    it holds that
    \begin{equation*}
        \interp{\transtermhpp{\ell}{i}}{\cG}{v}
        \ =\ 
        \prefeat{\ell}_i(v)
        \quad\text{and}\quad
        \interp{\transtermpp{\ell}{i}}{\cG}{v}
        \ =\ 
        \feat{\ell}_i(v),
    \end{equation*}
    where the first equality holds only for $\ell > 0$.
\end{lemma}

\begin{proof}
    The proof follows an argument similar to that of Lemma~\ref{lemma:trans_to_MMP}.
    For the inductive step $1 \le \ell \le L$,
    we verify the invariant for $\transtermpp{\ell}{i}$
    distinguishing $\act{\ell}$, the activation function of the layer $\ell$.
    \begin{compactitem}
        \item \itemtitle{$\id$}
            By the definition of interpretation,
            we have
            \begin{equation*}
                \interp{\transtermpp{\ell}{i}}{\cG}{v}
                \ =\ 
                \interp{\transtermhpp{\ell}{i}}{\cG}{v}
                \ =\ 
                \prefeat{\ell}_i(v)
                \ =\ 
                \idp{\prefeat{\ell}_i(v)}
                \ =\ 
                \feat{\ell}_i(v).
            \end{equation*}

        \item \itemtitle{$\trrelu$}
            By Lemma~\ref{lemma:weak_spectrum},
            there exists $s \in \bbZ$ such that
            $\prefeat{\ell}_i(v) = s / \capa{\ell}$.
            Note that by the induction hypothesis,
            $\interp{\transtermhpp{\ell}{i}}{\cG}{v} = \prefeat{\ell}_i(v)$.

            We distinguish three cases.
            \begin{compactitem}
                \item \itemtitle{$s \le 0$}
                    We have $\feat{\ell}_i(v) = 0$.
                    On the other hand,
                    none of $(\transtermhpp{\ell}{i} = q_t)$ for $1 \le t < \capa{\ell}$ or $(\transtermhpp{\ell}{i} \ge 1)$ holds at $v$.
                    Hence,
                    \begin{equation*}
                        \interp{\transtermpp{\ell}{i}}{\cG}{v}
                        \ =\ 
                        \sum_{t \in \intsinterval{\capa{\ell} - 1}} \left(q_t \cdot 0\right) + 0
                        \ =\ 0.
                    \end{equation*}

                \item \itemtitle{$1 \le s < \capa{\ell}$}
                    We have $\feat{\ell}_i(v) = q_s$.
                    On the other hand,
                    only $(\transtermhpp{\ell}{i} = q_s)$ holds at $v$.
                    Therefore,
                    \begin{equation*}
                        \interp{\transtermpp{\ell}{i}}{\cG}{v}
                        \ =\ 
                        \sum_{t \in \intsinterval{s - 1}} \left(q_t \cdot 0\right) +
                        (q_s \cdot 1) +
                        \sum_{t \in \intinterval{s + 1}{\capa{\ell} - 1}} \left(q_t \cdot 0\right) +
                        0
                        \ =\ 
                        q_s.
                    \end{equation*}

                \item \itemtitle{$s \ge \capa{\ell}$}
                    We have $\feat{\ell}_i(v)=1$.
                    On the other hand,
                    only $(\transtermhpp{\ell}{i} \ge 1)$ holds at $v$.
                    Hence,
                    \begin{equation*}
                        \interp{\transtermpp{\ell}{i}}{\cG}{v}
                        \ =\ 
                        \sum_{t \in \intsinterval{\capa{\ell} - 1}} \left(q_t \cdot 0\right) + 1
                        \ =\ 1.
                    \end{equation*}
            \end{compactitem}
    \end{compactitem}
\end{proof}

Thus, by an argument analogous to the translation from $\bghGNN$ to $\bgMMP$,
we obtain
\begin{equation*}
    \bgtrliGNN \exple \bgSMMP.
\end{equation*}
However, the translation may incur an exponential increase in size,
since it requires enumerating all possible feature values. This blow-up will not impact any of our static analysis results.
We explain this for our $\nexptime$ upper bounds for (outgoing-only, local) GNNs. This argument proceeds by doing a GNN-to-logic translation within the largest class: that is, from
$\olhGNN$ to $\olMMP$. This translation is polynomial time, and thus once we prove a $\nexptime$ upper bound at the level of logic,
we get it for the GNNs.

\subsection{Translation from $\bgtrlGNN$ to $\onebgMMP$}
Recall the construction of the translation from $\bgtrliGNN$ to $\bgSMMP$ in Definition~\ref{def:trans_SMMP}.
In the absence of $\id$ activations, all aggregated features
are linear combinations of self indicators. 
Hence, if the input GNN belongs to $\bgtrlGNN$, the resulting formula 
can be rewritten to use only  basic walk concatenations and therefore belongs to $\onebgMMP$.
Every feature term constructed  is a linear combination of terms that apply a self modality to a subformula.
This also holds for the initial feature terms. Thus, using the basic identity
\[ \#^\Delta[\top]\circ
\left(\sum_{j=1}^{k}c_j\cdot \#^{\mathrm{self}}[\varphi_j]\right)
\equiv
\sum_{j=1}^{k}c_j\cdot\#^\Delta[\varphi_j].
\]
we obtain an expression with only basic walk concatenations.

The correctness of the translation follows by an argument analogous to that for the translation from $\bgtrliGNN$ to $\bgSMMP$.
Consequently, we obtain
\begin{equation*}
    \bgtrlGNN \exple \onebgMMP
\end{equation*}
with an effective (although exponential time) translation.

Thus we have completed the proof of the GNN-to-logic direction of Theorem \ref{thm:GNN_eq_MMP}.
Note that the Boolean expressive equivalence between $\bgtrlGNN$ and $\onebgMMP$ was previously established in ~\cite[Corollary 4.15]{ourtocl}.

\newpage 
\section{Proofs from Section~\ref{sec:trans_logic_to_gnn}: translation from logic to GNN} \label{appx:trans_logic_to_gnn}

Recall again the statement about expressive equivalence:

\GNNeqMMP*

In this section, we will focus on the direction of Theorem \ref{thm:GNN_eq_MMP} from \emph{logic to GNNs}.

Recall that, by Lemma~\ref{lemma:act_equiv},
we have $\relup{x}=\unitp{x}\cdot x$,
where $\unitp{x}$ denotes the unit step function.
Thus, the $\relu$ activation can be simulated by hard-gating.
Moreover, both $\trrelu$ and $\id$ can be expressed using $\relu$.

Recall also that our GNNs use \emph{uniform activations},
meaning that all feature coordinates within a layer use the same activation function or hard-gating mechanism,
although different layers may use different ones.
We extend this notion to \emph{non-uniform activation GNNs},
where each feature coordinate may independently use an activation function or a hard-gating mechanism.
The following lemma shows that this extension does not increase expressive power.

\begin{lemma}\label{lemma:gnn_ext_act}
    The following expressive equivalences hold under both Boolean and numerical semantics:
    \begin{compactenum}
        \item
            Non-uniform activation $\bghrltrliGNN$s and $\bghGNN$s are expressively equivalent.
        \item
            Non-uniform activation $\bgrltrliGNN$s and $\bgrlGNN$s are expressively equivalent.
        \item
            Non-uniform activation $\bgtrliGNN$s and $\bgtrliGNN$s are expressively equivalent.
    \end{compactenum}
\end{lemma}

\begin{proof}
    \hfill
    \begin{compactenum}
        \item
            One direction is immediate, since every $\bghGNN$
            is also a non-uniform activation\\$\bghrltrliGNN$.

            For the converse, suppose that $\cA$ is an $L$-layer
            non-uniform activation\\$\bghrltrliGNN$.
            We first consider Boolean equivalence.
            We construct a $2L$-layer $\bghGNN$ $\cB$
            by simulating each layer of $\cA$ with two layers of $\cB$.
            For every $1\le\ell\le L$, we set
            \begin{equation*}
                \gnndim{2\ell-1}_\cB
                \ =\ 
                \gnndim{2\ell}_\cB
                \ :=\ 
                \gnndim{\ell}_\cA.
            \end{equation*}

            Fix $1\le\ell\le L$.
            For every $1\le i\le\gnndim{\ell}_\cA$,
            we define the pre-feature and gate source coefficients of $\cB$
            according to the mechanism used by coordinate $i$ of $\cA$ at layer $\ell$.

            In the layer $2\ell-1$ of $\cB$, we distinguish the following cases:
            \begin{compactitem}
            \item \itemtitle{$\id$}
                We copy the pre-feature coefficients from coordinate $i$ of layer $\ell$ in $\cA$
                and set the gate source to the constant $1$.

            \item \itemtitle{$\relu$}
                We copy the pre-feature coefficients from coordinate $i$ of layer $\ell$ in $\cA$
                and set the gate coefficients equal to the copied pre-feature coefficients.

            \item \itemtitle{$\trrelu$}
                We negate the pre-feature coefficients from coordinate $i$ of layer $\ell$ in $\cA$
                and replace the pre-feature bias $b$ with $1-b$.
                We then set the gate coefficients equal to these modified pre-feature coefficients.

            \item \itemtitle{Hard-gating}
                We copy both the pre-feature and gate coefficients from coordinate $i$ of layer $\ell$ in $\cA$.
            \end{compactitem}

            By Lemma~\ref{lemma:act_equiv}, the first layer
            therefore satisfies
            \begin{equation*}
                \feat{2\ell-1}_{\cB,i}(v)
                \ =\ 
                \begin{cases}
                    \prefeat{\ell}_{\cA,i}(v),
                        &\text{if $\id$ is used by coordinate $i$ of $\cA$ at layer $\ell$},\\
                    \relup{\prefeat{\ell}_{\cA,i}(v)},
                        &\text{if $\relu$ is used},\\
                    \relup{1-\prefeat{\ell}_{\cA,i}(v)},
                        &\text{if $\trrelu$ is used},\\
                    \unitp{\gate{\ell}_{\cA,i}(v)}
                    \cdot\prefeat{\ell}_{\cA,i}(v),
                        &\text{if hard-gating is used}.
                \end{cases}
            \end{equation*}

            In the second layer $2\ell$, we use no neighborhood
            or global aggregation.
            For coordinates using $\id$, $\relu$, or hard-gating,
            we set the self coefficient to $1$, the bias to $0$,
            and the gate to the constant $1$, thereby preserving
            their values.

            For coordinates using $\trrelu$,
            we set the self coefficient to $-1$, the bias to $1$,
            and choose the gate coefficients to coincide with
            these pre-feature coefficients.
            Thus, the second layer computes
            \begin{equation*}
                \begin{aligned}
                    \feat{2\ell}_{\cB,i}(v)
                    \ =\ &
                    \begin{cases}
                        \feat{2\ell-1}_{\cB,i}(v),
                            &\text{if $\id$, $\relu$, or hard-gating is used},\\
                        \relup{
                            1-\feat{2\ell-1}_{\cB,i}(v)
                        },
                            &\text{if $\trrelu$ is used}
                    \end{cases}\\
                    \ =\ &
                    \feat{\ell}_{\cA,i}(v),
                \end{aligned}
            \end{equation*}
            where the last equality follows from Lemma~\ref{lemma:act_equiv}.

            It follows by induction on $\ell$ that,
            for every pointed graph $(\cG,v)$
            and every $0\le\ell\le L$,
            \begin{equation*}
                \feat{2\ell}_\cB(v)
                \ =\ 
                \feat{\ell}_\cA(v).
            \end{equation*}
            Hence, $\cA$ and $\cB$ are expressively equivalent
            under Boolean semantics.

            For numerical equivalence, we modify the construction of the final two layers to ensure that
            \begin{equation*}
                \prefeat{2L}_{\cB,i}(v)
                \ =\ 
                \feat{2L-1}_{\cB,i}(v)
                \ =\ 
                \prefeat{2L-1}_{\cB,i}(v)
                \ =\ 
                \prefeat{L}_{\cA,i}(v).
            \end{equation*}

        \item
            One direction is immediate, since every $\bgrlGNN$ is also a non-uniform activation $\bgrltrliGNN$.

For the converse, suppose that $\cA$ is an $L$-layer non-uniform activation $\bgrltrliGNN$.
We construct an $L$-layer $\bgrlGNN$ $\cB$, setting the dimensions of layer $\ell$ in $\cB$ to
$3$ times the dimension of layer $\ell$ in $\cA$ for $1\leq\ell<L$, 
and the dimension of the final layer to be $1$.

For every $1\leq\ell<L$, we choose the coefficients of $\cB$ so that
\[
\xi_{\mathcal B}^{(\ell)}(v)=
\begin{pmatrix}
\mathrm{ReLU}(\mathrm{pre}{\mathcal A}^{(\ell)}(v))\
\mathrm{ReLU}(-\mathrm{pre}{\mathcal A}^{(\ell)}(v))\
\mathrm{ReLU}(\mathrm{pre}_{\mathcal A}^{(\ell)}(v)-\mathbf 1)
\end{pmatrix}.
\]

By Lemma \ref{lemma:act_equiv}, we have
\[
\id(x)=\relu(x)-\relu(-x)
\]
and
\[
\trrelu(x)=\relu(x)-\relu(x-1).
\]
Consequently, each feature coordinate of $\cA$ can be recovered as a linear combination of the corresponding three coordinates of $\cB$. In particular, there exists a fixed matrix $M^{(\ell)}$, with entries in $\{-1,0,1\}$, such that
\[
\xi_{\cA}^{(\ell)}(v)
=M^{(\ell)}\xi_{\cB}^{(\ell)}(v).
\]
We also set $M^{(0)}$ to be the identity.

Since linear transformations commute with sum aggregation, the coefficients of layer $\ell$ of $\cA$, composed with $M^{(\ell-1)}$, yield a valid pre-feature computation on the features of layer $\ell-1$ of $\cB$. By taking three copies of this computation, negating the second and subtracting $1$ from each bias in the third, we obtain the desired invariant after applying ReLU. Thus, the invariant holds by induction on $\ell$.

For the final layer, we use the coefficients of the final layer of $\cA$, composed with $M^{(L-1)}$, without triplicating the feature coordinates. Hence,
\[
\mathrm{pre}{\cB,1}^{(L)}(v)
=\mathrm{pre}{\cA,1}^{(L)}(v),
\]
establishing numerical equivalence.

Moreover, for every activation function $f$ we consider in this result, we have $f(x)\geq \frac{1}{2}$ if and only if $x\geq \frac{1}{2}$. Thus, $\cA$ and $\cB$ are also  expressively equivalent under Boolean semantics.

The construction takes polynomial time and preserves the outgoing-only and local restrictions.
%
        \item
            One direction is immediate, since every $\bgtrliGNN$ is also a non-uniform activation $\bgtrliGNN$.

            For the converse, suppose that $\cA$ is an $L$-layer non-uniform activation $\bgtrliGNN$.
            We construct a uniform-activation $\bgtrliGNN$ $\cB$ in $L-1$ stages, followed by a final reconstruction and readout.

            At stage $\ell$, we recompute the identity-activated coordinates of the first $\ell - 1$ layers of $\cA$ using consecutive $\id$ layers,
            starting from the initial features and the previously stored $\trrelu$-activated coordinates.
            We then use a $\trrelu$ layer to compute and store the $\trrelu$-activated coordinates of layer $\ell$.

            Throughout the construction,
            we preserve the initial features and all previously computed $\trrelu$-activated coordinates.
            This is possible because their values lie in $[0,1]$, on which both $\id$ and $\trrelu$ act as the identity.
            The identity-activated coordinates need not be preserved, since they can be recomputed whenever required.

By induction on $\ell$, after stage $\ell$, all $\trrelu$-activated coordinates of the first $\ell$ layers of $\cA$, together with the initial features, are correctly stored. Indeed, during the reconstruction at stage $\ell$, the identity-activated coordinates of layer $j$ can be computed from the stored $\trrelu$-activated coordinates and the reconstructed identity-activated coordinates of layer $j-1$.
We perform the construction up to stage $L-1$. We then use $L-1$ consecutive id layers to reconstruct the identity-activated coordinates of the first $L-1$ layers of $\cA$, as in the reconstruction procedure above. Thus, all feature coordinates of layer $L-1$ of $\cA$ are available.

Finally, we use a scalar-output id layer with the coefficients and bias of the final layer of $\cA$,
acting on the reconstructed feature vector. If $K$ is the number of layers of $\cB$, then
the first component of the layer $K$ pre-feature of $\cB$ at $v$ equals the first component of
the layer $L$ pre-feature of $\cA$ at $v$.

This establishes numerical equivalence. Moreover, since $f(x)\geq \frac{1}{2}$ if and only if $x\geq \frac{1}{2}$ for both $f=\id$ and $f=\trrelu$, the construction also establishes Boolean equivalence.

Since stage $\ell$ requires at most $\ell$ layers, and the final reconstruction and readout require at most $L$ layers, the construction uses $O(L^2)$ layers. The feature dimension at each layer is bounded by the sum of the feature dimensions of $\cA$. Hence, the construction takes polynomial time and preserves the outgoing-only and local restrictions.


    \end{compactenum}
\end{proof}

To show the logic to GNN direction of Theorem \ref{thm:GNN_eq_MMP},  we construct a translation from $\bgMMP$ to $\bghrltrliGNN$.
We then show how restrictions on the formulas translate, under the same translation, to simpler GNN architectures.

Let $\psi$ be an $\bgMMP$ formula.
We enumerate all distinct subexpressions of $\psi$ as $\alpha_1, \ldots, \alpha_L$
such that if $\alpha_i$ is a proper subexpression of $\alpha_j$, then $i < j$.
The number of distinct subexpressions $L$ is bounded by $\abs{\psi}$.

We construct a non-uniform activation $\bghrltrliGNN$ $\cA_\psi$ with $2L + 1$ layers.
For $1 \le \ell \le 2L$, $\gnndim{\ell} = L + n$,
where $n$ is the number of unary predicates.

Although basic, $\prefixS$-, and $\prefixF$-walk concatenation are
special cases of general walk concatenation,
we treat them separately to facilitate reuse of the constructions in later sections.

\begin{definition}[$\cA_\psi$] \label{def:construct_HGNN}
    The construction proceeds through the enumeration.
    For $1 \le \ell \le L$,
    we compute feature coordinates associated with $\alpha_\ell$ at layer $2\ell - 1$ and $2\ell$,
    and preserve all previously computed coordinates using identity activations.

    We construct the feature coordinates corresponding to terms as follows.
    \begin{itemize}
        \item \itemtitle{Constant term}
            Suppose that $\alpha_i := c$.
            We set
            \begin{equation*}
                \feat{2\ell}_i(v)
                \ =\ c.
            \end{equation*}

        \item \itemtitle{Constant multiplication}
            Suppose that $\alpha_i := c\cdot T$,
            and let $j$ be the index of $T$.
            We set
            \begin{equation*}
                \feat{2\ell}_i(v)
                \ =\ 
                c \cdot \feat{2\ell - 1}_j(v)
            \end{equation*}

        \item \itemtitle{Summation}
            Suppose that $\alpha_i := T_1 + T_2$, and let $j_1$ and $j_2$ be the indices of $T_1$ and $T_2$, respectively.
            We set
            \begin{equation*}
                \feat{2\ell}_i(v)
                \ =\ 
                \feat{2\ell - 1}_{j_1}(v) +\feat{2\ell - 1}_{j_2}(v)
            \end{equation*}

        \item \itemtitle{Basic walk concatenation}
            Suppose that $\alpha_i := \atomterm{\dir}{\varphi}$, and let $j$ be the index of $\varphi$.
            We set
            \begin{equation*}
                \feat{2\ell}_i(v)
                \ =\ 
                \sum_{u \in \nbr{\dir}(v)}
                \feat{2\ell - 1}_j(u).
            \end{equation*}

        \item \itemtitle{$\prefixS$-walk concatenation}
            Suppose that $\alpha_i := \atomterm{\dir}{\top} \concat T$, and let $j$ be the index of $T$.
            We set
            \begin{equation*}
                \feat{2\ell}_i(v)
                \ =\ 
                \sum_{u \in \nbr{\dir}(v)} \feat{2\ell - 1}_j(u).
            \end{equation*}

        \item \itemtitle{$\prefixF$-walk concatenation}
            Suppose that $\alpha_i := \atomterm{\dir}{T \ge 0} \concat T$, and let $j$ be the index of $T$.
            We set
            \begin{equation*}
                \feat{2\ell - 1}_i(v)
                \ =\ 
                \relup{\feat{2\ell - 2}_j(v)}
                \quad\text{and}\quad
                \feat{2\ell}_i(v)
                \ =\ 
                \sum_{u \in \nbr{\dir}(v)} \feat{2\ell - 1}_i(u).
            \end{equation*}

        \item \itemtitle{General walk concatenation}
            Suppose that $\alpha_i := \atomterm{\dir}{\varphi} \concat T$, and let $j_\varphi$ and $j_T$ be the indices of $\varphi$ and $T$, respectively.
            We set
            \begin{equation*}
                \begin{aligned}
                    \feat{2\ell - 1}_i(v)
                    \ =\ &
                    \unitp{\feat{2\ell - 2}_{j_\varphi}(v) - 1} \cdot \feat{2\ell - 2}_{j_T}(v) \\
                    \feat{2\ell}_i(v)
                    \ =\ &
                    \sum_{u \in \nbr{\dir}(v)} \feat{2\ell - 1}_i(u).
                \end{aligned}
            \end{equation*}
    \end{itemize}
    We construct the feature coordinates corresponding to formulas as follows.
    \begin{itemize}
        \item \itemtitle{Truth constant}
            Suppose that $\alpha_i := \top$.
            We set
            \begin{equation*}
                \feat{2\ell}_i(v)
                \ =\ 
                1.
            \end{equation*}

        \item \itemtitle{Atomic formula}
            Suppose that $\alpha_i := U_t$ for some $1 \le t \le n$.
            We set
            \begin{equation*}
                \feat{2\ell}_i(v)
                \ =\ 
                \feat{2\ell - 1}_{L + t}(v).
            \end{equation*}

        \item \itemtitle{Negation}
            Suppose that $\alpha_i := \neg \alpha_j$.
            We set
            \begin{equation*}
                \feat{2\ell}_i(v)
                \ =\ 
                1 - \feat{2\ell - 1}_{j}(v).
            \end{equation*}

        \item \itemtitle{Conjunction}
            Suppose that $\alpha_i := \alpha_{j_1} \land \alpha_{j_2}$.
            We set
            \begin{equation*}
                \feat{2\ell}_i(v)
                \ =\ 
                \trrelup{\feat{2\ell - 1}_{j_1}(v) + \feat{2\ell - 1}_{j_2}(v) - 1}.
            \end{equation*}

        \item \itemtitle{Test}
            Suppose that $\alpha_i := (T \ge 0)$, and let $j$ be the index of $T$.
            We set
            \begin{equation*}
                \feat{2\ell}_i(v)
                \ =\ 
                \trrelup{D_\psi \feat{2\ell - 1}_j(v) + 1},
            \end{equation*}
            where $D_\psi$ is the constant obtained by applying Lemma~\ref{lemma:common_denominator} to $\psi$.
    \end{itemize}

    For every layer $1 \le \ell \le 2L$,
    we preserve the last $n$ feature coordinates
    by setting $\feat{\ell}_{L+i}(v) := \feat{0}_i(v)$ for each $1 \le i \le n$.

    At the final layer,
    we set $\feat{2L + 1}_1(v) := \feat{2L}_i(v)$,
    where $i$ is the index of $\psi$ in the enumeration.
\end{definition}

We prove that our construction satisfies the following invariant,
which relates the $i^{th}$ feature coordinate to the interpretation of $\alpha_i$.
\begin{lemma} \label{lemma:invariant_HGNN}
    Let $(\cG, v)$ be a pointed graph.
    For every $1 \le \ell \le L$,
    for every $2\ell \le \ell' \le 2L$,
    \begin{equation*}
        \feat{\ell'}_\ell(v)
        \ =\ 
        \interp{\alpha_\ell}{\cG}{v}.
    \end{equation*}
\end{lemma}

\begin{proof}
    We prove that the construction satisfies the desired invariant by induction on $\ell$, for $1 \le \ell \le L$.
    The cases of truth constant, atomic formulas, and Boolean connectives follow the standard arguments in~\cite{barceloGNN,ourtocl}.
    The cases of constant terms, constant multiplication, and summation are straightforward.
    We therefore focus on walk concatenation and test.
    \begin{itemize}
        \item \itemtitle{Basic walk concatenation}
            Suppose that $\alpha_\ell := \atomterm{\dir}{\varphi}$.
            Let $j$ be the index of $\varphi$.
            Note that $j < \ell$.

            By the induction hypothesis, for every vertex $u$ of $\cG$,
            \begin{equation*}
                \feat{2\ell - 1}_j(u)
                \ =\ 
                \interp{\varphi}{\cG}{u},
            \end{equation*}
            which implies that
            \begin{equation*}
                \feat{2\ell}_\ell(v)
                \ =\ 
                \sum_{u\in\nbr{\dir}(v)} \interp{\varphi}{\cG}{u}
                \ =\ 
                \sum_{u\in\nbr{\dir}(v)} \interp{\varphi}{\cG}{u} \cdot 1.
            \end{equation*}
            Hence, by the definition of interpretation,
            \begin{equation*}
                \feat{2\ell}_\ell(v)
                \ =\ 
                \interp{\atomterm{\dir}{\varphi}}{\cG}{v}.
            \end{equation*}
            Thus, the invariant also holds in this case.

        \item \itemtitle{$\prefixS$-walk concatenation}
            Suppose that $\alpha_\ell := \atomterm{\dir}{\top} \concat T$.
            Let $j$ be the index of $T$.
            Note that $j < \ell$.

            By the induction hypothesis, for every vertex $u$,
            \begin{equation*}
                \feat{2\ell - 1}_j(u)
                \ =\ 
                \interp{T}{\cG}{u},
            \end{equation*}
            which implies that
            \begin{equation*}
                \feat{2\ell}_\ell(v)
                \ =\ 
                \sum_{u\in\nbr{\dir}(v)} \interp{T}{\cG}{u}
                \ =\ 
                \sum_{u\in\nbr{\dir}(v)} \interp{\top}{\cG}{u} \cdot \interp{T}{\cG}{u}.
            \end{equation*}
            Hence, by the definition of interpretation,
            \begin{equation*}
                \feat{2\ell}_\ell(v)
                \ =\ 
                \interp{\atomterm{\dir}{\top}\concat T}{\cG}{v}.
            \end{equation*}
            Thus, the invariant also holds in this case.

        \item \itemtitle{$\prefixF$-walk concatenation}
            Suppose that $\alpha_\ell := \atomterm{\dir}{T \ge 0} \concat T$.
            Let $j$ be the index of $T$.
            Note that $j < \ell$.

            By the induction hypothesis,
            for every vertex $u$,
            \begin{equation*}
                \feat{2\ell - 2}_{j}(u)
                \ =\ 
                \interp{T}{\cG}{u},
            \end{equation*}
            which implies that
            \begin{equation*}
                \feat{2\ell - 1}_{\ell}(u)
                \ =\ 
                \relup{\interp{T}{\cG}{u}}
                \quad\text{and}\quad
                \feat{2\ell}_\ell(v)
                \ =\ 
                \sum_{u\in\nbr{\dir}(v)}
                \relup{\interp{T}{\cG}{u}}.
            \end{equation*}
            Hence, by Lemma~\ref{lemma:term_encode_act},
            \begin{equation*}
                \feat{2\ell}_\ell(v)
                \ =\ 
                \interp{\atomterm{\dir}{T \ge 0} \concat T}{\cG}{v}.
            \end{equation*}
            Thus, the invariant also holds in this case.

        \item \itemtitle{General walk concatenation}
            Suppose that $\alpha_\ell := \atomterm{\dir}{\varphi} \concat T$.
            Let $j_\varphi$ and $j_T$ be the indices of $\varphi$ and $T$, respectively.
            Note that $j_\varphi, j_T < \ell$.

            By the induction hypothesis,
            for every vertex $u$ in $\cG$,
            \begin{equation*}
                \feat{2\ell - 2}_{j_\varphi}(u)
                \ =\ 
                \interp{\varphi}{\cG}{u}
                \quad\text{and}\quad
                \feat{2\ell - 2}_{j_T}(u)
                \ =\ 
                \interp{T}{\cG}{u}.
            \end{equation*}
            By Lemma~\ref{lemma:term_encode_act},
            it holds that
            \begin{equation*}
                \begin{aligned}
                    \feat{2\ell - 1}_\ell(u)
                    \ =\ &
                    \unitp{\interp{\varphi}{\cG}{u} - 1} \cdot \interp{T}{\cG}{u}
                    \ =\ 
                    \interp{\varphi}{\cG}{u} \cdot \interp{T}{\cG}{u} \\
                    \feat{2\ell}_\ell(v)
                    \ =\ &
                    \sum_{u\in\nbr{\dir}(v)}
                    \interp{\varphi}{\cG}{u} \cdot \interp{T}{\cG}{u}.
                \end{aligned}
            \end{equation*}
            Hence, by the definition of interpretation,
            \begin{equation*}
                \feat{2\ell}_\ell(v)
                \ =\ 
                \interp{\atomterm{\dir}{\varphi} \concat T}{\cG}{v}.
            \end{equation*}
            Thus, the invariant also holds in this case.

        \item \itemtitle{Test}
            Suppose that $\alpha_\ell := (T \ge 0)$,
            and let $j$ be the index of $T$.
            Note that $j < \ell$.

            By the induction hypothesis,
            $\feat{2\ell - 1}_j(v) = \interp{T}{\cG}{v}$.
            By Lemma~\ref{lemma:common_denominator},
            we have $D_\psi \interp{T}{\cG}{v}$ is an integer.
            Therefore we have
            \begin{equation*}
                \feat{2\ell}_\ell(v)
                \ =\ 
                \trrelup{D_\psi\feat{2\ell - 1}_j(v) + 1}
                \ =\ 
                \begin{dcases}
                    1, & \text{if $\interp{T}{\cG}{v}\ge 0$}, \\
                    0, & \text{otherwise}.
                \end{dcases}
            \end{equation*}
            By the semantics of tests, this is equivalent to
            $\interp{T \ge 0}{\cG}{v}$.
            Thus, the invariant also holds in this case.
    \end{itemize}

    In every case, the newly computed coordinates satisfy the invariant,
    while the previously computed coordinates are preserved by identity activations.
    This completes the proof of the invariant.
\end{proof}

\begin{lemma} \label{lemma:MMP_le_HGNN}
    $\bgMMP \le \bghrltrliGNN$.
\end{lemma}

\begin{proof}
    We first focus on Boolean expressiveness.
    We claim that $\cA_\psi$ is an $\bghrltrliGNN$ expressively equivalent to $\psi$.

    For pointed structure $(\cG, v)$,
    by Lemma~\ref{lemma:invariant_HGNN},
    it holds that
    \begin{equation*}
        \feat{2L + 1}_1(v)
        \ =\ 
        \feat{2L}_i(v)
        \ =\ 
        \interp{\alpha_i}{\cG}{v}
        \ =\ 
        \interp{\psi}{\cG}{v},
    \end{equation*}
    where $i$ is the index of $\psi$ in the enumeration.
    Therefore, $\cA_\psi$ accepts $(\cG, v)$ if and only if $(\cG, v) \models \psi$.
    Hence, $\psi$ and  $\cA_\psi$ are expressively equivalent.

    For numerical expressiveness, consider a numerical term $T$ as the input to the construction in Definition~\ref{def:construct_HGNN}.
    By Lemma~\ref{lemma:invariant_HGNN}, the first feature coordinate of the final layer
    coincides with the interpretation of $T$.
    Moreover, the construction uses the identity activation in the final layer,
    so the pre-feature and feature values coincide,
    as required by the numerical semantics of GNNs.
\end{proof}

Combining Lemmas~\ref{lemma:gnn_ext_act} and~\ref{lemma:MMP_le_HGNN},
we obtain $\bgMMP \exple \bghGNN$ with a polynomial-size translation.

Note that the construction in Definition~\ref{def:construct_HGNN}
uses hard-gating only for general walk concatenations
and $\relu$ only for $\prefixF$-walk concatenations.

If the input formula $\psi$ belongs to $\bgFMMP$,
every walk concatenation is a basic, a $\prefixS$-, or a $\prefixF$-walk concatenation.
All can be implemented using $\relu$, $\trrelu$, and $\id$ activations, without hard-gating.
Hence, the resulting GNN $\cA_\psi$ belongs to $\bgrltrliGNN$.

If $\psi$ belongs to $\bgSMMP$,
every walk concatenation is either a basic or an $\prefixS$-walk concatenation,
which can be implemented using only $\trrelu$ and $\id$ activations.
Thus, the resulting GNN $\cA_\psi$ belongs to $\bgtrliGNN$.

Consequently, by Lemmas~\ref{lemma:gnn_ext_act} and~\ref{lemma:MMP_le_HGNN},
we obtain $\bgFMMP \exple \bgrlGNN$ and $\bgSMMP \exple \bgtrliGNN$,
both with polynomial-size translations.

\subsection{Translation from $\onebgMMP$ to $\bgtrlGNN$}
We distinguish between the translations under Boolean and numerical semantics.
Under Boolean semantics, the desired equivalence follows directly
from Remark~\ref{remark:mp2_equiv} and the expressiveness equivalence
between $\bgtrlGNN$ and $\MPtwo$ established in~\cite{ourtocl}.
We therefore focus on numerical expressiveness. Recall from Definition \ref{def:numericalbooleansemanticsgnn}  that this is based on the value of 
a distinguished component of a distinguished pre-feature in the final layer.
We will use intermediate features to capture subformulas of our input, and then in the final layer use a distinguished pre-feature to capture the final numerical value.

For every $\onebgMMP$ term $T$, by repeatedly applying
Lemma~\ref{lemma:term_eq}, we can obtain an expressively equivalent
term of the form
\begin{equation*}
    T
    \ =\ 
    \sum_{t\in\intsinterval{r}}
    \lambda_t\cdot
    \atomterm{\dir_t}{\varphi_t}
    +\delta,
\end{equation*}
where each $\varphi_t$ is a $\onebgMMP$ formula. We can also assume every subterm is normalized in the same way.

Without loss of generality,
let $T$ be a $\onebgMMP$ term in the above form.
We construct a numerically equivalent $\bgtrlGNN$ $\cA_T$ following the approach of~\cite{ourtocl}.
Let $\alpha_1, \ldots, \alpha_k$ be an enumeration of all distinct subformulas
occurring in $T$: formulas that are contained in $T$ syntactically. We require that the enumeration be topological: if
$\alpha_j$ is a subformula of $\alpha_i$ then $j \leq i$.
We construct $\cA_T$  
using $k$ feature coordinates to represent the subformulas
and the remaining $n$ coordinates to preserve the input features.
\begin{definition}[$\cA_T$]
    We construct $\cA_T$ inductively based on the enumeration $\alpha_1, \ldots, \alpha_k$.
    Let $L := k$. At layer $\ell$, for $1\leq\ell\leq L$, we compute the feature coordinate corresponding to $\alpha_\ell$, while preserving the initial features and all previously computed Boolean coordinates using $\trrelu$.  
 Since every proper subformula of $\alpha_\ell$ occurs earlier in the enumeration, all feature coordinates required to compute $\alpha_\ell$ are available at layer $\ell-1$.

    The cases of the truth constant, atomic formulas,
    negation, and conjunction follow the standard construction
    in Definition~\ref{def:construct_HGNN}.
    We focus on the case of a test.

    Suppose that
    \begin{equation*}
        \alpha_\ell
        :=
        \left(
            \sum_{t\in\intsinterval{r}}
            \lambda_t\cdot
            \atomterm{\dir_t}{\varphi_t}
            +\delta
        \right)\ge0.
    \end{equation*}
    For each $t$, let $\alpha_{j_t}$ be the corresponding subformula $\varphi_t$.

    We set the corresponding feature coordinate to
    \begin{equation*}
        \feat{\ell}_\ell(v)
        \ :=\ 
        \trrelup{
            D_T \cdot
            \left(
                \sum_{t \in \intsinterval{r}}
                \lambda_t \cdot \sum_{u \in \nbr{\dir_t}(v)} \feat{\ell - 1}_{j_t}(u)
                + \delta
            \right)
            + 1
        },
    \end{equation*}
    where $D_T$ is the constant obtained by applying Lemma~\ref{lemma:common_denominator} to $T$.

    For the last layer, we set
    \begin{equation*}
        \prefeat{L + 1}_1(v)
        \ :=\ 
        \sum_{t \in \intsinterval{r}}
        \lambda_t \cdot \sum_{u \in \nbr{\dir_t}(v)} \feat{L}_{j_t}(u)
        + \delta,
    \end{equation*}
    Recall that $\prefeat{L + 1}_1(v)$ is the first component of the $(L + 1)$-layer pre-feature of $v$.
\end{definition}
By an argument analogous to the proof of Lemma~\ref{lemma:invariant_HGNN},
we obtain the following correctness invariant for $\cA_T$.
\begin{lemma}
    Let $(\cG, v)$ be a pointed graph.
    For every  $1 \leq i \leq \ell' \leq L = k$,
    \begin{equation*}
        \feat{\ell'}_i(v)
        \ =\ 
        \interp{\alpha_i}{\cG}{v}.
    \end{equation*}

    Moreover, at the final layer,
    \begin{equation*}
        \prefeat{L+1}_1(v)
        \ =\ 
        \interp{T}{\cG}{v}.
    \end{equation*}
\end{lemma}
The lemma establishes the correctness of the construction under numerical semantics, completing the translation from $\onebgMMP$ to $\bgtrlGNN$.

\newpage
\section{Proof of Lemma~\ref{lemma:ego_invariant}: Locality of $\blMMP$ expressions over locally finite structures} \label{app:localityego}

Recall from the body that we mentioned one tool used in separation arguments: the use of locally-finite structures.
We repeat the definition here:

\begin{definition}[Locally finite structure] \label{def:locally finite}
A relational structure is locally finite if for every element of the structure, there are only finitely many neighbors of the element, where neighbors are the union of incoming and outgoing neighbors, as in
Definition \ref{def:neighbor}.
\end{definition}

The idea is to prove a separation result first for locally finite structures, and then
to transfer it to finite structures.

The transfer step will use the well-known notion of an \emph{ego structure},
which is the substructure induced by the vertices
within a given distance of a distinguished vertex.

\begin{definition}[Distance between vertices] \label{def:distance}
    Let $\cG$ be a structure and $u, v$ be vertices of $\cG$.
    The \emph{distance} between $u$ and $v$ in $\cG$
    is the length of a shortest path from $u$ to $v$,
    ignoring edge directions.
    If no such path exists, the distance is defined to be $\infty$.
\end{definition}

\begin{definition}[Ego structure] \label{def:ego}
    Let $(\cG, v)$ be a pointed structure and let $\ell \in \bbNpos$.
    The \emph{$\ell$-ego structure} of $(\cG, v)$
   is the substructure induced by the set of vertices $u$ of $\cG$ whose distance from $v$ is at most $\ell$.
\end{definition}

We  now state the transfer result for our main logic:

\begin{restatable}{lemma}{egoinvariant} \label{lemma:ego_invariant}
    Let $(\cG, v)$ be a locally finite pointed structure
    and $\alpha$ be an $\blMMP$ expression.
    For every $\ell \ge \mdepth{\alpha}$,
    letting $\cG'$ be the $\ell$-ego structure of $(\cG, v)$,
    we have $\interp{\alpha}{\cG}{v} = \interp{\alpha}{\cG'}{v}$.
\end{restatable}

It is clear that, if $\cG$ is locally finite,
then for every vertex $v$ of $\cG$ and every $\ell\in\bbN$,
the $\ell$-ego structure of $(\cG, v)$ is finite.

\begin{proof}
    We prove the lemma by simultaneous structural induction on expressions.
    Since all other cases follow directly from the interpretation rules and the induction hypothesis,
    we only consider walk concatenation $\alpha:=\atomterm{\dir}{\varphi}\concat T$.
    Note that for walk concatenation, we have $\ell \ge \mdepth{\alpha} \ge 1$.
    We distinguish cases of $\dir$.

    If $\dir = \modalself$, then $\mdepth{\varphi}, \mdepth{T} \le \mdepth{\alpha} \le \ell$.
    The desired equality follows directly from the induction hypothesis.

    Otherwise, since $\alpha$ is local, $\dir \in \set{\modalout, \modalinc}$.
    By the definition of modal depth, we have
    \begin{equation}
        \mdepth{\varphi}, \mdepth{T} \le \mdepth{\alpha} - 1 \le \ell - 1.
    \end{equation}

    Since $\ell \ge 1$, every $\dir$-neighbor $u$ of $v$
    in $\cG$ also occurs in $\cG'$.
    Moreover, every vertex at distance at most $\ell-1$
    from $u$ in $\cG$ is at distance at most $\ell$
    from $v$ in $\cG$.
    Hence, the $(\ell - 1)$-ego structure of $(\cG, u)$ and the $(\ell - 1)$-ego structure of $(\cG', u)$ are the same.

    Applying the induction hypothesis to $\varphi$ and $T$ in both $\cG$ and $\cG'$, we obtain
    \begin{equation*}
        \interp{\varphi}{\cG}{u}
        \ =\ 
        \interp{\varphi}{\cG'}{u}
        \quad\text{and}\quad
        \interp{T}{\cG}{u}
        \ =\ 
        \interp{T}{\cG'}{u}.
    \end{equation*}

    Since $v$ has precisely the same $\dir$-neighbors in $\cG$ and $\cG'$, it follows that
    \begin{equation*}
        \begin{aligned}
            \interp{\alpha}{\cG}{v}
            \ =\ &
            \sum_{u \in \nbr{\dir}(v)}
            \interp{\varphi}{\cG}{u} \cdot \interp{T}{\cG}{u} \\
            \ =\ &
            \sum_{u \in \nbr{\dir}(v)}
            \interp{\varphi}{\cG'}{u} \cdot \interp{T}{\cG'}{u}
            \ =\ 
            \interp{\alpha}{\cG'}{v}.
        \end{aligned}
    \end{equation*}
    This completes the induction.
\end{proof}

Consequently, the interpretation of every $\blMMP$ expression
over a locally finite structure is preserved when restricting the structure
to a sufficiently large finite ego structure.

\newpage
\section{Proof of Lemma~\ref{lemma:localize}: localization of global $\bgMMP$ expressions over fixed finite structures} \label{app:localize}

Recall from the body that we mentioned another idea used in separations:
we can reduce separation questions involving global aggregation to separations involving only local aggregation. The starting point for this is the simple observation that if we fix a graph, then we can 
rewrite terms to eliminate global aggregation.

Recall from Definition \ref{def:sizeunitcosthopmodaldepth} that the unit cost size is a size ignoring the bit-length of constants. In particular, the actual numbers involved will not impact this size.

\restatelemma{\localize}

\begin{proof}
    We first consider a walk concatenation with global modality $T := \atomterm{\modalglobal}{\varphi}\concat T'$.
    By the definition of interpretation,
    for every two vertices $v_1$ and $v_2$ of $\cG$, we have
    \begin{equation*}
        \interp{T}{\cG}{v_1}
        \ =\ 
        \sum_{u \in V}
            \interp{\varphi}{\cG}{u}
            \cdot
            \interp{T'}{\cG}{u}
        \ =\ 
        \interp{T}{\cG}{v_2}.
    \end{equation*}
    That is, the interpretation of $T$ is independent of the choice of vertex.
    Let $M \in \bbQ$ denote this common value.
    Since $M$ is also an $\blMMP$ term,
    we have $\interp{T}{\cG}{v} = \interp{M}{\cG}{v}$ for every vertex $v$ of $\cG$.

    We obtain the desired $\blMMP$ expression $\alpha_\cG$
    by replacing every walk concatenation with global modality in $\alpha$ with the corresponding numerical value.
    By structural induction, it is straightforward to verify
    that $\alpha_\cG$ satisfies all the claimed conditions.
\end{proof}

This lemma will be used in Appendix \ref{appx:separationalternativeflorisetal}.

\newpage
\section{Separation between $\bgtrlGNN$s and $\bgtrliGNN$s, via $\onebgMMP$ and $\bgSMMP$} \label{appx:sep_onebgMMP_bgSMMP}
%

Let us recall Figure \ref{fig:summary_exp_local}, where our goal is to show expressiveness separations among $4$ classes, in two regimes: local and outgoing-only, local and bidirectional.
One portion, the ``leftmost columns'', involves $\trrelu$-GNNs vs $\{\trrelu$, $\id\}$-GNNs, which by the results of Section \ref{sec:exp_eq} can be identified
with fragments of Presburger logic.
Translating to logic, we will prove the following separations:

\seponeMMPSMMP*

We will first revisit the separation between $\oneblMMP$ and $\blSMMP$.
The corresponding separation over undirected graphs was previously established in~\cite[Theorem~6.1]{mplang}.
Our proof establishes a stronger invariant,
which will subsequently be used to separate $\onebgMMP$ from $\bgSMMP$.

\subsection{The separating property}
We use the same separating property as in~\cite{ourtocl, mplang}.
\begin{property} \label{prop:sep_onebgMMP_bgSMMP}
    \hfill
    \begin{compactitem}
        \item \itemtitle{Boolean}
            The number of two-hop red outgoing neighbors equals
            the number of two-hop blue outgoing neighbors.
        \item \itemtitle{Numerical}
            The number of two-hop red outgoing neighbors.
    \end{compactitem}
\end{property}

\subsection{The separating family of graphs}
We also recall the \emph{bipolar graph}~\cite{ourtocl}.
\begin{definition}[Bipolar graph] \label{def:bipolar}
    For $n_1, n_2 \in \bbNpos$,
    the $(n_1, n_2)$-bipolar graph is a graph consisting of the following four types of vertices:
    \begin{compactitem}
        \item \itemtitle{$v$}
            A vertex $v$ satisfying no unary predicates.

        \item \itemtitle{$u_1$ and $u_2$}
            Vertices $u_1$ and $u_2$ satisfying no unary predicates, with edges from $v$ to $u_1$ and $v$ to $u_2$.

        \item \itemtitle{$w_{1, i}$ and $w_{2, i}$}
            For $1 \le i \le n_1$,
            vertices $w_{1, i}$ satisfying $R$ with an edge from $u_1$ to $w_{1, i}$.
            For $1 \le i \le n_2$,
            vertices $w_{2, i}$ satisfying $B$ with an edge from $u_2$ to $w_{2, i}$.
    \end{compactitem}

    No other vertices and edges occur in the graph.
    See figure~\ref{fig:bipolar} for an illustration.
    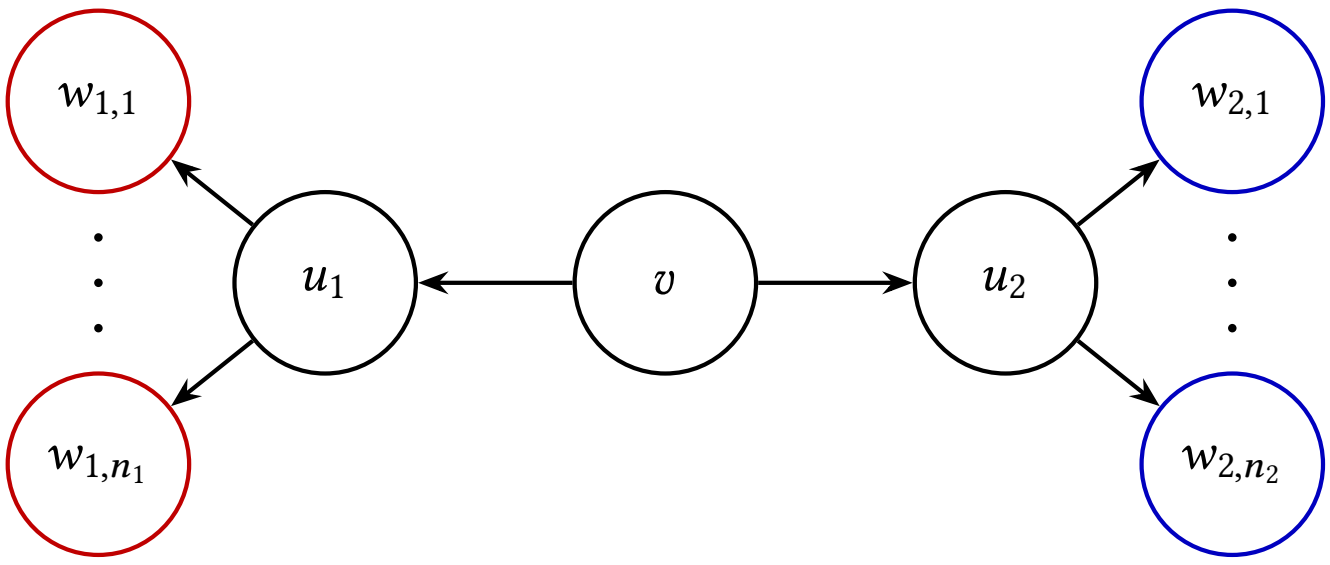
\begin{figure}[ht]
        \centering
        \begin{adjustbox}{max width=1.0\linewidth}
            \begin{tikzpicture}
    \Node{v}{(0,0)}{v}

    \Node{uR}{(-1.5,   0)}{u_1}
    \Node{uB}{( 1.5,   0)}{u_2}

    \RNode{wR1}{(-2.5,  0.8)}{w_{1, 1}}
    \RNode{wRn}{(-2.5, -0.8)}{w_{1, n_1}}
    \BNode{wB1}{( 2.5,  0.8)}{w_{2, 1}}
    \BNode{wBn}{( 2.5, -0.8)}{w_{2, n_2}}
                            
    \Nodevdots{(-2.5, 0)} 
    \Nodevdots{( 2.5, 0)}

    \GraphEdge{v}{uR}
    \GraphEdge{v}{uB}

    \GraphEdge{uR}{wR1}
    \GraphEdge{uR}{wRn}

    \GraphEdge{uB}{wB1}
    \GraphEdge{uB}{wBn}
\end{tikzpicture}
        \end{adjustbox}
        \caption{Illustration of $(n_1, n_2)$-bipolar graph.}
        \label{fig:bipolar}
    \end{figure}
\end{definition}

\subsection{The invariant}
We now establish a stronger invariant for $\oneblMMP$ expressions over bipolar graphs,
with an explicit bound on the number of rectangles in terms of the unit-cost size of the expression.
For this
separation argument we work with tree representations, unfolding any DAG before measuring
its size.

\begin{lemma} \label{lemma:invariant_oneblMMP}
    For every $\oneblMMP$ expression $\alpha$ in tree representation,
    there exists a partition $\cI^\alpha$ of $\bbNpos \times \bbNpos$
    into at most $4^{\ucsize{\alpha}}$ rectangles
    satisfying the following properties.
    \begin{compactitem}
        \item
            If $\alpha$ is a formula,
            then for each rectangle $I \in \cI^\alpha$,
            the interpretation of $\alpha$ at vertices of each fixed type
            in the $(n_1, n_2)$-bipolar graph is constant over all $(n_1, n_2) \in I$.

        \item
            If $\alpha$ is a term,
            then for each rectangle $I \in \cI^\alpha$,
            there exist rational constants
            $a_v$, $a_{u, 1}$, $a_{u, 2}$, $b_{u, 1}$, $b_{u, 2}$, $a_{w, 1}$, and $a_{w, 2}$
            such that, for every $(n_1, n_2) \in I$,
            letting $\cG$ be the $(n_1, n_2)$-bipolar graph,
            for every $t \in \set{1,2}$ and $1 \le i \le n_t$,
            we have
            \begin{equation*}
                \interp{\alpha}{\cG}{v}
                \ =\
                a_v,
                \quad
                \interp{\alpha}{\cG}{u_t}
                \ =\
                a_{u, t} + b_{u, t} n_t,
                \quad\text{and}\quad
                \interp{\alpha}{\cG}{w_{t, i}}
                \ =\
                a_{w, t}.
            \end{equation*}
            These constants may depend on $I$, but not on the choice of $(n_1, n_2) \in I$.
    \end{compactitem}
\end{lemma}

\subsection{The proof of the invariant}
\begin{proof}
    We prove the lemma by structural induction on expressions.
    The cases of constant terms, constant multiplication,
    the truth constant, atomic formulas, and negation are straightforward.
    We therefore focus on the following cases.
    \begin{compactitem}
        \item \itemtitle{Conjunction and summation}
            Suppose that $\alpha := \alpha_1 \land \alpha_2$ or $\alpha := \alpha_1 + \alpha_2$.
            By the induction hypothesis,
            there exist partitions $\cI^{\alpha_1}$ and $\cI^{\alpha_2}$
            satisfying the claimed invariant for $\alpha_1$ and $\alpha_2$, respectively.

            We take $\cI^\alpha$ to be the common refinement of $\cI^{\alpha_1}$ and $\cI^{\alpha_2}$.
            Since the intersection of two rectangles is either empty or a rectangle,
            the resulting partition consists of rectangles.
            Moreover,
            \begin{equation*}
                \abs{\cI^\alpha}
                \ \le\
                \abs{\cI^{\alpha_1}} \cdot \abs{\cI^{\alpha_2}}
                \ \le\
                4^{\ucsize{\alpha_1} + \ucsize{\alpha_2}}
                \ \le\
                4^{\ucsize{\alpha}}.
            \end{equation*}
            By the interpretation of conjunction and summation,
            the claimed invariant is preserved within each rectangle of $\cI^\alpha$.

        \item \itemtitle{Test}
            Suppose that $\alpha := (T \ge 0)$.
            By the induction hypothesis,
            there exists a partition $\cI^T$ satisfying the claimed invariant for $T$.

            Fix a rectangle $I \in \cI^T$.
            The interpretations of $T$ at $v$- and $w$-vertices are constant within $I$.
            Hence, the interpretation of $\alpha$ at each of these vertex types is also constant.

            For each $t \in \set{1, 2}$,
            the interpretation of $\alpha$ at $u_t$ is determined by the inequality
            \begin{equation*}
                a_{u, t} + b_{u, t} n_t \ge 0,
            \end{equation*}
            where $a_{u, t}$ and $b_{u, t}$ are the corresponding constants of $I$.
            Each inequality involves only one of the parameters $n_1$ and $n_2$.
            Thus, the first inequality partitions the first coordinate interval of $I$ into at most two intervals,
            while the second partitions the second coordinate interval into at most two intervals.
            Consequently, $I$ can be partitioned into at most four rectangles
            such that the interpretation of $\alpha$ at every vertex type is constant within each rectangle.

            Applying this refinement to every rectangle of $\cI^T$
            yields the desired partition $\cI^\alpha$, with
            \begin{equation*}
                \abs{\cI^\alpha}
                \ \le\
                4\abs{\cI^T}
                \ \le\
                4^{\ucsize{T}+1}
                \ \le\
                4^{\ucsize{\alpha}}.
            \end{equation*}

        \item \itemtitle{Basic walk concatenation}
            Suppose that $\alpha := \atomterm{\dir}{\varphi}$.
            By the induction hypothesis,
            there exists a partition $\cI^\varphi$ such that, within each rectangle,
            the interpretation of $\varphi$ at vertices of each fixed type is constant.

            We show that setting $\cI^\alpha := \cI^\varphi$ suffices to establish the claimed invariant.
            Fix a rectangle $I \in \cI^\varphi$,
            and denote the corresponding constant interpretations by
            \begin{equation*}
                a_v, a_{u, 1}, a_{u, 2}, a_{w, 1}, a_{w, 2} \in \set{0, 1}.
            \end{equation*}

            Let $(n_1,n_2) \in I$ and let $\cG$ be the corresponding $(n_1,n_2)$-bipolar graph.
            Since $\alpha$ is local, we have $\dir \in \set{\modalself, \modalout, \modalinc}$.
            We distinguish the following cases, as the case $\dir=\modalself$ is straightforward.
            \begin{compactitem}
                %
                \item \itemtitle{$\dir=\modalout$}
                    By the construction of $\cG$ and the induction hypothesis,
                    for every $t \in \set{1, 2}$ and $1 \le i \le n_t$,
                    we have
                    \begin{equation*}
                        \interp{\alpha}{\cG}{v}
                        \ =\ 
                        a_{u, 1} + a_{u, 2}, 
                        \quad
                        \interp{\alpha}{\cG}{u_t}
                        \ =\ 
                        a_{w, t} n_t,
                        \quad\text{and}\quad
                        \interp{\alpha}{\cG}{w_{t, i}}
                        \ =\ 
                        0.
                    \end{equation*}

                \item \itemtitle{$\dir=\modalinc$}
                    Similarly,
                    for every $t \in \set{1, 2}$ and $1 \le i \le n_t$,
                    we have
                    \begin{equation*}
                        \interp{\alpha}{\cG}{v}
                        \ =\ 
                        0,
                        \quad
                        \interp{\alpha}{\cG}{u_t}
                        \ =\ 
                        a_v,
                        \quad\text{and}\quad
                        \interp{\alpha}{\cG}{w_{t, i}}
                        \ =\ 
                        a_{u, t}.
                    \end{equation*}
            \end{compactitem}

            Thus, in every case, the claimed invariant holds
            with $\cI^\alpha := \cI^\varphi$.
            Moreover,
            \begin{equation*}
                \abs{\cI^\alpha}
                \ =\
                \abs{\cI^\varphi}
                \ \le\
                4^{\ucsize{\varphi}}
                \ \le\
                4^{\ucsize{\alpha}}.
            \end{equation*}
    \end{compactitem}
    This completes the induction.
\end{proof}

\subsection{Putting it all together to get the proof of the separations}
Finally, we lift the invariant for $\oneblMMP$ to the global setting and
use it to establish that neither the Boolean nor the numerical query of Property~\ref{prop:sep_onebgMMP_bgSMMP}
can be expressed in $\onebgMMP$.
\begin{lemma}\label{lemma:indist_onebgMMP}
    \hfill
    \begin{compactitem}
        \item
            No $\onebgMMP$ formula captures the Boolean query of Property~\ref{prop:sep_onebgMMP_bgSMMP}.
        \item
            No $\onebgMMP$ term captures the numerical query of Property~\ref{prop:sep_onebgMMP_bgSMMP}.
    \end{compactitem}
\end{lemma}

\begin{proof}
    We focus on the Boolean query of Property~\ref{prop:sep_onebgMMP_bgSMMP}.
    Suppose, towards a contradiction,
    that there exists a $\onebgMMP$ formula $\varphi$ capturing this query. We unfold this formula into a tree representation.

    Let $N := 4^{\ucsize{\varphi}} + 1$,
    and let $\cH$ be the disjoint union of all $(n_1, n_2)$-bipolar graphs $\cG_{(n_1,n_2)}$ for $1 \le n_1, n_2 \le N$.
    We denote by $v_{(n_1, n_2)}$ the $v$-vertex of the corresponding copy of $\cG_{(n_1, n_2)}$ in $\cH$.
    Since $\varphi$ captures the Boolean query of Property~\ref{prop:sep_onebgMMP_bgSMMP},
    we have
    \begin{equation*}
        \interp{\varphi}{\cH}{v_{(n_1, n_2)}}
        \ =\ 1
        \quad\Longleftrightarrow\quad
        n_1 \ =\ n_2.
    \end{equation*}

    Let $\varphi_\cH$ be the corresponding $\oneblMMP$ formula obtained by Lemma~\ref{lemma:localize}.
    Since $\varphi_\cH$ is local and the copies of the bipolar graphs in $\cH$ are pairwise disjoint,
    for every $1 \le n_1, n_2 \le N$, we have
    \begin{equation*}
        \interp{\varphi}{\cH}{v_{(n_1, n_2)}}
        \ =\
        \interp{\varphi_\cH}{\cH}{v_{(n_1, n_2)}}
        \ =\
        \interp{\varphi_\cH}{\cG_{(n_1, n_2)}}{v_{(n_1, n_2)}}.
    \end{equation*}

    By Lemma~\ref{lemma:invariant_oneblMMP},
    there exists a partition $\cI^{\varphi_\cH}$ of $\bbNpos \times \bbNpos$
    into at most $4^{\ucsize{\varphi_\cH}}$ rectangles
    such that, for each $I \in \cI^{\varphi_\cH}$,
    the interpretation $\interp{\varphi_\cH}{\cG_{(n_1, n_2)}}{v_{(n_1, n_2)}}$
    is constant over all $(n_1, n_2)\in I$.
    Moreover, by Lemma~\ref{lemma:localize}, $\ucsize{\varphi_\cH} \le \ucsize{\varphi}$.
    Hence,
    \begin{equation*}
        \abs{\cI^{\varphi_\cH}}
        \ \le\ 
        4^{\ucsize{\varphi_\cH}}
        \ \le\ 
        4^{\ucsize{\varphi}}
        \ <\ 
        N.
    \end{equation*}

    By the pigeonhole principle, there exist $1 \le n < n'\le N$
    such that $(n, n)$ and $(n', n')$ belong to the same rectangle $I \in \cI^{\varphi_\cH}$.
    Since $I$ is a rectangle, $(n, n')$ also belongs to $I$.
    Consequently, by Lemma~\ref{lemma:invariant_oneblMMP},
    we have
    \begin{equation*}
        \interp{\varphi_\cH}{\cG_{(n,n)}}{v_{(n,n)}}
        \ =\
        \interp{\varphi_\cH}{\cG_{(n,n')}}{v_{(n,n')}}.
    \end{equation*}
    It follows that
    \begin{equation*}
        \interp{\varphi}{\cH}{v_{(n,n)}}
        \ =\
        \interp{\varphi}{\cH}{v_{(n,n')}}.
    \end{equation*}
    However, the Boolean query of Property~\ref{prop:sep_onebgMMP_bgSMMP}
    holds at $v_{(n, n)}$ but not at $v_{(n, n')}$,
    contradicting our assumption.

    The case of the numerical query follows by an analogous argument,
    using the invariant for terms in Lemma~\ref{lemma:invariant_oneblMMP}.
\end{proof}

We are now ready to prove Theorem~\ref{thm:sep_onebgMMP_bgSMMP}.

\begin{proof}
    By definition, $\onebgMMP$ is a fragment of $\bgSMMP$,
    and the same holds for the corresponding outgoing-only and local fragments.
    It therefore suffices to establish the strictness of these inclusions.

    Consider the $\olSMMP$ formula
    \begin{equation*}
        \varphi
        \ :=\
        \left(
            \atomterm{\modalout}{\top} \concat \atomterm{\modalout}{R}
            \ =\ 
            \atomterm{\modalout}{\top} \concat \atomterm{\modalout}{B}
        \right)
    \end{equation*}
    and the $\olSMMP$ term
    \begin{equation*}
        T
        \ :=\
        \atomterm{\modalout}{\top} \concat \atomterm{\modalout}{R}.
    \end{equation*}
    Clearly, $\varphi$ and $T$ capture the Boolean and numerical queries of Property~\ref{prop:sep_onebgMMP_bgSMMP}, respectively.
    On the other hand, by Lemma~\ref{lemma:indist_onebgMMP}, neither query can be captured by a $\onebgMMP$ expression.

    Since $\olSMMP$ is a fragment of all four $\prefixS$-fragments under consideration,
    and all four $1$-fragments are contained in $\onebgMMP$,
    the claimed separations follow.
\end{proof}

\newpage 
\section{Separation between $\{\trrelu$, $\id\}$-GNNs vs $\relu$-GNNs via $\bgSMMP$ and $\bgFMMP$} \label{appx:separationalternativeflorisetal}

Let us return to Figure \ref{fig:summary_exp_local}, recalling that our goal is to show expressiveness separations among $4$ classes, in two regimes: local and outgoing-only, local and bidirectional.
We now turn to the second portion, moving rightward in the diagram: it involves $\{\trrelu$, $\id\}$-GNNs vs $\relu$-GNNs. Again, by the results of Section \ref{sec:exp_eq} can be identified
with fragments of Presburger logic.
Translating to logic, we will prove the following separations:

\sepSMMPFMMP*

In the argument, we will use the idea of ego structures and localization, applying results from Appendix 
\ref{app:localityego} and Appendix \ref{app:localize}.

\subsection{The separating property}
We use the following property for the separation.
\begin{property}\label{prop:sep2}
    For unary predicates $P$ and $Q$, let
    \begin{equation*}
        S_{P, Q}(v)
        \ :=\ 
        \sum_{u\in\nbr{\out}(v)}
        \relup{
            \abs{\setc{w\in\nbr{\out}(u)}{w\in P^\cG}}
            -
            \abs{\setc{w\in\nbr{\out}(u)}{w\in Q^\cG}}
        }.
    \end{equation*}
    Intuitively, $S_{P,Q}(v)$ sums the excess of outgoing
    $P$-neighbors over outgoing $Q$-neighbors
    across all outgoing neighbors of $v$,
    counting only positive differences.
    We consider the following two queries:
    \begin{inparaenum}[]
        \item \itemtitle{Boolean}
            $S_{R,B}(v)=S_{G,Y}(v)$.
        \item \itemtitle{Numerical}
            $S_{R,B}(v)$.
    \end{inparaenum}
\end{property}

We can show this property can be expressed in the larger class, but using only local and outgoing-only aggregation.

\begin{lemma}
    There exist $\olFMMP$ expressions capturing both Boolean and Numerical queries of Property~\ref{prop:sep2}.
\end{lemma}

\begin{proof}
    Let
    \begin{equation*}
        T_{rb}
        \ :=\ 
        \atomterm{\modalout}{R} - \atomterm{\modalout}{B}
        \quad\text{and}\quad
        T_{gy}
        \ :=\ 
        \atomterm{\modalout}{G} - \atomterm{\modalout}{Y}.
    \end{equation*}
    By the interpretation of $\prefixF$-walk concatenation,
    the $\blFMMP$ formula
    \begin{equation*}
        \atomterm{\modalout}{T_{rb} \ge 0}\concat T_{rb}
        \ =\ 
        \atomterm{\modalout}{T_{gy} \ge 0}\concat T_{gy}
    \end{equation*}
    captures the Boolean query of Property~\ref{prop:sep2}.
    The $\blFMMP$ term $\atomterm{\modalout}{T_{rb} \ge 0}\concat T_{rb}$
    captures the Numerical query of Property~\ref{prop:sep2}.
\end{proof}

\subsection{The separating family of graphs}
To show that no $\blSMMP$ formula can express Property~\ref{prop:sep2},
we introduce the family of periodic-colored-X graphs.
\begin{definition}[Periodic-colored-X graphs] \label{def:periodiccoloredxgraphs}
    For $m, n_1, n_2 \in \bbNpos$ with $n_1, n_2 < m$,
    the $(m, n_1, n_2)$-periodic-colored-X graph is a locally finite graph consisting of the following nine types of vertices:
    \begin{compactitem}
        \item \itemtitle{$v_i$}
            For every $i \ge 1$,
            a vertex $v_i$ satisfying no unary predicates.

        \item \itemtitle{$u_{rb+, i}$, $u_{rb-, i}$, $u_{gy+, i}$, and $u_{gy-, i}$}
            For every $i \ge 1$ and $s \in \set{rb+, rb-, gy+, gy-}$,
            a vertex $u_{s, i}$ satisfying no unary predicates, with an edge from $v_i$ to $u_{s, i}$.

        \item \itemtitle{$w_{r, i}$, $w_{b, i}$, $w_{g, i}$, and $w_{y, i}$}
            For every $i \ge 1$,
            vertices $w_{r, i}$, $w_{b, i}$, $w_{g, i}$, and $w_{y, i}$
            satisfying $R$, $B$, $G$, and $Y$, respectively.
            The incoming edges of these vertices are defined as follows.

            For every $i \ge 1$ and $1 \le j \le n_1$,
            there are edges
            \begin{equation*}
                u_{rb+, i} \to w_{r, (i-1)n_1+j}
                \quad\text{and}\quad
                u_{rb-, i} \to w_{b, (i-1)n_1+j}.
            \end{equation*}
            For every $ i\ge 1$ and $1 \le j \le m - n_1$,
            there are edges
            \begin{equation*}
                u_{rb+, i} \to w_{b, (i-1)(m-n_1)+j}
                \quad\text{and}\quad
                u_{rb-, i} \to w_{r, (i-1)(m-n_1)+j}.
            \end{equation*}
            Similarly, for every $i \ge 1$ and $1 \le j \le n_2$,
            there are edges
            \begin{equation*}
                u_{gy+, i} \to w_{g, (i-1)n_2+j}
                \quad\text{and}\quad
                u_{gy-, i} \to w_{y, (i-1)n_2+j}.
            \end{equation*}
            For every $i \ge 1$ and $1 \le j \le m-n_2$,
            there are edges
            \begin{equation*}
                u_{gy+, i} \to w_{y, (i-1)(m-n_2)+j}
                \quad\text{and}\quad
                u_{gy-, i} \to w_{g, (i-1)(m-n_2)+j}.
            \end{equation*}
    \end{compactitem}

    No other vertices and edges occur in the graph.
    See Figure~\ref{fig:periodic_X} for an illustration.
    \begin{figure}[ht]
        \centering
        \begin{adjustbox}{max width=1.0\linewidth}
            \begin{tikzpicture}
    \Node{v}{(0,0)}{v_1}

    \Nodecdots{(1.5, 0)}

    \Node{urbp}{(-1.5,  1.0)}{u_{rb+, 1}}
    \Node{urbm}{( 1.5,  1.0)}{u_{rb-, 1}}
    \Node{ugyp}{(-1.5, -1.0)}{u_{gy+, 1}}
    \Node{ugym}{( 1.5, -1.0)}{u_{gy-, 1}}

    \RNodebox{(-3,  1.8)}{(3,  1.8)}{$w_r\text{-vertices}$}
    \BNodebox{(-3,  2.5)}{(3,  2.5)}{$w_b\text{-vertices}$}
    \GNodebox{(-3, -1.8)}{(3, -1.8)}{$w_g\text{-vertices}$}
    \YNodebox{(-3, -2.5)}{(3, -2.5)}{$w_y\text{-vertices}$}

    \GraphEdge{v}{urbp}
    \GraphEdge{v}{urbm}
    \GraphEdge{v}{ugyp}
    \GraphEdge{v}{ugym}

    \multiArrowUp{urbp}{-2.5, 1.8}{n_1}
    \multiArrowUp{urbp}{-0.5, 2.5}{m - n_1}
    \multiArrowUp{urbm}{ 2.5, 1.8}{m - n_1}
    \multiArrowUp{urbm}{ 0.5, 2.5}{n_1}

    \multiArrowDown{ugyp}{-2.5,-1.8}{n_2}
    \multiArrowDown{ugyp}{-0.5,-2.5}{m - n_2}
    \multiArrowDown{ugym}{ 2.5,-1.8}{m - n_2}
    \multiArrowDown{ugym}{ 0.5,-2.5}{n_2}
\end{tikzpicture}
        \end{adjustbox}
        \caption{Illustration of an $(m, n_1, n_2)$-periodic-colored-X graph.
            For clarity, only the $i = 1$ copies of the $v$- and $u$-vertices are shown; corresponding copies exist for every $i \ge 1$.
            The connections to the $w$-vertices ensure that every $w_r$- and $w_b$-vertex has exactly one incoming $u_{rb+}$-neighbor and one incoming $u_{rb-}$-neighbor,
            and every $w_g$- and $w_y$-vertex has exactly one incoming $u_{gy+}$-neighbor and one incoming $u_{gy-}$-neighbor.}
        \label{fig:periodic_X}
    \end{figure}
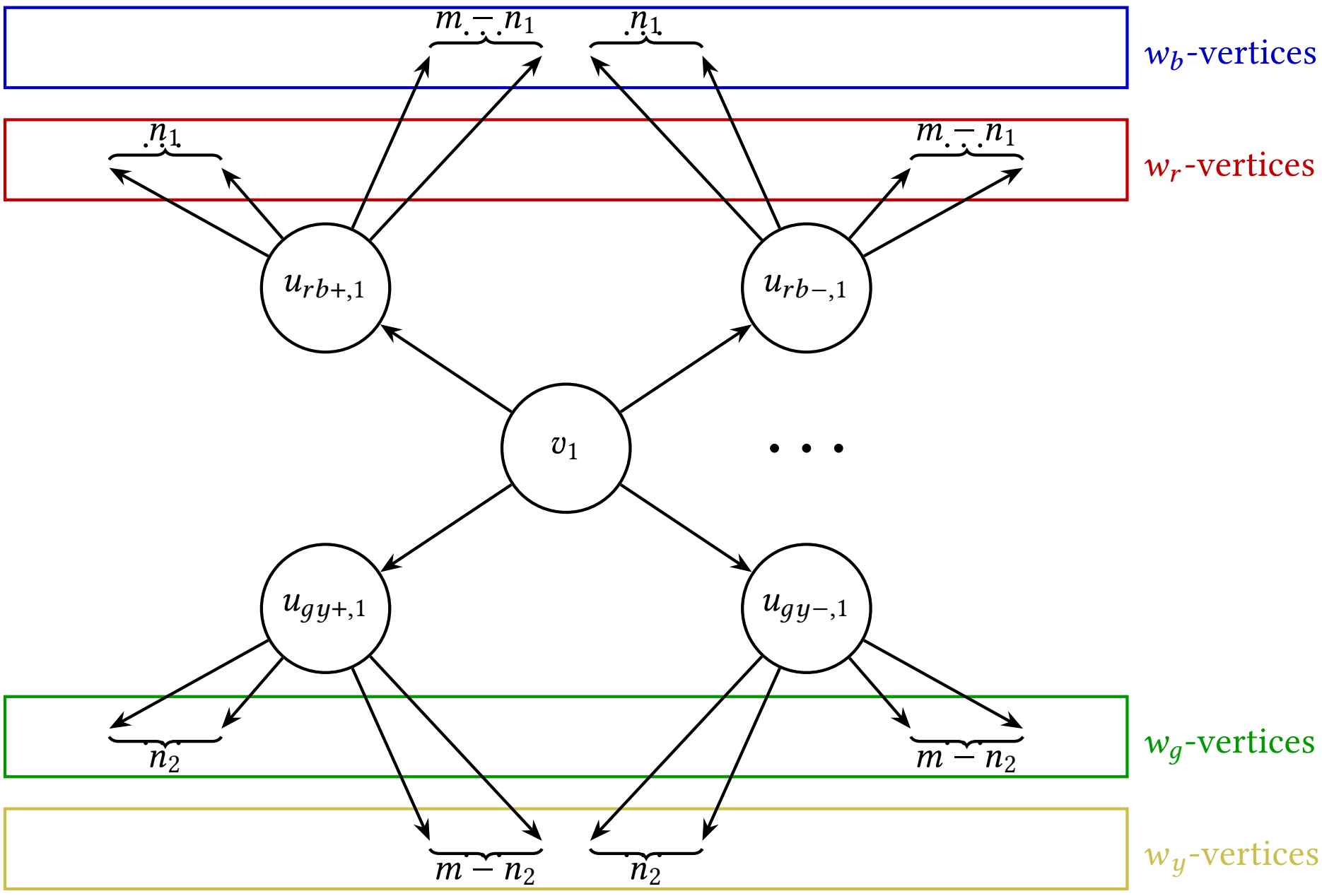
\end{definition}

Observe that every periodic-colored-X graph is locally finite.
Moreover, all vertices of the same type satisfy
the same unary predicates and have the same number of incoming and outgoing neighbors of each type.
More precisely:
\begin{compactitem}
    \item
        Every $v$-vertex has exactly one outgoing neighbor of each of the four $u$-types
        and no incoming neighbors.

    \item
        Every $u$-vertex has exactly one incoming $v$-neighbor and exactly $m$ outgoing $w$-neighbors.
        In particular, the numbers of outgoing neighbors of each color are given by
        \begin{equation*}
            \begin{array}{c|cccc}
                & w_r & w_b & w_g & w_y \\ \hline
                u_{rb+} & n_1 & m-n_1 & 0 & 0 \\
                u_{rb-} & m-n_1 & n_1 & 0 & 0 \\
                u_{gy+} & 0 & 0 & n_2 & m-n_2 \\
                u_{gy-} & 0 & 0 & m-n_2 & n_2
            \end{array}
        \end{equation*}

    \item
        Every $w_r$- or $w_b$-vertex has exactly one incoming
        $u_{rb+}$-neighbor and one incoming $u_{rb-}$-neighbor.
        Similarly, every $w_g$- or $w_y$-vertex has exactly one
        incoming $u_{gy+}$-neighbor and one incoming
        $u_{gy-}$-neighbor.
        No $w$-vertex has outgoing neighbors.
\end{compactitem}

\subsection{The invariant and its proof}
We first establish the following invariant
for the interpretations of $\blSMMP$ terms and formulas over periodic-colored-X graphs.
\begin{lemma} \label{lemma:invariant_blSMMP_X}
    For every $\blSMMP$ expression $\alpha$ in the tree representation,
    for every $m \ge 2$,
    there exists a partition $\cI^\alpha$ of $\intsinterval{m-1} \times \intsinterval{m-1}$
    into at most $9^{\ucsize{\alpha}}$ rectangles
    satisfying the following properties.
    \begin{compactitem}
        \item
            If $\alpha$ is a formula,
            then for each rectangle $I \in \cI^\alpha$,
            the interpretation of $\alpha$ at vertices of each fixed type
            in the $(m, n_1, n_2)$-periodic-colored-X graph
            is constant over all $(n_1, n_2) \in I$.

        \item
            If $\alpha$ is a term,
            then for each rectangle $I \in \cI^\alpha$,
            there exist rational constants
            $a_{rb+}$, $a_{rb-}$, $b_{rb}$, $a_{gy+}$, $a_{gy-}$, $b_{gy}$, $a_v$, $a_r$, $a_b$, $a_g$, and $a_y$
            such that, for every $(n_1, n_2) \in I$,
            letting $\cG$ be the $(m, n_1, n_2)$-periodic-colored-X graph,
            we have for every $i \ge 1$,
            \begin{equation*}
                \begin{alignedat}{2}
                    \interp{\alpha}{\cG}{u_{rb+, i}}
                    \ =\ &
                    a_{rb+} + b_{rb} n_1,
                    &\quad
                    \interp{\alpha}{\cG}{u_{rb-, i}}
                    \ =\ &
                    a_{rb-} - b_{rb} n_1, \\
                    \interp{\alpha}{\cG}{u_{gy+, i}}
                    \ =\ &
                    a_{gy+} + b_{gy} n_2,
                    &\qquad
                    \interp{\alpha}{\cG}{u_{gy-, i}}
                    \ =\ &
                    a_{gy-} - b_{gy} n_2,
                \end{alignedat}
            \end{equation*}
            and
            \begin{equation*}
                \interp{\alpha}{\cG}{v_i}
                \ =\ 
                a_v
                \quad\text{and}\quad
                \interp{\alpha}{\cG}{w_{x, i}}
                \ =\ 
                a_x
                \quad\text{for $x \in \set{r, b, g, y}$}.
            \end{equation*}
            The constants may depend on $m$ and $I$,
            but not on $n_1$, $n_2$, or $i$.
    \end{compactitem}
\end{lemma}

\begin{proof}
    We prove the lemma by structural induction on expressions.
    The cases of constant terms, constant multiplication,
    the truth constant, atomic formulas, and negation are straightforward.
    We therefore focus on the following cases.
    \begin{compactitem}
        \item \itemtitle{Conjunction and summation}
            Suppose that $\alpha := \alpha_1 \land \alpha_2$ or $\alpha := \alpha_1 + \alpha_2$.
            By the induction hypothesis,
            there exist partitions $\cI^{\alpha_1}$ and $\cI^{\alpha_2}$
            satisfying the claimed invariant for $\alpha_1$ and $\alpha_2$, respectively.

            We take $\cI^\alpha$ to be the common refinement of $\cI^{\alpha_1}$ and $\cI^{\alpha_2}$.
            Since the intersection of two rectangles is either empty or a rectangle,
            the resulting partition consists of rectangles.
            Moreover,
            \begin{equation*}
                \abs{\cI^\alpha}
                \ \le\
                \abs{\cI^{\alpha_1}} \cdot \abs{\cI^{\alpha_2}}
                \ \le\
                9^{\ucsize{\alpha_1} + \ucsize{\alpha_2}}
                \ \le\
                9^{\ucsize{\alpha}}.
            \end{equation*}
            By the interpretation of conjunction and summation,
            the claimed invariant is preserved within each rectangle of $\cI^\alpha$.

        \item \itemtitle{Test}
            Suppose that $\alpha := (T \ge 0)$.
            By the induction hypothesis,
            there exists a partition $\cI^T$ satisfying the claimed invariant for $T$.

            Fix a rectangle $I \in \cI^T$.
            The interpretations of $T$ at $v$-vertices and $w$-vertices are constant within $I$.
            Hence, the truth value of $\alpha$ at each of these vertex types is also constant.

            At $u_{rb+}$- and $u_{rb-}$-vertices,
            the truth value of $\alpha$ is determined by the inequalities
            \begin{equation*}
                a_{rb+} + b_{rb} n_1
                \ \ge\ 0
                \quad\text{and}\quad
                a_{rb-} - b_{rb} n_1
                \ \ge\ 0,
            \end{equation*}
            respectively.
            Similarly, at $u_{gy+}$- and $u_{gy-}$-vertices, it is determined by
            \begin{equation*}
                a_{gy+} + b_{gy} n_2
                \ \ge\ 0
                \quad\text{and}\quad
                a_{gy-} - b_{gy} n_2
                \ \ge\ 0,
            \end{equation*}
            respectively.
            Each of these inequalities involves only one of the parameters $n_1$ and $n_2$.
            Thus, the first two inequalities partition the first coordinate interval of $I$ into at most three intervals,
            and the remaining two inequalities partition the second coordinate interval into at most three intervals.
            Consequently, $I$ can be partitioned into at most nine rectangles
            such that the truth value of $\alpha$ at every vertex type is constant within each rectangle.

            Applying this refinement to every rectangle of $\cI^T$
            yields the desired partition $\cI^\alpha$, with
            \begin{equation*}
                \abs{\cI^\alpha}
                \ \le\
                9\abs{\cI^T}
                \ \le\
                9^{\ucsize{T}+1}
                \ \le\
                9^{\ucsize{\alpha}}.
            \end{equation*}

        \item \itemtitle{Basic walk concatenation}
            Suppose that $\alpha := \atomterm{\dir}{\varphi}$.
            By the induction hypothesis, there exists a partition $\cI^\varphi$
            such that, within each rectangle, the interpretation of $\varphi$ at vertices of each fixed type is constant.

            Fix a rectangle $I \in \cI_\varphi$, and denote these constant interpretations by
            \begin{equation*}
                c_v, c_{rb}, c_{rb-}, c_{gy+}, c_{gy-}, c_r, c_b, c_g, c_y \in \set{0,1}.
            \end{equation*}

            We focus on the case $\dir\in\set{\modalout, \modalinc}$, as the case $\dir=\modalself$ is straightforward.
            \begin{compactitem}
                \item \itemtitle{$\dir=\modalout$}
                    By the induction hypothesis, for every $i \ge 1$, it holds that
                    \begin{equation*}
                        \begin{aligned}
                            \interp{\alpha}{\cG}{u_{rb+, i}}
                            \ =\ &
                            n_1 c_r + (m - n_1) c_b
                            \ =\ 
                            m c_b + n_1 (c_r - c_b),\\
                            \interp{\alpha}{\cG}{u_{rb-, i}}
                            \ =\ &
                            (m - n_1) c_r + n_1 c_b
                            \ =\ 
                            m c_r - n_1 (c_r - c_b).
                        \end{aligned}
                    \end{equation*}
                    Similarly,
                    \begin{equation*}
                        \begin{aligned}
                            \interp{\alpha}{\cG}{u_{gy+, i}}
                            \ =\ &
                            m c_y + n_2 (c_g - c_y), \\
                            \interp{\alpha}{\cG}{u_{gy-, i}}
                            \ =\ &
                            m c_g - n_2 (c_g - c_y).
                        \end{aligned}
                    \end{equation*}
                    
                    Moreover,
                    $\interp{\alpha}{\cG}{v_i} = c_{rb+} + c_{rb-} + c_{gy+} + c_{gy-}$,
                    and for every $s \in \set{r,b,g,y}$,
                    $\interp{\alpha}{\cG}{w_{s, i}} = 0$.

                \item \itemtitle{$\dir=\modalinc$}
                    By the induction hypothesis,
                    for every $i \ge 1$,
                    $\interp{\alpha}{\cG}{v_i} = 0$
                    and for every $s\in\set{rb+,rb-,gy+,gy-}$,
                    $\interp{\alpha}{\cG}{u_{s, i}} = c_v$.
                    Moreover,
                    \begin{equation*}
                        \begin{aligned}
                            \interp{\alpha}{\cG}{w_{r, i}}
                            \ =\ &
                            \interp{\alpha}{\cG}{w_{b, i}}
                            \ =\ 
                            c_{rb+} + c_{rb-},\\
                            \interp{\alpha}{\cG}{w_{g, i}}
                            \ =\ &
                            \interp{\alpha}{\cG}{w_{y, i}}
                            \ =\ 
                            c_{gy+} + c_{gy-}.
                        \end{aligned}
                    \end{equation*}
            \end{compactitem}
            Thus, in every case, the claimed invariant holds with $\cI^\alpha := \cI^\varphi$.

        \item \itemtitle{$\prefixS$-walk concatenation}
            Suppose that $\alpha := \atomterm{\dir}{\top} \concat T$.
            By the induction hypothesis,
            there exists a partition $\cI^T$ satisfying the claimed invariant for $T$.

            Fix a rectangle $I \in \cI^T$. Let
            \begin{equation*}
                a_{rb+}, a_{rb-}, b_{rb}, a_{gy+}, a_{gy-}, b_{gy}, a_v, a_r, a_b, a_g, a_y \in \bbQ
            \end{equation*}
            be the corresponding constants. 

            We focus on the case $\dir\in\set{\modalout, \modalinc}$, as the case $\dir=\modalself$ is straightforward.
            \begin{compactitem}
                \item \itemtitle{$\dir = \modalout$}
                    By the induction hypothesis,
                    \begin{equation*}
                        \begin{aligned}
                            \interp{\alpha}{\cG}{v_i}
                            \ =\ &
                            \sum_{s \in \set{rb+, rb-, gy+, gy-}} \interp{T}{\cG}{u_{s, i}} \\
                            \ =\ &
                            (a_{rb+} + b_{rb} n_1) + (a_{rb-} - b_{rb}n_1) + (a_{gy+} + b_{gy} n_2) + (a_{gy-} - b_{gy} n_2) \\
                            \ =\ &
                            a_{rb+} + a_{rb-} + a_{gy+} + a_{gy-}.
                        \end{aligned}
                    \end{equation*}
                    Moreover,
                    \begin{equation*}
                        \begin{aligned}
                            \interp{\alpha}{\cG}{u_{rb+, i}}
                            \ =\ &
                            n_1 a_r + (m - n_1) a_b
                            \ =\ 
                            m a_b + n_1 (a_r - a_b) \\
                            \interp{\alpha}{\cG}{u_{rb-, i}}
                            \ =\ &
                            (m - n_1) a_r + n_1 a_b
                            \ =\ 
                            m a_r - n_1 (a_r - a_b) \\
                            \interp{\alpha}{\cG}{u_{gy+, i}}
                            \ =\ &
                            n_2 a_g + (m - n_2) a_y
                            \ =\ 
                            m a_y + n_2 (a_g - a_y) \\
                            \interp{\alpha}{\cG}{u_{gy-, i}}
                            \ =\ &
                            (m - n_2) a_g + n_2 a_y
                            \ =\ 
                            m a_g - n_2 (a_g - a_y).
                        \end{aligned}
                    \end{equation*}
                    Finally, for every $s \in \set{r, b, g, y}$,
                    $\interp{\alpha}{\cG}{w_{s, i}} = 0$.

                \item \itemtitle{$\dir = \modalinc$}
                    Since every $v$-vertex has no incoming neighbors and every $u$-vertex has exactly one incoming $v$-neighbor,
                    we have
                    \begin{equation*}
                        \interp{\alpha}{\cG}{v_i}
                        \ =\ 
                        0,
                        \quad\text{and}\quad
                        \interp{\alpha}{\cG}{u_{s, i}}
                        \ =\ a_v,
                    \end{equation*}
                    for every $s \in \set{rb+, rb-, gy+, gy-}$.

                    Moreover, every $w_r$- or $w_b$-vertex
                    has exactly one incoming $u_{rb+}$-neighbor and one incoming $u_{rb-}$-neighbor.
                    Hence,
                    \begin{equation*}
                        \begin{aligned}
                            \interp{\alpha}{\cG}{w_{r,i}}
                            \ =\ 
                            \interp{\alpha}{\cG}{w_{b,i}}
                            \ =\ &
                            (a_{rb+} + b_{rb} n_1) + (a_{rb-} - b_{rb} n_1) \\
                            \ =\ &
                            a_{rb+} + a_{rb-}.
                        \end{aligned}
                    \end{equation*}
                    Similarly,
                    \begin{equation*}
                        \interp{\alpha}{\cG}{w_{g, i}}
                        \ =\ 
                        \interp{\alpha}{\cG}{w_{y, i}}
                        \ =\ 
                        a_{gy+} + a_{gy-}.
                    \end{equation*}
            \end{compactitem}
            Thus, in every case, the claimed invariant holds with $\cI^\alpha := \cI^T$.
    \end{compactitem}
    This completes the simultaneous structural induction.
\end{proof}

\subsection{The proof of the separation}
Finally, we lift the invariant from
Lemma \ref{lemma:invariant_blSMMP_X}
for $\blSMMP$ to the global setting and
use it to establish that neither the Boolean nor the numerical query of Property~\ref{prop:sep2}
can be expressed in $\bgSMMP$.
\begin{lemma} \label{lemma:no_bgSMMP_capture_prop}
    \hfill
    \begin{compactitem}
        \item
            No $\bgSMMP$ formula captures the Boolean query of Property~\ref{prop:sep2}.
        \item
            No $\bgSMMP$ term captures the numerical query of Property~\ref{prop:sep2}.
    \end{compactitem}
\end{lemma}

\begin{proof}
    We focus on the Boolean query of Property~\ref{prop:sep2}.
    Suppose, towards a contradiction,
    that there exists an $\bgSMMP$ formula $\varphi$ capturing this query. We can assume that it is expanded as a tree.

    Let $N := 9^{\ucsize{\varphi}} + 1$ and $d := \mdepth{\varphi}$.
    For $1 \le n_1, n_2 \le N$,
    let $\cG_{(n_1,n_2)}$ be the $(2N, n_1, n_2)$-periodic-colored-X graph and
    $v_{(n_1,n_2)}$ be the vertex $v_1$ of $\cG_{(n_1,n_2)}$.
    Finally, let $\cH$ be the disjoint union of all $\max\{d,2\}$-ego structures of $\cG_{(n_1,n_2)}$ at $v_{(n_1,n_2)}$ for $1 \le n_1, n_2 \le N$.
    Note that $\cH$ is a finite structure.
    Since $\varphi$ captures the Boolean query of Property~\ref{prop:sep2},
    we have
    \begin{equation*}
        \interp{\varphi}{\cH}{v_{(n_1, n_2)}}
        \ =\ 1
        \quad\Longleftrightarrow\quad
        n_1 \ =\ n_2.
    \end{equation*}

    Let $\varphi_\cH$ be the corresponding $\blSMMP$ formula obtained by Lemma~\ref{lemma:localize}.
    Since $\varphi_\cH$ is local and the copies of the periodic-colored-X ego structures in $\cH$ are pairwise disjoint,
    for every $1 \le n_1, n_2 \le N$,
    by Lemma~\ref{lemma:ego_invariant},
    we have
    \begin{equation*}
        \interp{\varphi}{\cH}{v_{(n_1, n_2)}}
        \ =\
        \interp{\varphi_\cH}{\cH}{v_{(n_1, n_2)}}
        \ =\
        \interp{\varphi_\cH}{\cG_{(n_1, n_2)}}{v_{(n_1, n_2)}}.
    \end{equation*}

    By Lemma~\ref{lemma:invariant_blSMMP_X},
    there exists a partition $\cI^{\varphi_\cH}$ of $\intsinterval{2N-1} \times \intsinterval{2N-1}$
    into at most $9^{\ucsize{\varphi_\cH}}$ rectangles
    such that, for each $I \in \cI^{\varphi_\cH}$,
    the interpretation $\interp{\varphi_\cH}{\cG_{(n_1, n_2)}}{v_{(n_1, n_2)}}$
    is constant over all $(n_1, n_2)\in I$.
    Moreover, by Lemma~\ref{lemma:localize}, $\ucsize{\varphi_\cH} \le \ucsize{\varphi}$.
    Hence,
    \begin{equation*}
        \abs{\cI^{\varphi_\cH}}
        \ \le\ 
        9^{\ucsize{\varphi_\cH}}
        \ \le\ 
        9^{\ucsize{\varphi}}
        \ <\ 
        N.
    \end{equation*}

    By the pigeonhole principle, there exist $1 \le n < n'\le N$
    such that $(n, n)$ and $(n', n')$ belong to the same rectangle $I \in \cI^{\varphi_\cH}$.
    Since $I$ is a rectangle, $(n, n+1)$ also belongs to $I$.

    Consequently, by Lemma~\ref{lemma:invariant_blSMMP_X},
    we have
    \begin{equation*}
        \interp{\varphi_\cH}{\cG_{(n,n)}}{v_{(n,n)}}
        \ =\
        \interp{\varphi_\cH}{\cG_{(n,n+1)}}{v_{(n,n+1)}}.
    \end{equation*}
    It follows that
    \begin{equation*}
        \interp{\varphi}{\cH}{v_{(n,n)}}
        \ =\
        \interp{\varphi}{\cH}{v_{(n,n+1)}}.
    \end{equation*}

    On the other hand, the two sums in Property~\ref{prop:sep2} evaluated at $v_{(n,n+1)}$ in $\cG_{(n,n+1)}$ are
    \begin{equation*}
        \relup{2n - 2N} + \relup{2N - 2n}
        \ =\
        \abs{2n - 2N}
    \end{equation*}
    and
    \begin{equation*}
        \relup{2(n+1) - 2N} + \relup{2N - 2(n+1)}
        \ =\
        \abs{2(n+1) - 2N},
    \end{equation*}
    respectively.
    Since $n, N \in \bbN$, we have $\abs{2n - 2N} \neq \abs{2(n+1) - 2N}$.
    Hence, Property~\ref{prop:sep2} does not hold at $v_{(n,n+1)}$ in $\cG_{(n,n+1)}$,
    contradicting our assumption.

    The case of separation in numerical expressiveness  follows by an analogous argument.
\end{proof}

Combining the preceding lemmas, we obtain Theorem~\ref{thm:SMMP_le_FMMP}.

\newpage 
\section{Proof of Theorem~\ref{thm:blFMMP_le_blMMP}: separating $\olhGNN$s from $\olrlGNN$s via $\olMMP$ and $\olFMMP$} \label{appx:sepblmmpblfmmp}

Let us return again to Figure \ref{fig:summary_exp_local}. We recall again our goal from the body of the paper: to show expressiveness separations among four classes. 
We turn now to the final separation, involving the ``rightmost columns'': in GNN terms, this  involves $\olrlGNN$s vs $\olhGNN$s, which by the results of Section \ref{sec:exp_eq} can be identified
with fragments of Presburger logic.
Translating to logic, we will prove the following separation, under only the outgoing-only regime:

\sepFMMPMMP*

\subsection{The separating property}
\begin{property} \label{prop:sep_olFMMP_olMMP}
    \begin{compactitem}[]
        \item \itemtitle{Boolean}
            The number of 2-hop outgoing walks from $v$ whose first hop is red
            equals
            the number of 2-hop outgoing walks from $v$ whose first hop is blue.
        \item \itemtitle{Numerical}
            The number of 2-hop outgoing walks from $v$ whose first hop is red.
    \end{compactitem}
\end{property}

It is straightforward to express both properties in $\olMMP$
with $R$ and $B$ representing red and blue, respectively.
\begin{lemma} \label{lemma:olMMP_capture_prop}
    \begin{inparaenum}
        \item            
            The $\olMMP$ formula
            $(\atomterm{\modalout}{R} \concat \atomterm{\modalout}{\top}
             = 
            \atomterm{\modalout}{B} \concat \atomterm{\modalout}{\top})$
            captures the Boolean query of Property~\ref{prop:sep_olFMMP_olMMP}.
        \item            
            The $\olMMP$ term
            $(\atomterm{\modalout}{R} \concat \atomterm{\modalout}{\top})$
            captures numerical query of Property~\ref{prop:sep_olFMMP_olMMP}.
    \end{inparaenum}
\end{lemma}

\subsection{The separating family of graphs}
To show that no $\olFMMP$ can characterize Property~\ref{prop:sep_olFMMP_olMMP},
we introduce the family of \emph{$(n_1, n_2)$-colored-bipolar graphs}.
\begin{definition}[$(n_1, n_2)$-colored-bipolar graphs]
    For $n_1, n_2 \in \bbNpos$,
    the $(n_1, n_2)$-colored-bipolar graph
    is a locally finite graph consisting of the following four types of vertices:
    \begin{itemize}
        \item \itemtitle{$v$}
            A vertex $v$ satisfying no unary predicates.
        \item \itemtitle{$u_{1}$}
            A vertex $u_{1}$ satisfying $B$,
            with an edge from $v$ to $u_{1}$.
        \item \itemtitle{$u_{2}$}
            A vertex $u_{2}$ satisfying $R$,
            with an edge from $v$ to $u_{2}$.
        \item \itemtitle{$w_{t, i}$}
            For every $t \in \set{1, 2}$ and $1 \le i \le n_t$,
            a vertex $w_{t, i}$ satisfying no unary predicates,
            with an edge from $u_{t}$ to $w_{t, i}$.
    \end{itemize}

    No other vertices or edges occur in the graph.
    In particular, the outgoing neighbors of $v$ are $u_1$ and $u_2$.
    For each $t \in \set{1, 2}$,
    $u_t$ has exactly $n_t$ outgoing $w$-neighbors.
    Every $w$-vertex has no outgoing neighbors.
\end{definition}

We will be interested in the evaluation of the property at $v$.


\subsection{The invariant}
\begin{lemma} \label{lemma:invariant_blFMMP_bipolar}
    For every $\olFMMP$ formula $\varphi$,
    there exist $n^\varphi \in \bbNpos$ and
    $a^\varphi_v, a^\varphi_{u, 1}, a^\varphi_{u, 2}, a^\varphi_w \in \set{0, 1}$
    such that, for every $n_1, n_2 \ge n^\varphi$,
    letting $\cG$ be the $(n_1, n_2)$-colored-bipolar graph,
    we have
    \begin{equation}
        \interp{\varphi}{\cG}{v}
        \ =\ a^\varphi_v,
        \quad
        \interp{\varphi}{\cG}{u_t}
        \ =\ a^\varphi_{u, t},
        \quad\text{and}\quad
        \interp{\varphi}{\cG}{w_{t, i}}
        \ =\ a^\varphi_w,
        \quad\text{for $t \in \set{1, 2}$ and $1 \le i \le n_t$}.
    \end{equation}

    For every $\olFMMP$ term $T$,
    there exist $n^T \in \bbNpos$ and
    $a^T_v, b^T_v, a^T_{u, 1}, a^T_{u, 2}, b^T_u, a^T_w \in \bbQ$
    such that, for every $n_1, n_2 \ge n^T$,
    letting $\cG$ be the $(n_1, n_2)$-colored-bipolar graph,
    we have
    \begin{equation}
        \interp{T}{\cG}{v}
        \ =\ 
        a^T_v + b^T_v \cdot (n_1 + n_2),
        \quad
        \interp{T}{\cG}{u_t}
        \ =\ 
        a^T_{u, t} + b^T_u \cdot n_t,
        \quad\text{and}\quad
        \interp{T}{\cG}{w_{t, i}}
        \ =\ 
        a^T_w,
        \quad\text{for $t \in \set{1, 2}$ and $1 \le i \le n_t$}.
    \end{equation}
\end{lemma}
\begin{proof}
    We prove the lemma by simultaneous structural induction on formulas and terms.

    \myparagraph{Induction on formulas}
    The cases of the truth constant, atomic formulas, negation, and conjunction are straightforward.
    We therefore consider only the case of test
    in the induction on formulas.
    \begin{compactitem}
        \item \itemtitle{Test}
            Suppose that $\varphi := (T \ge 0)$.
            By the induction hypothesis,
            there exist $n^T \in \bbNpos$ and
            $a^T_v, b^T_v, a^T_{u, 1}, a^T_{u, 2}, b^T_u, a^T_w \in \bbQ$
            satisfying the claimed properties.

            By the definition of interpretation, for every $n_1, n_2 \ge n^T$,
            letting $\cG$ be the $(n_1, n_2)$-colored-bipolar graph,
            for every $t \in \set{1, 2}$ and $1 \le i \le n_t$,
            we have
            \begin{equation*}
                \interp{\varphi}{\cG}{v}
                \ =\ \unitp{a^T_v + b^T_v(n_1 + n_2)},
                \quad
                \interp{\varphi}{\cG}{u_t}
                \ =\ \unitp{a^T_{u, t} + b^T_u \cdot n_t},
                \quad\text{and}\quad
                \interp{\varphi}{\cG}{w_{t, i}}
                \ =\ \unitp{a^T_w}.
            \end{equation*}
            Since the sign of a linear function eventually stabilizes,
            we can choose a sufficiently large $n^\varphi \ge n^T$
            such that all these interpretations remain constant for every $n_1, n_2 \ge n^\varphi$.
            Thus, the claimed property holds for $\varphi$.
    \end{compactitem}

    \myparagraph{Induction on terms}
    The cases of constant terms, constant multiplication, and summation are straightforward.
    We therefore consider only basic, $\prefixS$-, and $\prefixF$-walk concatenations.
    We focus on the case $\dir=\modalout$, as the case $\dir=\modalself$ is straightforward.
    \begin{compactitem}
        \item \itemtitle{Basic walk concatenation}
            Suppose that $T := \atomterm{\modalout}{\varphi}$.
            By the induction hypothesis,
            there exist $n^\varphi \in \bbNpos$ and
            $a^\varphi_v, a^\varphi_{u, 1}, a^\varphi_{u, 2}, a^\varphi_w \in \set{0, 1}$
            satisfying the claimed properties.

            Choose $n^T := n^\varphi$.
            For every $n_1, n_2 \ge n^T$,
            let $\cG$ be the corresponding $(n_1, n_2)$-colored-bipolar graph.
            By the induction hypothesis and the definition of interpretation, we have
            \begin{equation*}
                \begin{aligned}
                    \interp{T}{\cG}{v}
                    \ =\ &
                    \interp{\varphi}{\cG}{u_1} + \interp{\varphi}{\cG}{u_2}
                    \ =\ 
                    a^\varphi_{u, 1} + a^\varphi_{u, 2} \\
                    \interp{T}{\cG}{u_t}
                    \ =\ &
                    \sum_{i \in \intsinterval{n_t}} \interp{\varphi}{\cG}{w_{t, i}}
                    \ =\ 
                    n_t \cdot a^\varphi_{w} \\
                    \interp{T}{\cG}{w_t}
                    \ =\ &
                    0.
                \end{aligned}
            \end{equation*}
            Thus, the claimed property holds for $T$.

        \item \itemtitle{$\prefixS$-walk concatenation}
            Suppose that $T := \atomterm{\modalout}{\top} \concat T'$.
            By the induction hypothesis,
            there exist $n^{T'} \in \bbNpos$ and
            $a^{T'}_v, b^{T'}_v, a^{T'}_{u, 1}, a^{T'}_{u, 2}, b^{T'}_u, a^{T'}_w \in \bbQ$
            satisfying the claimed properties.

            Choose $n^T := n^{T'}$.
            For every $n_1, n_2 \ge n^T$,
            let $\cG$ be the corresponding $(n_1, n_2)$-colored-bipolar graph.
            By the induction hypothesis and the definition of interpretation, we have
            \begin{equation*}
                \begin{aligned}
                    \interp{T}{\cG}{v}
                    \ =\ &
                    \interp{T'}{\cG}{u_1} + \interp{T'}{\cG}{u_2}
                    \ =\ 
                    a^{T'}_{u, 1} + a^{T'}_{u, 2} + b^{T'}_u \cdot (n_1 + n_2) \\
                    \interp{T}{\cG}{u_t}
                    \ =\ &
                    \sum_{i \in \intsinterval{n_t}} \interp{T'}{\cG}{w_{t, i}}
                    \ =\ 
                    n_t \cdot a^{T'}_{w} \\
                    \interp{T}{\cG}{w_t}
                    \ =\ &
                    0.
                \end{aligned}
            \end{equation*}

        \item \itemtitle{$\prefixF$-walk concatenation}
            Suppose that $T := \atomterm{\modalout}{T'\ge 0}\concat T'$.
            By the induction hypothesis,
            there exist $n^{T'} \in \bbNpos$ and
            $a^{T'}_v, b^{T'}_v, a^{T'}_{u, 1}, a^{T'}_{u, 2}, b^{T'}_u, a^{T'}_w \in \bbQ$
            satisfying the claimed properties.

            If $b^{T'}_u = 0$, we choose $n^T := n^{T'}$.
            Otherwise, we choose
            \begin{equation*}
                n^T := \max\left(n^{T'}, \ceil{\frac{\abs{a^{T'}_{u, 1}}}{\abs{b^{T'}_u}}} + 1, \ceil{\frac{\abs{a^{T'}_{u, 2}}}{\abs{b^{T'}_u}}} + 1\right).
            \end{equation*}

            For every $n_1, n_2 \ge n^T$,
            let $\cG$ be the corresponding $(n_1, n_2)$-colored-bipolar graph.
            We verify the claimed property for each type of vertices.
            \begin{compactitem}
                \item \itemtitle{$v$}
                    By the induction hypothesis and Lemma~\ref{lemma:term_encode_act},
                    it holds that
                    \begin{equation*}
                        \begin{aligned}
                            \interp{T}{\cG}{v}
                            \ =\ &
                            \relup{\interp{T'}{\cG}{u_1}} + \relup{\interp{T'}{\cG}{u_2}} \\
                            \ =\ &
                            \relup{a^{T'}_{u, 1} + b^{T'}_u \cdot n_1} + \relup{a^{T'}_{u, 2} + b^{T'}_u \cdot n_2}.
                        \end{aligned}
                    \end{equation*}

                    If $b^{T'}_u = 0$,
                    then we have $\interp{T}{\cG}{v} = \relup{a^{T'}_{u, 1}} + \relup{a^{T'}_{u, 2}}$.

                    If $b^{T'}_u < 0$, for $t \in \set{1, 2}$,
                    since
                    \begin{equation*}
                        n_t
                        \ \ge\ 
                        \ceil{\frac{\abs{a^{T'}_{u, t}}}{\abs{b^{T'}_u}}} + 1,
                    \end{equation*}
                    it holds that
                    $a^{T'}_{u, t} + b^{T'}_u \cdot n_t \le 0$.
                    Hence $\interp{T}{\cG}{v} = 0$.

                    If $b^{T'}_u > 0$,
                    it holds that
                    $a^{T'}_{u, t} + b^{T'}_u \cdot n_t \ge 0$.
                    Hence $\interp{T}{\cG}{v} = a^{T'}_{u, 1} + a^{T'}_{u, 2} + b^{T'}_u(n_1 + n_2)$.

                \item \itemtitle{$u_t$}
                    By Lemma~\ref{lemma:term_encode_act} and definition of interpretation, it holds that
                    \begin{equation*}
                        \interp{T}{\cG}{u_t}
                        \ =\ 
                        \sum_{i \in \intsinterval{n_t}} \relup{\interp{T'}{\cG}{w_{t, i}}}
                        \ =\ 
                        n_t \cdot \relup{a^{T'}_{w}}.
                    \end{equation*}

                \item \itemtitle{$w_{t, i}$}
                    Since there is no outgoing neighbor of $w_{t, i}$,
                    we have $\interp{T}{\cG}{w_{t,i}} = 0$.
            \end{compactitem}
            Thus, the claimed property holds for $T$.
    \end{compactitem}
\end{proof}

\subsection{The proof of the separation}

Finally, we obtain the following lemma, which completes the proof of Theorem~\ref{thm:blFMMP_le_blMMP}.
\begin{lemma}
    \hfill
    \begin{compactitem}
        \item
            No $\olFMMP$ formula captures Boolean query of Property~\ref{prop:sep_olFMMP_olMMP}.
        \item
            No $\olFMMP$ term captures numerical query of Property~\ref{prop:sep_olFMMP_olMMP}.
    \end{compactitem}
\end{lemma}

\begin{proof}
    \myparagraph{Boolean}
    Suppose, towards a contradiction, that an $\olFMMP$ formula $\varphi$
    captures the Boolean query of Property~\ref{prop:sep_olFMMP_olMMP}.
    By Lemma~\ref{lemma:invariant_blFMMP_bipolar},
    there exist $n^\varphi \in \bbNpos$ and $a^\varphi_v \in \set{0, 1}$ such that,
    for every $n_1, n_2 \ge n^\varphi$,
    letting $\cG$ be the corresponding $(n_1, n_2)$-colored-bipolar graph, we have
    \begin{equation*}
        \interp{\varphi}{\cG}{v}
        \ =\ a^\varphi_v.
    \end{equation*}

    Choose $n > n^\varphi$ and let $\cG_1$ and $\cG_2$
    be the $(n, n)$- and $(n-1, n+1)$-colored-bipolar graphs, respectively.
    By Lemma~\ref{lemma:invariant_blFMMP_bipolar},
    we have
    \begin{equation*}
        (\cG_1, v) \models \varphi
        \quad\Longleftrightarrow\quad
        (\cG_2, v) \models \varphi.
    \end{equation*}
    However, by the definition of Property~\ref{prop:sep_olFMMP_olMMP},
    the Boolean query holds for $(\cG_1, v)$ but not for $(\cG_2, v)$,
    since $n = n$ whereas $n - 1\ne n + 1$.
    This contradicts our assumption.

    \myparagraph{Numerical}
    Suppose, towards a contradiction, that an $\olFMMP$ term $T$
    captures the numerical query of Property~\ref{prop:sep_olFMMP_olMMP}.

    By Lemma~\ref{lemma:invariant_blFMMP_bipolar},
    there exist $n^T \in \bbNpos$ and $a^T_v, b^T_v \in \bbQ$ such that,
    for every $n_1, n_2 \ge n^T$,
    letting $\cG$ be the corresponding $(n_1, n_2)$-colored-bipolar graph, we have
    \begin{equation*}
        \interp{T}{\cG}{v}
        \ =\
        a^T_v + b^T_v(n_1 + n_2).
    \end{equation*}

    Choose $n > n^T$ and let $\cG_1$ and $\cG_2$
    be the $(n, n)$- and $(n - 1, n + 1)$-colored-bipolar graphs, respectively.
    Since both parameter pairs have the same sum,
    the invariant implies that
    \begin{equation*}
        \interp{T}{\cG_1}{v}
        \ =\ 
        a^T_v + 2n b^T_v
        \ =\ 
        \interp{T}{\cG_2}{v}.
    \end{equation*}
    However, the numerical query of Property~\ref{prop:sep_olFMMP_olMMP}
    takes the values $n$ and $n + 1$ on $(\cG_1, v)$ and $(\cG_2, v)$, 
    respectively.
    This contradicts the assumption that $T$ captures the query.
\end{proof}

\newpage 

\section{Proofs from Section~\ref{sec:undec}: Undecidability of satisfiability for outgoing-only $\{\trrelu, \id\}$-GNNs
and for local $\{\trrelu, \id\}$-GNNs, via $\ogSMMP$ and $\blSMMP$} \label{appx:undec}

Recall that our  main undecidability results for outgoing-only $\{\trrelu, \id\}$-GNNs
and for local $\{\trrelu, \id\}$-GNNs follow from undecidability results stated and proven at the level of logics, due to
our effective translations. In particular, the undecidability results follow from the following result in the body of the paper:


\thmundec*

The undecidability proofs rely on the classical result that \emph{Hilbert's tenth problem is undecidable}.
\begin{definition}[Simple equation system]\label{def:simple_eq_sys}
    A \emph{simple equation system $\varepsilon$} (with $n$ variables and $m$ equations) 
    is a set of $m$ equations of one of the forms 
    $\upsilon_{t_1} = 1$, 
    $\upsilon_{t_1} = \upsilon_{t_2} + \upsilon_{t_3}$, or 
    $\upsilon_{t_1} = \upsilon_{t_2} \cdot \upsilon_{t_3}$,
    where $1 \le t_1, t_2, t_3 \le n$ are pairwise distinct.
    We say the system $\varepsilon$ is solvable if it has a solution in $\bbN$.
\end{definition}

\begin{theorem}[\cite{hilbert_tenth}]
    The solvability of simple equation systems is undecidable.
\end{theorem}

\subsection{Undecidability of Satisfiability for $\ogSMMP$} \label{sec:undec_ogSMMP}

We prove the undecidability of satisfiability for $\ogSMMP$ by reduction from the solvability problem for simple equation systems.
Fix a simple equation system $\varepsilon$ with $n$ variables and $m$ equations.
Without loss of generality, assume that the first $m^\textmul$ equations are multiplication equations,
the next $m^\textconst$ are constant assignments, and the remaining $m^\textadd$ are addition equations,
where $m^\textmul + m^\textconst + m^\textadd = m$.

We define the corresponding $\ogSMMP$ formula as follows.
\begin{definition}[$\Psi^\ogSMMP_\varepsilon$] \label{def:eqsys_to_ogSMMP}
    Let the vocabulary consist of unary predicates
    $P_1, \ldots, P_n$ and $Q_1, \ldots, Q_{m^\textmul}$.
    
    We first define terms representing the variable assignments and auxiliary values used to encode multiplication:
    \begin{equation*}
        \begin{alignedat}{2}
            \termass{i}
            \ :=\ &
            \atomterm{\modalglobal}{P_i},
            \quad && \text{for $1 \le i \le n$} \\
            \termmul{i}
            \ :=\ &
            \atomterm{\modalout}{Q_i},
            \quad && \text{for $1 \le i \le m^\textmul$} \\
        \end{alignedat}
    \end{equation*}

    For each multiplication constraint $1 \le t \le m^\textmul$,
    we define two auxiliary formulas that restrict the values of the corresponding auxiliary term:
    \begin{equation*}
        \psi^{\textmul, 1}_t
        \ :=\ 
        (\termmul{t} = 0) \lor (\termmul{t} = \termass{t_3})
        \quad{and}\quad
        \psi^{\textmul, 2}_t
        \ :=\ 
        (\termmul{t} = \termass{t_3}).
    \end{equation*}

    We then define formulas encoding the constraints of $\varepsilon$.
    For each multiplication constraint $1 \le t \le m^\textmul$, let
    \begin{equation*}
        \varphi^\textmul_t
        \ :=\ 
        \left(
            \termass{t_1} = \atomterm{\modalout}{\top} \concat \termmul{t}
        \right)
        \land
        \left(
            \forall^\modalout\ \psi^{\textmul, 1}_t
        \right)
        \land
        \left(
            \left(
                \termass{t_3} > 0
            \right)
            \to
            \left(
                \atomterm{\modalout}{\psi^{\textmul, 2}_t} = \termass{t_2}
            \right)
        \right).
    \end{equation*}
    For other types of constraint,
    we define
    \begin{equation*}
        \begin{alignedat}{2}
            \varphi^\textconst_t
            \ :=\ &
            \termass{t_1} = 1,
            \quad && \text{for $m^\textmul < t \le m^\textmul + m^\textconst$} \\
            \varphi^\textadd_t
            \ :=\ &
            \termass{t_1} = \termass{t_2} + \termass{t_3},
            \quad && \text{for $m^\textmul + m^\textconst < t \le m$}. \\
        \end{alignedat}
    \end{equation*}

    Finally, we define
    \begin{equation*}
        \Psi^\ogSMMP_\varepsilon
        \ :=\ 
        \bigwedge_{t \in \intsinterval{m^\textmul}}
        \varphi^\textmul_t
        \land
        \bigwedge_{t \in \intinterval{m^\textmul + 1}{m^\textmul + m^\textconst}} \varphi^\textconst_{t}
        \land
        \bigwedge_{t \in \intinterval{m^\textmul + m^\textconst + 1}{m}} \varphi^\textadd_{t}
    \end{equation*}

    By construction, $\Psi^\ogSMMP_\varepsilon$ is an $\ogSMMP$ formula.
\end{definition}

For one direction, suppose that $\varepsilon$ has a solution
\begin{equation*}
    \set{\upsilon_t \gets a_t}_{t \in \intsinterval{n}}.
\end{equation*}

We first construct a structure $\cG_\varepsilon$ as follows.
\begin{definition}[$\cG_\varepsilon$] \label{def:eqsys_struct}
    The structure $\cG_\varepsilon$ consists of the following four types of vertices:
    \begin{compactitem}
        \item \itemtitle{$v$}
            A unique root vertex $v$ satisfying no unary predicates.

        \item \itemtitle{$u_{t, i}$}
            For every $1 \le t \le m^\textmul$ and $1 \le i \le a_{t_2}$,
            a vertex $u_{t, i}$ satisfying no unary predicates,
            with an edge from $v$ to $u_{t, i}$.

        \item \itemtitle{$q_{t, i}$}
            For every $1 \le t \le m^\textmul$ and $1 \le i \le a_{t_3}$,
            a vertex $q_{t, i}$ satisfying $Q_t$.
            For every $1 \le j \le a_{t_2}$,
            there is an edge from $u_{t, j}$
            to $q_{t, i}$.

        \item \itemtitle{$p_{i, j}$}
            For every $1 \le i \le n$ and $1 \le j \le a_i$,
            a vertex $p_{i, j}$ satisfying $P_i$,
            with an edge from $v$ to $p_{i, j}$.
    \end{compactitem}

    No other vertices or edges occur in $\cG_\varepsilon$.
    In particular, the outgoing neighbors of $v$ are precisely the vertices $u_{t, i}$
    for $1 \le t \le m^\textmul$ and $1 \le i \le a_{t_2}$, and
    vertices $p_{i, j}$
    for $1 \le i \le n$ and $1 \le j \le a_i$.
    The outgoing neighbors of each $u_{t, i}$ are precisely the vertices $q_{t, j}$
    for $1 \le j \le a_{t_3}$.

    See Figure~\ref{fig:gvarepsilon} for an illustration.
    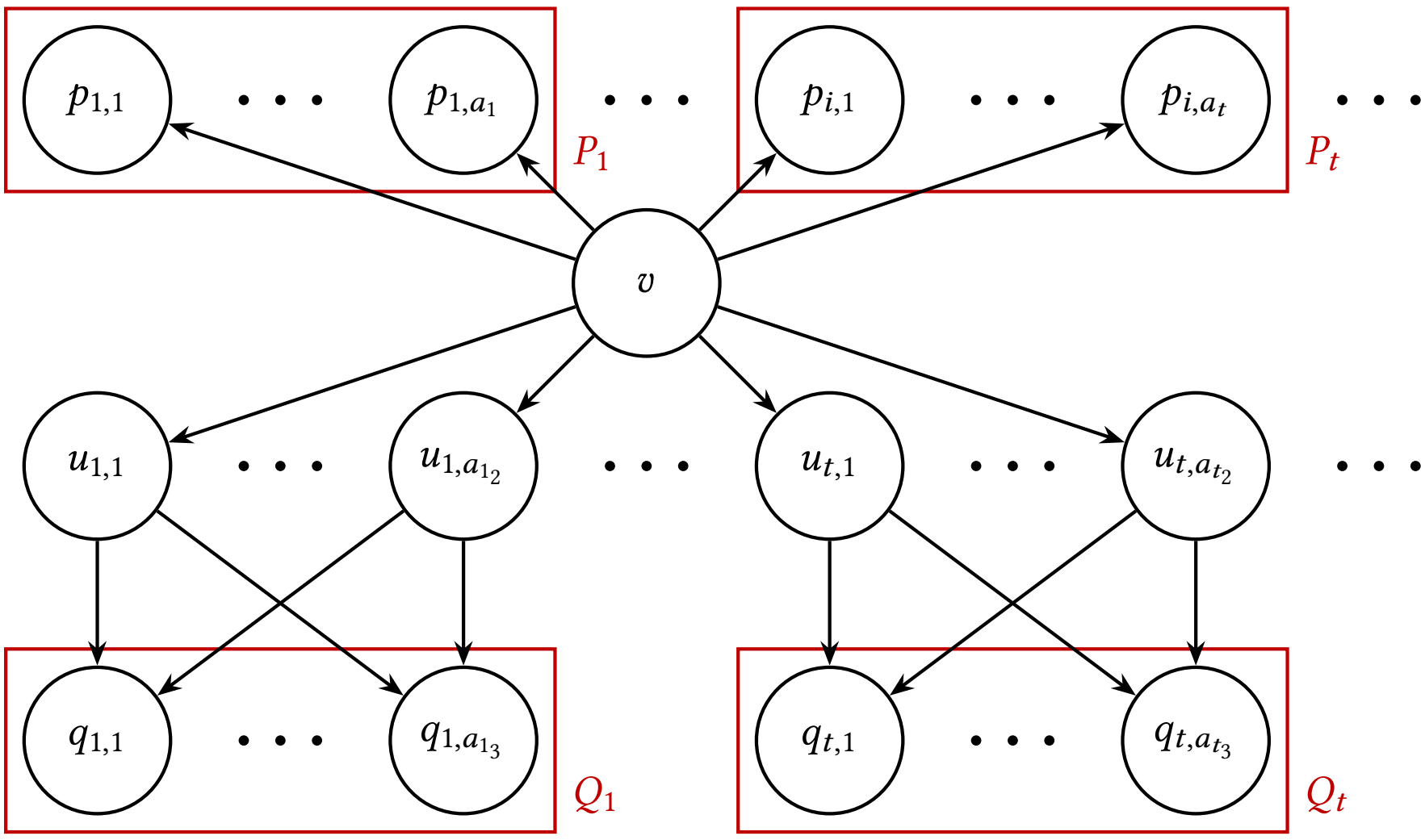
\begin{figure}[ht]
        \centering
        \begin{tikzpicture}
    \Node{v}{(0,0)}{v}

    \Node{p11}{(-3, 1)}{p_{1, 1}}
    \Node{p1l}{(-1, 1)}{p_{1, a_1}}
    \Nodecdots{(-2, 1)}
    \Nodebox{(-3, 1)}{(-1, 1)}{$P_1$}
    \Nodecdots{( 0, 1)}

    \Node{pi1}{( 1, 1)}{p_{i, 1}}
    \Node{pil}{( 3, 1)}{p_{i, a_t}}
    \Nodecdots{( 2, 1)}
    \Nodebox{(1, 1)}{(3, 1)}{$P_t$}
    \Nodecdots{( 4, 1)}

    \Node{u11}{(-3, -1)}{u_{1, 1}}
    \Node{u1l}{(-1, -1)}{u_{1, a_{1_2}}}
    \Node{ut1}{( 1, -1)}{u_{t, 1}}
    \Node{utl}{( 3, -1)}{u_{t, a_{t_2}}}
    \Nodecdots{(-2, -1)}
    \Nodecdots{( 0, -1)}
    \Nodecdots{( 2, -1)}
    \Nodecdots{( 4, -1)}

    \Node{q11}{(-3, -2.5)}{q_{1, 1}}
    \Node{q1l}{(-1, -2.5)}{q_{1, a_{1_3}}}
    \Nodecdots{(-2, -2.5)}
    \Nodebox{(-3, -2.5)}{(-1, -2.5)}{$Q_1$}

    \Node{qt1}{( 1, -2.5)}{q_{t, 1}}
    \Node{qtl}{( 3, -2.5)}{q_{t, a_{t_3}}}
    \Nodecdots{( 2, -2.5)}
    \Nodebox{(1, -2.5)}{(3, -2.5)}{$Q_t$}

    \GraphEdge{v}{p11}
    \GraphEdge{v}{p1l}
    \GraphEdge{v}{pi1}
    \GraphEdge{v}{pil}

    \GraphEdge{v}{u11}
    \GraphEdge{v}{u1l}
    \GraphEdge{v}{ut1}
    \GraphEdge{v}{utl}

    \GraphEdge{u11}{q11}
    \GraphEdge{u11}{q1l}
    \GraphEdge{u1l}{q11}
    \GraphEdge{u1l}{q1l}

    \GraphEdge{ut1}{qt1}
    \GraphEdge{ut1}{qtl}
    \GraphEdge{utl}{qt1}
    \GraphEdge{utl}{qtl}
\end{tikzpicture}
        \caption{Illustration of $\cG_\varepsilon$. The red box encloses vertices satisfying a specific unary predicate.}
        \label{fig:gvarepsilon}
    \end{figure}
\end{definition}

\begin{lemma} \label{lemma:undec_ogSMMP_1}
    If the simple equation system $\varepsilon$ is solvable,
    then the formula $\Psi^\ogSMMP_\varepsilon$ is satisfiable.
\end{lemma}

\begin{proof}
    We argue that $(\cG_\varepsilon, v) \models \Psi^\ogSMMP_\varepsilon$.

    First, for every $1 \le i \le n$
    since exactly $a_i$ vertices satisfy $P_i$,
    for every vertex $w$, we have
    \begin{equation*}
        \interp{\termass{i}}{\cG_\varepsilon}{w}
        \ =\ 
        a_i.
    \end{equation*}

    Next, for each $1 \le t \le m^\textmul$,
    the only vertices satisfying $Q_t$ are $q_{t, 1}, \ldots, q_{t, a_{t_3}}$.
    By construction, we have
    \begin{equation*}
        \interp{\termmul{t}}{\cG_\varepsilon}{w}
        \ =\ 
        \begin{dcases}
            a_{t_3}, & \text{if $w = u_{t, i}$ for some $1 \le i \le a_{t_2}$}, \\
            0,       & \text{otherwise}.
        \end{dcases}
    \end{equation*}

    We verify that $v$ satisfies every conjunct of $\Psi^\ogSMMP_\varepsilon$.
    \begin{compactitem}
        \item \itemtitle{$\varphi^\textmul_t$}
            Fix $1 \le t \le m^\textmul$.
            By construction, every outgoing neighbor $u$ of $v$ satisfies
            $\interp{\termmul{t}}{\cG_\varepsilon}{u} \in \set{0, a_{t_3}}$.
            Since $\interp{\termass{t_3}}{\cG_\varepsilon}{u} = a_{t_3}$,
            every outgoing neighbor of $v$ satisfies $\psi^{\textmul,1}_t$.
            Thus, the second conjunct of $\varphi^\textmul_t$ holds.

            We next distinguish two cases.
            \begin{compactitem}
                \item \itemtitle{$a_{t_3} = 0$}
                    In this case, the third conjunct holds trivially.
                    Moreover, $\interp{\termmul{t}}{\cG_\varepsilon}{u} = 0$
                    for every outgoing neighbor $u$ of $v$,
                    which implies that
                    \begin{equation*}
                        \begin{aligned}
                            \sum_{u \in \nbr{\out}(v)}
                            \interp{\termmul{t}}{\cG_\varepsilon}{u}
                            \ =\ 
                            0.
                        \end{aligned}
                    \end{equation*}
                    Thus, the first conjunct holds.

                \item \itemtitle{$a_{t_3} > 0$}
                    In this case, exactly $a_{t_2}$ outgoing neighbors of $v$
                    satisfy $\interp{\termmul{t}}{\cG_\varepsilon}{u} = a_{t_3}$,
                    and all other outgoing neighbors have value $0$.
                    Hence, exactly $a_{t_2}$ outgoing neighbors
                    satisfy $\psi^{\textmul, 2}_t$.
                    Since $a_{t_2} = \interp{\termass{t_2}}{\cG_\varepsilon}{v}$,
                    the third conjunct holds.

                    Moreover, by the construction,
                    \begin{equation*}
                        \begin{aligned}
                            \sum_{u \in \nbr{\out}(v)}
                            \interp{\termmul{t}}{\cG_\varepsilon}{u}
                            \ =\ &
                            \sum_{i \in \intsinterval{a_{t_2}}}
                            \interp{\termmul{t}}{\cG_\varepsilon}{u_{t, i}} \\
                            \ =\ &
                            \sum_{i \in \intsinterval{a_{t_2}}} a_{t_3}
                            \ =\ 
                            a_{t_2} \cdot a_{t_3}
                            \ =\ 
                            a_{t_1}
                            \ =\ 
                            \interp{\termass{t_1}}{\cG_\varepsilon}{v}.
                        \end{aligned}
                    \end{equation*}
                    Thus, the first conjunct holds.
            \end{compactitem}
            Since all conjuncts hold in both cases,
            we conclude that $(\cG_\varepsilon, v) \models \varphi^\textmul_t$.
            
        \item \itemtitle{$\varphi^\textconst_t$}
            For $m^\textmul < t \le m^\textmul + m^\textconst$,
            the corresponding constraint of $\varepsilon$ requires $a_{t_1} = 1$.
            Hence,
            \begin{equation*}
                \interp{\termass{t_1}}{\cG_\varepsilon}{v}
                \ =\ 
                a_{t_1}
                \ =\ 
                1.
            \end{equation*}
            Therefore, $(\cG_\varepsilon, v) \models \varphi^\textconst_t$.

        \item \itemtitle{$\varphi^\textadd_t$}
            For $m^\textmul + m^\textconst < t \le m$,
            the corresponding constraint of $\varepsilon$ requires $a_{t_1} = a_{t_2} + a_{t_3}$.
            Consequently,
            \begin{equation*}
                \interp{\termass{t_1}}{\cG_\varepsilon}{v}
                \ =\ 
                a_{t_1}
                \ =\ 
                a_{t_2}+a_{t_3}
                \ =\ 
                \interp{\termass{t_2}}{\cG_\varepsilon}{v} + \interp{\termass{t_3}}{\cG_\varepsilon}{v}.
            \end{equation*}
            Therefore,
            $(\cG_\varepsilon, v) \models \varphi^\textadd_t$.
    \end{compactitem}

    Thus, $v$ satisfies every conjunct of $\Psi^\ogSMMP_\varepsilon$,
    and hence $(\cG_\varepsilon, v) \models \Psi^\ogSMMP_\varepsilon$.
\end{proof}

For the converse direction, we first establish the following property of $\varphi^\textmul_t$.
\begin{lemma} \label{lemma:undec_ogSMMP_mul}
    Let $(\cG, v)$ be a pointed structure.
    If $(\cG, v) \models \Psi^\ogSMMP_\varepsilon$,
    then, for every multiplication constraint $1 \le t \le m^\textmul$
    and every outgoing neighbor $u$ of $v$,
    \begin{equation*}
        \interp{\termmul{t}}{\cG}{u}
        \ =\ 
        \interp{\psi^{\textmul, 2}_t}{\cG}{u} \cdot \interp{\termass{t_3}}{\cG}{v}.
    \end{equation*}
\end{lemma}

\begin{proof}
    Fix $1 \le t \le m^\textmul$.
    Since $(\cG, v) \models \varphi^\textmul_t$,
    the second conjunct of $\varphi^\textmul_t$
    ensures that every outgoing neighbor $u$ of $v$ satisfies $\psi^{\textmul, 1}_t$,
    which implies that
    \begin{equation*}
        \interp{\termmul{t}}{\cG}{u}
        \ =\ 0
        \quad\text{or}\quad
        \interp{\termmul{t}}{\cG}{u}
        \ =\ 
        \interp{\termass{t_3}}{\cG}{u}
    \end{equation*}

    Next, if $(\cG, u) \models \psi^{\textmul, 2}_t$, then
    \begin{equation*}
        \interp{\termmul{t}}{\cG}{u}
        \ =\ 
        \interp{\termass{t_3}}{\cG}{u}.
    \end{equation*}
    Otherwise, if $(\cG, u) \not\models \psi^{\textmul, 2}_t$.
    Since $u$ satisfies $\psi^{\textmul,1}_t$,
    we must have $\interp{\termmul{t}}{\cG}{u} = 0$.

    Thus, in both cases,
    \begin{equation*}
        \interp{\termmul{t}}{\cG}{u}
        \ =\ 
        \interp{\psi^{\textmul,2}_t}{\cG}{u}
        \cdot
        \interp{\termass{t_3}}{\cG}{u}.
    \end{equation*}

    Finally, since $\termass{t_3}$ uses the global modality $\modalglobal$,
    its interpretation is independent of the choice of vertex.
    In particular,
    \begin{equation*}
        \interp{\termass{t_3}}{\cG}{u}
        \ =\ 
        \interp{\termass{t_3}}{\cG}{v}.
    \end{equation*}
    The desired equality follows.
\end{proof}

\begin{lemma} \label{lemma:undec_ogSMMP_2}
    If the formula $\Psi^\ogSMMP_\varepsilon$ is satisfiable,
    then the simple equation system $\varepsilon$ is solvable.
\end{lemma}

\begin{proof}
    Let $(\cG, v)$ be a pointed structure such that $(\cG, v) \models \Psi^\ogSMMP_\varepsilon$.
    We claim that the assignment
    \begin{equation*}
        \set{\upsilon_t \gets \interp{\termass{t}}{\cG}{v}}_{t \in \intsinterval{n}}
    \end{equation*}
    is a solution to $\varepsilon$.
    We verify that it satisfies every constraint.
    \begin{compactitem}
        \item \itemtitle{Multiplication}
            For $1 \le t \le m^\textmul$,
            we have $(\cG, v) \models \varphi^\textmul$.
            By Lemma~\ref{lemma:undec_ogSMMP_mul},
            for every outgoing neighbor $u$ of $v$,
            \begin{equation*}
                \interp{\termmul{t}}{\cG}{u}
                \ =\ 
                \interp{\psi^{\textmul, 2}}{\cG}{u} \cdot \interp{\termass{t_3}}{\cG}{v}.
            \end{equation*}
            We next distinguish two cases.
            \begin{compactitem}
                \item \itemtitle{$\interp{\termass{t_3}}{\cG}{v} = 0$}
                    In this case, $\interp{\termmul{t}}{\cG}{u} = 0$ for every outgoing neighbor $u$ of $v$.
                    Hence
                    \begin{equation*}
                        \interp{\termass{t_1}}{\cG}{v}
                        \ =\ 
                        \sum_{u \in \nbr{\out}(v)} \interp{\termmul{t}}{\cG}{u}
                        \ =\ 
                        0
                        \ =\ 
                        \interp{\termass{t_2}}{\cG}{v} \cdot \interp{\termass{t_3}}{\cG}{v}.
                    \end{equation*}
                    Thus, the assignment satisfies the $t^{th}$ multiplication constraint.

                \item \itemtitle{$\interp{\termass{t_3}}{\cG}{v} > 0$}
                    In this case, the third conjunct of $\varphi^\textmul_t$ ensures that
                    \begin{equation*}
                        \sum_{u \in \nbr{\out}(v)}
                        \interp{\psi^{\textmul, 2}_t}{\cG}{u}
                        \ =\ 
                        \termass{t_2}.
                    \end{equation*}
                    Together with the first conjunct of $\varphi^\textmul_t$, we obtain
                    \begin{equation*}
                        \begin{aligned}
                            \interp{\termass{t_1}}{\cG}{v}
                            \ =\ &
                            \sum_{u \in \nbr{\out}(v)} \interp{\termmul{t}}{\cG}{u} \\
                            \ =\ &
                            \sum_{u \in \nbr{\out}(v)}
                            \interp{\psi^{\textmul, 2}}{\cG}{u} \cdot \interp{\termass{t_3}}{\cG}{v}
                            \ =\ 
                            \interp{\termass{t_2}}{\cG}{v} \cdot \interp{\termass{t_3}}{\cG}{v}.
                        \end{aligned}
                    \end{equation*}
                    Thus, the assignment satisfies the $t^{th}$ multiplication constraint.
            \end{compactitem}

        \item \itemtitle{Constant}
            For $m^\textmul < t \le m^\textmul + m^\textconst$,
            we have $(\cG, v) \models \varphi^\textconst$,
            which implies that
            \begin{equation*}
                \interp{\termass{t_1}}{\cG}{v}
                \ =\ 
                1.
            \end{equation*}
            Therefore the assignment satisfies the $t^{th}$ constraint.

        \item \itemtitle{Addition}
            For $m^\textmul + m^\textconst < t \le m$,
            we have $(\cG, v) \models \varphi^\textadd$,
            which implies that
            \begin{equation*}
                \interp{\termass{t_1}}{\cG}{v}
                \ =\ 
                \interp{\termass{t_2}}{\cG}{v} + \interp{\termass{t_3}}{\cG}{v}.
            \end{equation*}
            Therefore the assignment satisfies the $t^{th}$ constraint.
    \end{compactitem}

    Hence the assignment satisfies every constraint of $\varepsilon$,
    so $\varepsilon$ is solvable.
\end{proof}

Combining Lemmas~\ref{lemma:undec_ogSMMP_1} and~\ref{lemma:undec_ogSMMP_2},
we obtain the first part of Theorem~\ref{thm:undec}.

\subsection{Undecidability of Satisfiability for $\blSMMP$} \label{sec:undec_blSMMP}
We now turn to the second part of Theorem \ref{thm:undec}.

We adopt the same convention for simple equation systems as in Section~\ref{sec:undec_ogSMMP}.
The construction is similar to the outgoing-only case,
except that we use the incoming modality to propagate variable assignments from the root to its outgoing neighbors.

\begin{definition}[$\Psi^\blSMMP_\varepsilon$] \label{def:eqsys_to_blSMMP}
    We modify the construction in Definition~\ref{def:eqsys_to_ogSMMP} as follows.

    First, for each $1 \le i \le n$, we replace the global modality in $\termass{i}$ with the outgoing modality:
    \begin{equation*}
        \termass{i}
        \ :=\ 
        \atomterm{\modalout}{P_i}.
    \end{equation*}

    Next, for each multiplication constraint $1 \le t \le m^\textmul$,
    we modify the auxiliary formulas by replacing
    $\termass{t_3}$ with $\atomterm{\modalinc}{\top}\concat\termass{t_3}$:
    \begin{equation*}
        \psi^{\textmul, 1}_t
        \ :=\ 
        (\termmul{t} = 0) \vee (\termmul{t} = \atomterm{\modalinc}{\top} \concat \termass{t_3})
        \mbox{ and }
        \psi^{\textmul, 2}_t
        \ :=\ 
        (\termmul{t} = \atomterm{\modalinc}{\top} \concat \termass{t_3}).
    \end{equation*}

    The formulas $\varphi^\textmul_t$, $\varphi^\textconst_t$, and $\varphi^\textadd_t$ are defined as in
    Definition~\ref{def:eqsys_to_ogSMMP}, using the modified terms and auxiliary formulas.

    Finally, we define
    \begin{equation*}
        \Psi^\blSMMP_\varepsilon
        \ :=\ 
        \bigwedge_{t \in \intsinterval{m^\textmul}}
        \varphi^\textmul_t
        \land
        \bigwedge_{t \in \intinterval{m^\textmul + 1}{m^\textmul + m^\textconst}} \varphi^\textconst_{t}
        \land
        \bigwedge_{t \in \intinterval{m^\textmul + m^\textconst + 1}{m}} \varphi^\textadd_{t}
        \land
        \forall^\modalout
        \left(
            \atomterm{\modalinc}{\top}
            \ =\ 
            1
        \right).
    \end{equation*}

    By construction, $\Psi^\blSMMP_\varepsilon$ is an $\blSMMP$ formula.
\end{definition}

For one direction, suppose that $\varepsilon$ has a solution
\begin{equation*}
    \set{\upsilon_t \gets a_t}_{t \in \intsinterval{n}}.
\end{equation*}

We argue that the ``root'' vertex $v$ in the structure $\cG_\varepsilon$,
defined in Definition~\ref{def:eqsys_struct},
satisfies $\Psi^\blSMMP_\varepsilon$. 
\begin{lemma} \label{lemma:undec_blSMMP_1}
    If the simple equation system $\varepsilon$ is solvable,
    then the formula $\Psi^\blSMMP_\varepsilon$ is satisfiable.
\end{lemma}

\begin{proof}
   Letting $v$ and $\cG_\varepsilon$ be as in Definition \ref{def:eqsys_struct}. We show that $(\cG_\varepsilon, v) \models \Psi^\blSMMP_\varepsilon$.

    First, for every $1 \le i \le n$, exactly $a_i$ vertices satisfy $P_i$,
    all of which are outgoing neighbors of $v$.
    Hence,
    \begin{equation*}
        \interp{\termass{i}}{\cG_\varepsilon}{v}
        \ =\ 
        a_i.
    \end{equation*}

    Next, as in the proof of Lemma~\ref{lemma:undec_ogSMMP_1},
    for every $1 \le t \le m^\textmul$
    and every vertex $w$, we have
    \begin{equation*}
        \interp{\termmul{t}}{\cG_\varepsilon}{w}
        \ =\ 
        \begin{dcases}
            a_{t_3}, & \text{if $w = u_{t, i}$ for some $1 \le i \le a_{t_2}$}, \\
            0,       & \text{otherwise}.
        \end{dcases}
    \end{equation*}

    We verify that the vertex $v$ in $\cG_\varepsilon$ 
    satisfies every conjunct of $\Psi^\blSMMP_\varepsilon$.
    The cases of $\varphi^\textconst_t$ and $\varphi^\textadd_t$ follow the proof of
    Lemma~\ref{lemma:undec_ogSMMP_1}.
    We therefore consider only the multiplication
    constraints and the additional conjunct.
    \begin{compactitem}
        \item \itemtitle{$\varphi^\textmul_t$}
            Fix $1 \le t \le m^\textmul$.
            By construction, every outgoing neighbor
            $u$ of $v$ has exactly one incoming
            neighbor, namely $v$.
            Therefore,
            \begin{equation*}
                \interp{\atomterm{\modalinc}{\top} \concat \termass{t_3}}{\cG_\varepsilon}{u}
                \ =\ 
                \sum_{w \in \nbr{\inc}(u)} \interp{\termass{t_3}}{\cG_\varepsilon}{w}
                \ =\ 
                \interp{\termass{t_3}}{\cG_\varepsilon}{v}
                \ =\ 
                a_{t_3}.
            \end{equation*}

            Consequently, the modified auxiliary formulas $\psi^{\textmul,1}_t$ and $\psi^{\textmul,2}_t$
            have the same truth values at the outgoing neighbors of $v$
            as their counterparts in the proof of Lemma~\ref{lemma:undec_ogSMMP_1}.
            The remaining argument therefore follows that proof, establishing $(\cG_\varepsilon, v) \models \varphi^\textmul_t$.

        \item \itemtitle{Additional conjunct}
            By construction, every outgoing neighbor of $v$ has exactly one incoming neighbor, namely $v$.
            Hence,
            \begin{equation*}
                (\cG_\varepsilon, v) \models
                \forall^\modalout
                \left(
                    \atomterm{\modalinc}{\top} = 1
                \right).
            \end{equation*}
    \end{compactitem}

    Thus, $v$ satisfies every conjunct of $\Psi^\blSMMP_\varepsilon$,
    and hence $(\cG_\varepsilon, v) \models \Psi^\blSMMP_\varepsilon$.
\end{proof}

For the converse direction, we first show that
the additional conjunct propagates the values of $\termass{t}$ from the root to its outgoing neighbors.
\begin{lemma}\label{lemma:undec_blSMMP_propagate}
    Let $(\cG, v)$ be a pointed structure.
    If $(\cG, v) \models \Psi^\blSMMP_\varepsilon$,
    then, for every outgoing neighbor $u$ of $v$
    and every $1 \le t \le n$,
    \begin{equation*}
        \interp{\atomterm{\modalinc}{\top} \concat \termass{t}}{\cG}{u}
        \ =\ 
        \interp{\termass{t}}{\cG}{v}.
    \end{equation*}
\end{lemma}

\begin{proof}
    By the final conjunct of $\Psi^\blSMMP_\varepsilon$,
    every outgoing neighbor $u$ of $v$ has exactly one incoming neighbor.
    Since $v$ is an incoming neighbor of $u$, it follows that $\nbr{\inc}(u) = \set{v}$.
    Hence, by the definition of interpretation,
    \begin{equation*}
        \interp{\atomterm{\modalinc}{\top} \concat \termass{t}}{\cG}{u}
        \ =\ 
        \sum_{w \in \nbr{\inc}(u)} \interp{\termass{t}}{\cG}{w}
        \ =\ 
        \interp{\termass{t}}{\cG}{v}.
    \end{equation*}
\end{proof}

Combining Lemma~\ref{lemma:undec_blSMMP_propagate} with an argument similar to Lemma~\ref{lemma:undec_ogSMMP_mul},
we obtain the following property of the multiplication constraints.
\begin{lemma}\label{lemma:undec_blSMMP_mul}
    Let $(\cG, v)$ be a pointed structure.
    If $(\cG, v) \models \Psi^\blSMMP_\varepsilon$,
    then, for every multiplication constraint $1 \le t \le m^\textmul$
    and every outgoing neighbor $u$ of $v$,
    \begin{equation*}
        \interp{\termmul{t}}{\cG}{u}
        \ =\ 
        \interp{\psi^{\textmul, 2}_t}{\cG}{u} \cdot \interp{\termass{t_3}}{\cG}{v}.
    \end{equation*}
\end{lemma}

\begin{proof}
    Fix $1 \le t \le m^\textmul$.
    Since $(\cG, v) \models \Psi^\blSMMP_\varepsilon$,
    every outgoing neighbor $u$ of $v$ satisfies $\psi^{\textmul, 1}_t$.
    Thus,
    \begin{equation*}
        \interp{\termmul{t}}{\cG}{u}
        \ =\ 0
        \quad\text{or}\quad
        \interp{\termmul{t}}{\cG}{u}
        \ =\ 
        \interp{\atomterm{\modalinc}{\top} \concat \termass{t_3}}{\cG}{u}.
    \end{equation*}

    By Lemma~\ref{lemma:undec_blSMMP_propagate},
    the latter expression equals $\interp{\termass{t_3}}{\cG}{v}$.
    Moreover, $\psi^{\textmul, 2}_t$ holds at $u$ exactly when the latter equality holds.
    Therefore,
    \begin{equation*}
        \interp{\termmul{t}}{\cG}{u}
        \ =\ 
        \interp{\psi^{\textmul, 2}_t}{\cG}{u} \cdot \interp{\termass{t_3}}{\cG}{v}.
    \end{equation*}
\end{proof}

Using Lemma~\ref{lemma:undec_blSMMP_mul},
the remaining argument follows the proof of Lemma~\ref{lemma:undec_ogSMMP_2},
yielding the following result.
\begin{lemma} \label{lemma:undec_blSMMP_2}
    If the formula $\Psi^\blSMMP_\varepsilon$ is satisfiable,
    then the simple equation system $\varepsilon$ is solvable.
\end{lemma}

Combining Lemmas~\ref{lemma:undec_blSMMP_1} and~\ref{lemma:undec_blSMMP_2},
we complete the proof of the second part of Theorem~\ref{thm:undec}.

\newpage 
\section{Proof of Lemma \ref{lemma:unravelling}: unravelling preserves the logic}

Recall from the body that Lemma \ref{lemma:unravelling} dealt with preservation of the logic under unravelling:

\restatelemma{\unravelling}

\begin{lemma}\label{lemma:tree}
    Let $\cG$ be a tree structure, and $v$ be a vertex of $\cG$.
    Let $\cG'$ be the subtree of $\cG$ rooted at $v$.
    Then, for every $\olMMP$ expression $\alpha$,
    $\interp{\alpha}{\cG}{v} = \interp{\alpha}{\cG'}{v}$.
\end{lemma}

\begin{proof}
    If $v$ is the root of $\cG$, then $\cG' = \cG$, and the result is immediate.

    Otherwise, let $u$ be the parent of $v$.
    The subtree $\cG'$ is connected to the remaining part of $\cG$ only by the edge from $u$ to $v$.
    Since $\alpha$ is outgoing and local,
    its interpretation at $v$ depends only on the vertices reachable from $v$ by outgoing edges.
    All such vertices and their labels are preserved in $\cG'$.
    Hence, $\interp{\alpha}{\cG}{v} = \interp{\alpha}{\cG'}{v}$.
\end{proof}

We are now ready to prove Lemma~\ref{lemma:unravelling}.

\begin{proof}
    We prove the lemma by simultaneous structural induction on formulas and terms.

    \myparagraph{Induction on formulas}
    The cases of the truth constant, atomic formulas, negation, and conjunction are straightforward.
    We therefore consider only tests.
    \begin{compactitem}
        \item \itemtitle{Test}
            Suppose that $\varphi := (T \ge 0)$.
            By the definition of modal depth, $\mdepth{T} = \mdepth{\varphi} \le \ell$.
            Hence, by the induction hypothesis,
            \begin{equation*}
                \interp{T}{\cG}{v}
                \ =\ 
                \interp{T}{\urv{\ell}{\cG}{v}}{v_r}.
            \end{equation*}
            By the definition of interpretation,
            \begin{equation*}
                \interp{\varphi}{\cG}{v}
                \ =\ 
                \unitp{\interp{T}{\cG}{v}}
                \ =\ 
                \unitp{
                    \interp{T}{\urv{\ell}{\cG}{v}}{v_r}
                }
                \ =\ 
                \interp{\varphi}{\urv{\ell}{\cG}{v}}{v_r}.
            \end{equation*}
    \end{compactitem}

    \myparagraph{Induction on terms}
    The cases of constant terms, constant multiplication, and summation are straightforward.
    We therefore consider only walk concatenation.

        We first consider the outgoing modality.
            Suppose that $T := \atomterm{\modalout}{\varphi} \concat T'$.
            By the definition of modal depth,
            \begin{equation*}
                \mdepth{\varphi}, \mdepth{T'}
                \ \le\ 
                \mdepth{T} - 1
                \ \le\ 
                \ell - 1.
            \end{equation*}

            For every outgoing neighbor $u \in \nbr{\modalout}(v)$,
            let $u_r$ denote the root of the copy of $\urv{\ell - 1}{\cG}{u}$ in $\urv{\ell}{\cG}{v}$.
            By the induction hypothesis,
            \begin{equation*}
                \interp{\varphi}{\cG}{u}
                \ =\ 
                \interp{\varphi}{
                    \urv{\ell - 1}{\cG}{u}
                }{u_r}
                \quad\text{and}\quad
                \interp{T'}{\cG}{u}
                \ =\ 
                \interp{T'}{
                    \urv{\ell - 1}{\cG}{u}
                }{u_r}.
            \end{equation*}

            By Lemma~\ref{lemma:tree},
            since $\varphi$ and $T'$ are outgoing-only and local,
            their interpretations at $u_r$ are unaffected by the edge from $v_r$ to $u_r$.
            Consequently,
            \begin{equation*}
                \interp{\varphi}{\cG}{u}
                \ =\ 
                \interp{\varphi}{
                    \urv{\ell}{\cG}{v}
                }{u_r}
                \quad\text{and}\quad
                \interp{T'}{\cG}{u}
                \ =\ 
                \interp{T'}{
                    \urv{\ell}{\cG}{v}
                }{u_r}.
            \end{equation*}

            By construction, the outgoing neighbors of $v_r$ are in one-to-one correspondence
            with the outgoing neighbors of $v$.
            Therefore, by the definition of interpretation,
            \begin{equation*}
                \begin{aligned}
                    \interp{T}{\cG}{v}
                    \ =\ &
                    \sum_{u \in \nbr{\modalout}(v)}
                    \interp{\varphi}{\cG}{u} \cdot \interp{T'}{\cG}{u} \\
                    \ =\ &
                    \sum_{u \in \nbr{\modalout}(v)}
                    \interp{\varphi}{
                        \urv{\ell}{\cG}{v}
                    }{u_r}
                    \cdot
                    \interp{T'}{
                        \urv{\ell}{\cG}{v}
                    }{u_r}
                    \ =\ 
                    \interp{T}{
                        \urv{\ell}{\cG}{v}
                    }{v_r}.
                \end{aligned}
            \end{equation*}
            Thus, the claimed equality holds for $T$.

For $T := \atomterm{\modalself}{\varphi} \concat T'$, the
interpretation is the product of the values of $\varphi$ and $T'$ at the current vertex. Both operands
have smaller modal depth, so the induction hypothesis applies to the same $\ell$-unraveling.
Multiplying their preserved values proves the required equality.
            

    This completes the simultaneous induction.
\end{proof}

\newpage 
\section{Proof of Theorem~\ref{thm:nexp_olMMP}: satisfiability for outgoing-only local-summation $\cH$-GNN  is in $\nexp$, via $\olMMP$} \label{appx:nexp_olMMP}

Recall our main complexity bound from the body, Theorem \ref{thm:nexp_olMMP}:

\nexpolMMP*

In the body we derived complexity bounds for GNNs from this result: see 
Corollary~\ref{corollary:nexp_all}.

Recall that given an expression $\psi$, we fix an enumeration of all distinct subformulas and subterms of $\psi$ as $\alpha_1, \ldots, \alpha_L$. We also assume that the enumeration is topological: if one expression appears as a proper subexpression of another, it appears
earlier in the order.
Fixing such an enumeration, in the body we derived the notion of $\psi$-profile:
\restatedef{\psiprofile} 

Note that the second part can be restated as saying that  $\vecidx{\bfb}{i} = D_\psi  \cdot \interp{\alpha_{j_2}}{\cG}{v}$ when the test holds at a node $v$,
and is zero otherwise.


We begin by defining formulas that encode some simple relationships between variables representing each subexpression.
\begin{definition}[$\Phi_i(\bfx, \bfy, \bfy')$]
    For each $1 \le i \le L$, we define an $\epastar$ formula $\Phi_i(\bfx, \bfy, \bfy')$,
    where $\bfx, \bfy, \bfy'$ have dimension $L$.
    \begin{equation*}
        \Phi_i(\bfx, \bfy, \bfy')
        \ :=\ 
        \begin{dcases}
            (\bfx_i = 1),
            &\text{if $\alpha_i := \top$} \\
            \bool{\bfx_i},
            &\text{if $\alpha_i := U_j$} \\
            \bool{\bfx_i} \land (\bfx_i = 1 - \bfx_j),
            &\text{if $\alpha_i := \neg \alpha_j$} \\
            \bool{\bfx_i} \land (((\bfx_{j_1} = 1) \land (\bfx_{j_2} = 1)) \leftrightarrow (\bfx_i = 1)),
            &\text{if $\alpha_i := \alpha_{j_1} \land \alpha_{j_2}$} \\
            \bool{\bfx_i} \land ((\bfx_j \ge 0) \leftrightarrow (\bfx_i = 1)),
            &\text{if $\alpha_i := \alpha_{j} \ge 0$} \\
            (\bfx_i = D_\psi c),
            &\text{if $\alpha_i := c$} \\
            (\bfx_i = c \cdot \bfx_j),
            &\text{if $\alpha_i := c \cdot \alpha_j $} \\
            (\bfx_i = \bfx_{j_1} + \bfx_{j_2}),
            &\text{if $\alpha_i := \alpha_{j_1} + \alpha_{j_2}$} \\
            (\bfx_i = \bfy_i) \land \prodd{\bfx_i, \bfx_{j_1}, \bfx_{j_2}},
            &\text{if $\alpha_i := \atomterm{\modalself}{\alpha_{j_1}} \concat \alpha_{j_2}$} \\
            (\bfx_i = \bfy'_i) \land \prodd{\bfy_i, \bfx_{j_1}, \bfx_{j_2}},
            &\text{if $\alpha_i := \atomterm{\modalout}{\alpha_{j_1}} \concat \alpha_{j_2}$}.
        \end{dcases}
    \end{equation*}
    Here,
    \begin{equation*}
        \begin{aligned}
            \bool{x}
            \ :=\ & 
            (x = 0) \lor (x = 1) \\
            \prodd{x, y, z}
            \ :=\ &
            ((y = 0) \to (x = 0)) \land ((y = 1) \to (x = z)).
        \end{aligned}
    \end{equation*}
    $D_\psi$ is the constant obtained by applying Lemma~\ref{lemma:common_denominator} to $\psi$.
\end{definition}

\begin{definition}[$\Psi_\ell(\bfx, \bfy)$] \label{def:psiell} 
    For each $\ell \in \bbN$, we define the $\epastar$ formula $\Psi_\ell(\bfx, \bfy)$ inductively.

    For the base case, let
    \begin{equation*}
        \Psi_0(\bfx, \bfy)
        \ :=\ 
        \bigwedge_{i\in\intsinterval{L}} \Phi_i(\bfx, \bfy, \bfzero).
    \end{equation*}

    For the inductive step $\ell\ge 1$, we define
    \begin{equation*}
        \Psi_\ell(\bfx, \bfy)
        \ :=\ 
        \exists \bfx'\ \bfy'\ 
       [ \mstar{
            \Psi_{\ell-1}(\bfx', \bfy')
        }
        \land
        \bigwedge_{i \in \intsinterval{L}} \Phi_i(\bfx, \bfy, \bfy')]
    \end{equation*}
\end{definition}

Note that the size of $\Psi_\ell(\bfx, \bfy)$ is $O(\ell \cdot L \cdot \log(M))$ = $O(\abs{\varphi}^2)$,
where $M$ is the maximum absolute value of coefficients,
and the star depth of $\Psi_\ell(\bfx, \bfy)$ is $\ell$.


It is clear that $\Psi_\ell(\bfx, \bfy)$ above can be constructed in  polynomial time in the size of $\psi$ and $\ell$.
The correctness of it is given in the following lemma:
\begin{lemma}
Let $\Psi_\ell(\bfx, \bfy)$ be as in Definition \ref{def:psiell}.
    For every $\ell \in \bbN$ and every $(\bfa, \bfb) \in \bbZ^L \times \bbZ^L$,
    the following are equivalent:
    \begin{inparaenum}
        \item
            $\Psi_\ell(\bfa, \bfb)$ holds.
        \item
            There exists a tree $\cG$ of depth at most $\ell$, with root $v$,
            such that $(\bfa, \bfb)$ is the $\psi$-profile of $(\cG, v)$.
    \end{inparaenum}
\end{lemma}


\begin{proof}
    We prove both directions by induction on $\ell$.

    \itemtitle{(i) $\Longrightarrow$ (ii)}
    For the base case $\ell = 0$,
    suppose that $\Psi_0(\bfa, \bfb)$ holds.
    We construct a structure $\cG$ consisting of a single vertex $v$.
    For each unary predicate $U_j$ occurring in $\psi$,
    let $i$ be its index in the enumeration,
    so that $\alpha_i := U_j$.
    We let $v$ satisfy $U_j$ if and only if $\vecidx{\bfa}{i} = 1$.

    We show, by induction on $i$, that for every $1 \le i \le L$, 
    \begin{equation*}
         s_i \cdot \interp{\alpha_i}{\cG}{v}
        \ =\ 
       \vecidx{\bfa}{i}.
    \end{equation*}
    Since $\Psi_0(\bfa, \bfb)$ holds,
    for every $1 \le i \le L$,
    the corresponding local constraints $\Phi_i(\bfa, \bfb, \bfzero)$ hold.
    \begin{compactitem}
        \item \itemtitle{Truth constant}
            If $\alpha_i := \top$, then $\vecidx{\bfa}{i} = 1 = \interp{\top}{\cG}{v}$.

        \item \itemtitle{Atomic formulas}
            If $\alpha_i := U_j$, it follows directly from the construction of $\cG$ that $\vecidx{\bfa}{i} = \interp{U_j}{\cG}{v}$.

        \item \itemtitle{Negation}
            Suppose that $\alpha_i := \neg\alpha_j$.
            By the induction hypothesis,
            \begin{equation*}
                \vecidx{\bfa}{i}
                \ =\ 
                1 - \vecidx{\bfa}{j}
                \ =\ 
                1 - \interp{\alpha_j}{\cG}{v}
                \ =\ 
                \interp{\alpha_i}{\cG}{v}.
            \end{equation*}

        \item \itemtitle{Conjunction}
            Suppose that $\alpha_i := \alpha_{j_1}\land\alpha_{j_2}$.
            By the corresponding constraint and the induction hypothesis,
            if $\vecidx{\bfa}{j_1} = \vecidx{\bfa}{j_2} = 1$, then $\vecidx{\bfa}{i} = 1$.
            Otherwise, at least one of $\vecidx{\bfa}{j_1}$ and $\vecidx{\bfa}{j_2}$ is $0$, so $\vecidx{\bfa}{i} = 0$.
            In both cases, by the induction hypothesis, it holds that
            \begin{equation*}
                \vecidx{\bfa}{i}
                \ =\ 
                \vecidx{\bfa}{j_1} \cdot \vecidx{\bfa}{j_2}
                \ =\ 
                \interp{\alpha_{j_1}}{\cG}{v} \cdot \interp{\alpha_{j_2}}{\cG}{v}
                \ =\ 
                \interp{\alpha_i}{\cG}{v}.
            \end{equation*}

        \item \itemtitle{Test}
            Suppose that $\alpha_i := (\alpha_j \ge 0)$.
            By the corresponding constraint and the induction hypothesis,
            if $\vecidx{\bfa}{j} \ge 0$, then $\vecidx{\bfa}{i} = 1$.
            Otherwise, if $\vecidx{\bfa}{j} < 0$, then $\vecidx{\bfa}{i} = 0$.
            In both cases, by the induction hypothesis, it holds that
            \begin{equation*}
                \vecidx{\bfa}{i}
                \ =\ 
                \unitp{\vecidx{\bfa}{j}}
                \ =\ 
                \unitp{D_\psi \cdot \interp{\alpha_j}{\cG}{v}}
                \ =\ 
                \interp{\alpha_i}{\cG}{v}.
            \end{equation*}

        \item \itemtitle{Constant terms}
            If $\alpha_i := c$, then $\vecidx{\bfa}{i} = D_\psi \cdot c = D_\psi \cdot \interp{\alpha_i}{\cG}{v}$.
            Note that by Lemma~\ref{lemma:common_denominator}, $D_\psi \cdot \interp{\alpha_i}{\cG}{v}$ is an integer.

        \item \itemtitle{Constant multiplication}
            Suppose that $\alpha_i := c \cdot \alpha_j$.
            By the corresponding formula and the induction hypothesis,
            \begin{equation*}
                \vecidx{\bfa}{i}
                \ =\ 
                c \cdot \vecidx{\bfa}{j}
                \ =\ 
                c \cdot D_\psi \cdot \interp{\alpha_j}{\cG}{v}
                \ =\ 
                D_\psi \cdot \interp{\alpha_i}{\cG}{v}.
            \end{equation*}

        \item \itemtitle{Summation}
            Suppose that $\alpha_i := \alpha_{j_1} + \alpha_{j_2}$.
            By the corresponding formula and the induction hypothesis,
            \begin{equation*}
                \vecidx{\bfa}{i}
                \ =\ 
                \vecidx{\bfa}{j_1} + \vecidx{\bfa}{j_2}
                \ =\ 
                D_\psi \cdot \interp{\alpha_{j_1}}{\cG}{v}
                +
                D_\psi \cdot \interp{\alpha_{j_2}}{\cG}{v}
                \ =\ 
                D_\psi \cdot \interp{\alpha_i}{\cG}{v}.
            \end{equation*}

\item \itemtitle{Walk concatenation}
Let $\vecidx{\bfa}{i}$ and $\vecidx{\bfb}{i}$ denote the two coordinates of the vectors. Suppose $\alpha_i$ =
$\atomterm{\Delta}{\alpha_{j_1}}{\concat \alpha_{j_2}}$. In either modality, the corresponding constraint implies, by the inner induction
hypothesis:
\[
\vecidx{\bfb}{i} = \vecidx{\bfa}{j_1} \cdot \vecidx{\bfa}{j_2} = D_\psi \cdot \interp{\alpha_{j_1}}{\cG}{v} \cdot \interp{\alpha_{j_2}}{\cG}{v}
\]

 For the self modality,
the local constraint gives $\vecidx{\bfa}{i}=\vecidx{\bfb}{i}$ which is exactly $D_\psi \cdot \interp{\alpha_i}{\cG}{v}$.  For the outgoing modality, the local constraint
gives $\vecidx{\bfa}{i}=0$, since $\bfy' = 0$ in $\Psi_0$. The vertex $v$ has no outgoing neighbors, so again 
$\vecidx{a}{i}= D_\psi \cdot \interp{\alpha_i}{\cG}{v}$.
This establishes both required profile identities.
%

    \end{compactitem}
    Therefore $(\bfa, \bfb)$ is the $\psi$-profile of $(\cG, v)$.
    This completes the base case of this direction.

    For the induction step $1 \le \ell$,
    suppose that $\Psi_\ell(\bfa, \bfb)$ holds.
    By the definition of $\Psi_\ell$ and the semantics of the Kleene star,
    there exists $\bfa'_1, \ldots, \bfa'_k$ and $\bfb'_1, \ldots, \bfb'_k$,
    letting $\bfb' := \sum_{t \in \intsinterval{k}} \bfb'_t$,
    such that for $1 \le t \le k$, $\Psi_{\ell - 1}(\bfa'_t, \bfb'_t)$ holds,
    and for $1 \le i \le L$, $\Phi_i(\bfa, \bfb, \bfb')$ holds.

    By the induction hypothesis,
    for each $1 \le t\le k$,
    there exists a tree $\cG'_t$ of depth at most $\ell - 1$, with root $u_t$,
    such that $(\bfa'_t, \bfb'_t)$ is the $\psi$-profile of $(\cG'_t, u_t)$.

    We construct $\cG$ by taking a fresh root $v$ and the disjoint union of the trees $\cG'_t$,
    and adding edges from $v$ to each $u_t$.
    For each unary predicate $U_j$ occurring in $\psi$, let $i$ be its index in the enumeration,
    so that $\alpha_i = U_j$.
    We let $v$ satisfy $U_j$ if and only if $\vecidx{\bfa}{i} = 1$.
    By construction, $\cG$ is a tree of depth at most $\ell$.

    We show that $(\bfa, \bfb)$ is the $\psi$-profile of $(\cG, v)$.
    The identities for the truth constant, atomic formulas, Boolean connectives, tests,
    constant terms, constant multiplication, and summation follow by structural induction from the corresponding constraints directly.
    We therefore focus on walk concatenation.

    Suppose that $\alpha_i := \atomterm{\modalout}{\alpha_{j_1}} \concat \alpha_{j_2}$.
    Since $\Phi_i(\bfa, \bfb, \bfb')$ holds, we have
    \begin{equation*}
        \vecidx{\bfa}{i}
        \ =\ 
        \sum_{t \in \intsinterval{k}} (\bfb'_t)_i.
    \end{equation*}
    Hence, by the induction hypothesis, we have
    \begin{equation*}
        \begin{aligned}
            \vecidx{\bfa}{i}
            \ =\ &
            D_\psi \cdot \sum_{t \in \intsinterval{k}} \interp{\alpha_{j_1}}{\cG'_t}{u_t} \cdot \interp{\alpha_{j_2}}{\cG'_t}{u_t} \\
            \ =\ &
            D_\psi \cdot \sum_{t \in \intsinterval{k}} \interp{\alpha_{j_1}}{\cG}{u_t} \cdot \interp{\alpha_{j_2}}{\cG}{u_t}
            \ =\ 
            D_\psi \cdot \sum_{u \in \nbr{\out}(v)} \interp{\alpha_{j_1}}{\cG}{u} \cdot \interp{\alpha_{j_2}}{\cG}{u}
            \ =\ 
            D_\psi \cdot \interp{\alpha_i}{\cG}{v}.
        \end{aligned}
    \end{equation*}
    where the second equality follows from Lemma~\ref{lemma:tree}.
    Thus, $(\bfa, \bfb)$ is the $\psi$-profile of $(\cG, v)$.

    \itemtitle{(ii) $\Longrightarrow$ (i)}
    For the base case $\ell = 0$,
    suppose that $\cG$ is a tree of depth $0$ with root $v$,
    and that $(\bfa, \bfb)$ is the $\psi$-profile of $(\cG, v)$.
    Since $\cG$ consists of a single vertex, all outgoing walk concatenations have interpretation $0$.
    By the definition of $\psi$-profile and the definition of interpretation,
    each constraint $\Phi_i(\bfa, \bfb, \bfzero)$ holds.
    Hence $\Psi_0(\bfa, \bfb)$ holds.
    This completes the base case.

    For the induction step $1 \le \ell$,
    suppose that $\cG$ is a tree of depth at most $\ell$, with root $v$,
    and that $(\bfa, \bfb)$ is the $\psi$-profile of $(\cG, v)$.

    Let $u_1, \ldots, u_k$ be the outgoing neighbors of $v$,
    and for each $1 \le t \le k$,
    let $\cG'_t$ be the subtree rooted at $u_t$.
    Since $\cG$ has depth at most $\ell$,
    each $\cG'_t$ has depth at most $\ell-1$.

    Let $(\bfa'_t, \bfb'_t)$ be the $\psi$-profile of $(\cG'_t, u_t)$.
    Let $\bfb' := \sum_{t \in \intsinterval{k}}\bfb'_t$ and define $\bfa'$ analogously.
    By the induction hypothesis, for every $1 \le t \le k$, $\Psi_{\ell - 1}(\bfa'_t, \bfb'_t)$ holds.

    It suffices to verify that for $1 \le i \le L$, $\Phi_i(\bfa, \bfb, \bfb')$ holds.
    The cases other than walk concatenation follow directly
    from the definition of $\psi$-profiles and the definition of interpretation.

For every walk concatenation, the profile
definition gives $\vecidx{\bfb}{i} = \vecidx{\bfa}{j_1}\vecidx{\bfa}{j_2}$. The filter coordinate $\vecidx{a}{j_1}$ corresponds to a  Boolean. Thus $PROD(\vecidx{\bfb}{i}, \vecidx{\bfa}{j_1}, \vecidx{\bfa}{j_2})$ holds.
For the self  modality we conclude that $\vecidx{\bfa}{i} = \vecidx{\bfb}{i}$ by the semantics, so 
$PROD(\vecidx{\bfa}{i}, \vecidx{\bfa}{j_1}, \vecidx{\bfa}{j_2})$
 holds as well. For the outgoing modality it
remains to show $\vecidx{\bfa}{i}= \vecidx{\bfb'}{i}$.

    Suppose that $\alpha_i := \atomterm{\modalout}{\alpha_{j_1}} \concat \alpha_{j_2}$.
    By the definition of $\psi$-profiles and the interpretation of walk concatenation,
    \begin{equation*}
        \begin{aligned}
            \vecidx{\bfa}{i}
            \ =\ 
            D_\psi \cdot \interp{\alpha_i}{\cG}{v}
            \ =\ &
            \sum_{t \in \intsinterval{k}} D_\psi \cdot \interp{\alpha_{j_1}}{\cG}{u_t} \cdot \interp{\alpha_{j_2}}{\cG}{u_t} \\
            \ =\ &
            \sum_{t \in \intsinterval{k}} D_\psi \cdot \interp{\alpha_{j_1}}{\cG'_t}{u_t} \cdot \interp{\alpha_{j_2}}{\cG'_t}{u_t}
            \ =\ 
            \sum_{t \in \intsinterval{k}} \vecidx{\bfb'_t}{i}
            \ =\ 
            \vecidx{\bfb'}{i},
        \end{aligned}
    \end{equation*}
    where the third equality follows from Lemma~\ref{lemma:tree}.

    Consequently, all local constraints hold.
    By the semantics of the Kleene star, we conclude that $\Psi_\ell(\bfa, \bfb)$ holds.

    This completes the inductive step and the proof.
\end{proof}

\begin{lemma}
    Let $\psi$ be an $\olMMP$ formula with modal depth $\ell$,
    and let $i$ be its index in the enumeration, so that $\alpha_i = \psi$.
    Then $\psi$ is satisfiable if and only if the following $\epastar$ formula is satisfiable:
    \begin{equation*}
        \Theta_\psi
        \ :=\ 
        \exists \bfx\ \bfy\ [(\bfx_i = 1) \land \Psi_\ell(\bfx, \bfy)].
    \end{equation*}
\end{lemma}

\begin{proof}
    Suppose that $\psi$ is satisfiable. By Corollary~\ref{cor:tree_model},
    there exists a tree $\cG$ of depth at most $\ell$, with root $v$,
    such that $(\cG, v) \models \psi$.
    Let $(\bfa, \bfb)$ be the $\psi$-profile of $(\cG, v)$.
    By Lemma~\ref{lemma:invariant_psi_profile}, $\Psi_\ell(\bfa, \bfb)$ holds.
    Moreover, since $\alpha_i = \psi$ and $(\cG, v) \models \psi$, we have
    \begin{equation*}
        \vecidx{\bfa}{i}
        \ =\ 
        \interp{\psi}{\cG}{v}
        \ =\ 1.
    \end{equation*}
    Thus, $(\bfa, \bfb)$ witnesses the satisfiability of $\Theta_\psi$.

    Conversely, suppose that $\Theta_\psi$ is satisfiable.
    Then there exist $\bfa, \bfb \in \bbZ^L$ such that $\Psi_\ell(\bfa, \bfb)$ holds and $\vecidx{\bfa}{i} = 1$.
    By Lemma~\ref{lemma:invariant_psi_profile},
    there exists a tree $\cG$ of depth at most $\ell$, with root $v$,
    such that $(\bfa, \bfb)$ is the $\psi$-profile of $(\cG, v)$.
    Hence,
    \begin{equation*}
        \interp{\psi}{\cG}{v}
        \ =\ a_i
        \ =\ 1.
    \end{equation*}
    Therefore, $(\cG, v) \models \psi$, and $\psi$ is satisfiable.
\end{proof}

Note that $\Theta_\psi$ can be constructed in time polynomial in the size of $\psi$,
and its star height is bounded by the modal depth of $\psi$.
Applying Theorem~\ref{thm:epastar} completes the proof of Theorem~\ref{thm:nexp_olMMP}.

\newpage
\section{Proof of Theorem \ref{thm:nexp_hard_olSMMP}: $\nexp$ hardness of satisfiability for $\olSMMP$} \label{appx:nexphard}
We recall the $\nexp$-hardness result from the body:

\nexphardolsmmp*

Above we refer to modal depth as in Definition \ref{def:sizeunitcosthopmodaldepth}.

Let $\Psi(\bfx)$ be a quantifier-free $\epastar$ formula in the normal form with star height $L$.
That is $\Psi(\bfx) := \Psi_L(\bfx)$,
where $\Psi_\ell(\bfx)$ is defined recursively by
\begin{equation*}
    \Psi_\ell(\bfx)
    \ :=\ 
    \begin{dcases}
        \Phi_0(\bfx),                                        &\text{if $\ell = 0$} \\
        \Phi_\ell(\bfx) \land \mstar{\Psi_{\ell - 1}(\bfx)}, &\text{if $1 \le \ell \le L$},
    \end{dcases}
\end{equation*}
and each $\Phi_\ell(\bfx)$ is a quantifier-free and star-free formula.
Let $n$ be the dimension of $\bfx$.

We first define $\olSMMP$ terms $\termstar{\ell}{i}$ and formula $\varphi_\ell$,
over the vocabulary with $2n$ unary predicates $U^+_1, \ldots U^+_n, U^-_1, \ldots U^-_n$, inductively:
\begin{definition}[$\termstar{\ell}{i}$ and $\varphi_\ell$]
    For $1 \le i \le n$,
    we define
    \begin{equation*}
        \termstar{\ell}{i}
        \ :=\ 
        \begin{dcases}
            \atomterm{\modalout}{U^+_i} - \atomterm{\modalout}{U^-_i}, &\text{if $\ell = 0$} \\
            \atomterm{\modalout}{\top} \concat \termstar{\ell - 1}{i}, &\text{if $1 \le \ell \le L$}.
        \end{dcases}
    \end{equation*}

    Next, for $0 \le \ell \le L$, we define the translation $\transp{\ell}{\cdot}$ from quantifier-free and star-free $\epastar$ formulas to $\olMMP$ formulas inductively 
    \begin{equation*}
        \begin{aligned}
            \transp{\ell}{\bfA \bfx \ge \bfb}
            \ :=\ &
            \bigwedge_{i \in \intsinterval{m}}
            \left(
                \sum_{j \in \intsinterval{n}} \matidx{\bfA}{i}{j} \cdot \termstar{\ell}{j} \ge \vecidx{\bfb}{i}
            \right) \\
            \transp{\ell}{\Theta_1(\bfx) \land \Theta_2(\bfx)}
            \ :=\ &
            \transp{\ell}{\Theta_1(\bfx)} \land \transp{\ell}{\Theta_2(\bfx)} \\
            \transp{\ell}{\Theta_1(\bfx) \lor \Theta_2(\bfx)}
            \ :=\ &
            \transp{\ell}{\Theta_1(\bfx)} \lor \transp{\ell}{\Theta_2(\bfx)} \\
        \end{aligned}
    \end{equation*}

    Finally, $\varphi_\ell$ is defined as
    \begin{equation*}
        \varphi_\ell
        \ :=\ 
        \begin{dcases}
            \transp{0}{\Phi_0(\bfx)},                                                &\text{if $\ell = 0$} \\
            \transp{\ell}{\Phi_\ell(\bfx)} \land \forall^\modalout \varphi_{\ell-1}, &\text{if $1 \le \ell \le L$}.
        \end{dcases}
    \end{equation*}

    Note that $\varphi_\ell$ has modal depth  $\ell + 1$, according to Definition \ref{def:sizeunitcosthopmodaldepth}.
\end{definition}

\begin{lemma} \label{lemma:invariant_star_free}
    For every pointed structure $(\cG, v)$ and $0 \le \ell \le L$,
    define $\bfa \in \bbZ^n$ by $\vecidx{\bfa}{i} := \interp{\termstar{\ell}{i}}{\cG}{v}$
    for every $1 \le i \le n$.
    Then, for every quantifier-free and star-free $\epastar$ formula $\Theta(\bfx)$,
    \begin{equation*}
        \text{$\Theta(\bfa)$ holds}
        \quad\text{if and only if}\quad
        (\cG, v) \models \transp{\ell}{\Theta(\bfx)}.
    \end{equation*}
\end{lemma}

\begin{proof}
    We prove the equivalence by structural induction on $\Theta(\bfx)$.
    \begin{compactitem}
        \item \itemtitle{Linear inequality}
            Suppose that $\Theta(\bfx) := (\bfA\bfx \ge \bfb)$,
            where $\bfA \in \bbZ^{m \times n}$ and $\bfb \in \bbZ^m$.

            By the assumption on $\bfa$, for every $1 \le i \le m$, we have
            \begin{equation*}
                \sum_{j \in \intsinterval{n}} \matidx{\bfA}{i}{j} \vecidx{\bfa}{j} \ge \vecidx{\bfb}{i}
                \quad\text{if and only if}\quad
                \sum_{j \in \intsinterval{n}} \matidx{\bfA}{i}{j} \interp{\termstar{\ell}{j}}{\cG}{v} \ge \vecidx{\bfb}{i}
            \end{equation*}
            Hence, by the definition of the translation,
            $\Theta(\bfa)$ holds if and only if
            $(\cG, v) \models \transp{\ell}{\Theta(\bfx)}$.

        \item \itemtitle{Conjunction}
            Suppose that $\Theta(\bfx) := \Theta_1(\bfx) \land \Theta_2(\bfx)$.
            By the induction hypothesis,
            \begin{equation*}
                \begin{aligned}
                    \text{$\Theta(\bfa)$ holds}
                    \quad\Longleftrightarrow&\quad
                    \text{$\Theta_1(\bfa)$ and $\Theta_2(\bfa)$ hold} \\
                    \quad\Longleftrightarrow&\quad
                    \text{$(\cG, v) \models \transp{\ell}{\Theta_1(\bfx)}$ and $(\cG, v) \models \transp{\ell}{\Theta_2(\bfx)}$} \\
                    \quad\Longleftrightarrow&\quad
                    (\cG, v) \models \transp{\ell}{\Theta(\bfx)}.
                \end{aligned}
            \end{equation*}

        \item \itemtitle{Disjunction}
            The argument is analogous to the conjunction case.
    \end{compactitem}

    This completes the structural induction.
\end{proof}

\begin{lemma} \label{lemma:invariant_trans_nexp_hard}
    For every $0 \le \ell \le L$ and every $\bfa \in \bbZ^n$, the following are equivalent.
    \begin{enumerate}[(I)]
        \item
            $\Psi_\ell(\bfa)$ holds

        \item
            There exists a tree structure $\cG$ with root $v$
            such that $(\cG, v) \models \varphi_\ell$ and
            for every $1 \le i \le n$, $\interp{\termstar{\ell}{i}}{\cG}{v} = \vecidx{\bfa}{i}$
    \end{enumerate}
\end{lemma}

\begin{proof}
    We prove both directions by induction on $\ell$.

    \itemtitle{(I) $\Longrightarrow$ (II)}
    For the base case, $\ell = 0$,
    suppose that $\Psi_0(\bfa) = \Phi_0(\bfa)$ holds.
    We construct a tree $\cG$ as follows.
    Let $v$ be a fresh vertex satisfying no unary predicates.
    For each $1 \le i \le n$, if $\vecidx{\bfa}{i} \ge 0$,
    we introduce $\vecidx{\bfa}{i}$ vertices satisfying $U^+_i$;
    otherwise, we introduce $\abs{\vecidx{\bfa}{i}}$ vertices satisfying $U^-_i$.
    In either case, we add an edge from $v$ to each newly introduced vertex.
    No other vertices or edges are introduced.

    By construction, for every $1 \le i \le n$,
    \begin{equation*}
        \interp{\termstar{0}{i}}{\cG}{v}
        \ =\ 
        \interp{\atomterm{\modalout}{U^+_i}}{\cG}{v} - \interp{\atomterm{\modalout}{U^-_i}}{\cG}{v}
        \ =\ 
        \vecidx{\bfa}{i}.
    \end{equation*}
    Moreover, since $\varphi_0 := \transp{0}{\Phi_0(\bfx)}$ and $\Phi_0(\bfa)$ holds,
    Lemma~\ref{lemma:invariant_star_free} implies that $(\cG, v) \models \varphi_0$.
    Thus, the claimed property holds for $\ell = 0$.

    For the induction step $1 \le \ell \le L$,
    suppose that $\Psi_\ell(\bfa)$ holds.
    By the semantics of the Kleene star,
    there exist $\bfb_1, \ldots, \bfb_k \in \bbZ^n$
    such that $\sum_{t \in \intsinterval{k}} \bfb_t = \bfa$ and
    for every $1 \le t \le k$,
    $\Psi_{\ell - 1}(\bfb_t)$ holds

    By the induction hypothesis, for each $1 \le t \le k$,
    there exists a tree $\cG_t$ with root $u_t$ such that
    \begin{equation*}
        (\cG_t, u_t) \models \varphi_{\ell - 1}
    \end{equation*}
    and for every $1 \le i \le n$,
    \begin{equation*}
        \interp{\termstar{\ell - 1}{i}}{\cG_t}{u_t}
        \ =\ 
        \vecidx{\bfb_t}{i}.
    \end{equation*}

    We construct $\cG$ by taking a fresh root $v$ satisfying no unary predicates,
    together with disjoint copies of the trees $\cG_t$,
    and adding an edge from $v$ to each $u_t$.
    No other vertices or edges are introduced.

    We verify that $(\cG, v)$ satisfies the required properties.
    For every $1 \le i \le n$,
    by the definition of interpretation and Lemma~\ref{lemma:tree}, we have
    \begin{equation*}
        \interp{\termstar{\ell}{i}}{\cG}{v}
        \ =\ 
        \interp{\atomterm{\modalout}{\top} \concat \termstar{\ell - 1}{i}}{\cG}{v}
        \ =\ 
        \sum_{t \in \intsinterval{k}} \interp{\termstar{\ell - 1}{i}}{\cG}{u_t}
        \ =\ 
        \sum_{t \in \intsinterval{k}} \interp{\termstar{\ell - 1}{i}}{\cG_t}{u_t}
        \ =\ 
        \sum_{t \in \intsinterval{k}} \vecidx{\bfb_t}{i}
        \ =\ 
        \vecidx{\bfa}{i}
    \end{equation*}

    Moreover,
    since $\Psi_\ell(\bfa)$ holds,
    $\Phi_\ell(\bfa)$ holds.
    Lemma~\ref{lemma:invariant_star_free} implies that
    \begin{equation*}
        (\cG, v) \models \transp{\ell}{\Phi_\ell(\bfx)}.
    \end{equation*}
    By the induction hypothesis,
    for every $1 \le t \le k$,
    $(\cG_t, u_t) \models \varphi_{\ell - 1}$.
    Since $\varphi_{\ell - 1}$ is outgoing-only,
    Lemma~\ref{lemma:tree} yields $(\cG, u_t) \models \varphi_{\ell - 1}$.
    Consequently, $(\cG, v) \models \forall^{\modalout}\varphi_{\ell - 1}$.
    Therefore $(\cG, v) \models \varphi_\ell$.

    This completes the inductive step.

    \itemtitle{(II) $\Longrightarrow$ (I)}
    For the base case $\ell = 0$, it is a simple application of Lemma~\ref{lemma:invariant_star_free}.

    For the induction step $1 \le \ell \le L$, suppose that condition~(II) holds.
    Thus, there exists a tree $\cG$ with root $v$ such that
    $(\cG, v) \models \varphi_\ell$ and
    for every $1 \le i \le n$,
    \begin{equation*}
        \vecidx{\bfa}{i}
        \ =\ 
        \interp{\termstar{\ell}{i}}{\cG}{v}.
    \end{equation*}

    By the definition of $\varphi_\ell$,
    we have
    \begin{equation*}
        (\cG, v)
        \models
        \transp{\ell}{\Phi_\ell(\bfx)}
        \land
        \forall^{\modalout}\varphi_{\ell-1}.
    \end{equation*}
    Applying Lemma~\ref{lemma:invariant_star_free}
    to the first conjunct yields $\Phi_\ell(\bfa)$.

    Let $u_1, \ldots, u_k$ be the outgoing neighbors of $v$.
    For each $1 \le t \le k$,
    let $\cG_t$ be the subtree rooted at $u_t$, and define $\bfb_t \in \bbZ^n$ by setting
    \begin{equation*}
        \vecidx{\bfb_t}{i}
        \ :=\ 
        \interp{\termstar{\ell-1}{i}}{\cG_t}{u_t}
    \end{equation*}
    for every $1 \le i \le n$.

    Since $(\cG, v) \models \forall^{\modalout} \varphi_{\ell - 1}$,
    for every $1 \le t \le k$,
    we have $(\cG, u_t) \models \varphi_{\ell - 1}$.
    By Lemma~\ref{lemma:tree}, it holds that
    \begin{equation*}
        (\cG_t, u_t) \models \varphi_{\ell - 1}.
    \end{equation*}
    Hence, by the induction hypothesis,
    for every $1 \le t \le k$,
    $\Psi_{\ell-1}(\bfb_t)$ holds.

    Moreover, by the definition of $\termstar{\ell}{i}$ and Lemma~\ref{lemma:tree},
    \begin{equation*}
        \vecidx{\bfa}{i}
        \ =\ 
        \interp{\termstar{\ell}{i}}{\cG}{v}
        \ =\ 
        \interp{\atomterm{\modalout}{\top} \concat \termstar{\ell - 1}{i}}{\cG}{v}
        \ =\ 
        \sum_{t \in \intsinterval{k}}
        \interp{\termstar{\ell-1}{i}}{\cG}{u_t}
        \ =\ 
        \sum_{t \in \intsinterval{k}}
        \interp{\termstar{\ell-1}{i}}{\cG_t}{u_t}
        \ =\ 
        \sum_{t \in \intsinterval{k}}
        \vecidx{\bfb_t}{i}.
    \end{equation*}
    Thus, $\bfa = \sum_{t \in \intsinterval{k}} \bfb_t$.

    Since $\Psi_{\ell - 1}(\bfb_t)$ holds for $1 \le t \le k$,
    the semantics of the Kleene star imply that
    $\mstar{\Psi_{\ell - 1}(\bfa)}$ holds.
    Together with
   $\Phi_\ell(\bfa)$, this yields  $\Psi_{\ell}(\bfa)$.

    This completes the inductive step.
\end{proof}

We are now ready to prove Theorem~\ref{thm:nexp_hard_olSMMP}:

\begin{proof}
    We reduce from the satisfiability problem for $\epastar$ formulas.
    By Lemma~\ref{lemma:epastar_to_normal_form}, every $\epastar$ formula can be transformed in polynomial time
    into an equisatisfiable quantifier-free $\epastar$ formula $\Psi(\bfx)$ in normal form.
    By Lemma~\ref{lemma:invariant_trans_nexp_hard}, along with Corollary \ref{cor:tree_model},
    we can construct an $\olSMMP$ formula $\varphi_\Psi$
    in polynomial time such that
    $\Psi$ is satisfiable if and only if $\varphi_\Psi$ is satisfiable.

    Since the satisfiability problem for $\epastar$ is $\nexp$-hard by Theorem~\ref{thm:epastar},
    the satisfiability problem for $\olSMMP$ is also $\nexp$-hard.

    Moreover, if $\Psi$ has star height $L$, then $\varphi_\Psi$ has modal depth $L + 1$, again referring to Definition \ref{def:sizeunitcosthopmodaldepth}.
    Thus, formulas of fixed star height are translated into formulas of fixed modal depth.
    Since satisfiability for $\epastar$ formulas of fixed star height is $\np$-hard
    by Theorem~\ref{thm:epastar},
    satisfiability for $\olSMMP$ formulas of fixed modal depth is also $\np$-hard.
\end{proof}

\newpage
\section{Results over undirected structures} \label{app:undirected}

We finally discuss how our results for bidirectional $\bgMMP$ and GNNs over directed structures extend to undirected structures. In particular, this allows application of some of our separation and static analysis results to the query language $\mplang$, since $\mplang$ is defined only in the undirected setting.

The extensions are relatively straightforward:
we merge the incoming and outgoing modalities into a single undirected modality.
We briefly describe the necessary modifications below.

\subsection{$\bgMMP$ and GNNs over undirected graphs}
For undirected graphs, we merge the modalities $\modalout$ and $\modalinc$ into a single modality $\modallocal$.
More precisely, we define $\nbr{\modallocal}(v) := \setc{u \in V}{\cG \models E(v, u)}$.
For the two-sorted syntax of $\bgMMP$ over undirected graphs,
we accordingly allow
$\dir \in \set{\modalself, \modallocal, \modalglobal}$
in walk concatenations.
The interpretation of $\modallocal$ is defined by summing over the undirected neighbors of the current vertex.

For GNNs over undirected graphs, the incoming and outgoing neighborhoods coincide.
Hence, we can combine the corresponding aggregation coefficients by setting
\begin{equation*}
    \coefA{\ell}
    \ :=\ 
    \coefA{\ell}{\out} + \coefA{\ell}{\inc},
\end{equation*}
and similarly for the coefficients used in the hard-gating mechanism:
\begin{equation*}
    \coefAg{\ell}
    \ :=\ 
    \coefAg{\ell}{\out} + \coefAg{\ell}{\inc}.
\end{equation*}
The resulting GNN uses a single local sum-aggregation operation over the undirected neighborhood of each vertex.

\subsection{Expressiveness equivalence results}
The expressiveness equivalence results in Section~\ref{sec:exp_eq} extend directly to undirected graphs.
Indeed, the correspondence between $\modallocal$-walk concatenation in $\bgMMP$ and local sum aggregation in GNNs
follows from the same translation as in Section~\ref{sec:exp_eq},
with the two directional aggregation operations replaced by a single undirected aggregation operation.
Since the underlying graph being undirected does not affect
the activation functions or the hard-gating mechanism,
the equivalence arguments remain unchanged.

\subsection{Expressiveness separation results}
We next discuss how to adapt the separation arguments to undirected graphs.
We focus on the separation between $\bgtrlGNN$ and $\bgtrliGNN$, established via the separation between $\onebgMMP$ and $\bgSMMP$ in Appendix~\ref{appx:sep_onebgMMP_bgSMMP}.
The other separation results in Appendix~\ref{appx:separationalternativeflorisetal} can be adapted analogously.

We use the following property, obtained from
Property~\ref{prop:sep_onebgMMP_bgSMMP}
by replacing outgoing neighborhoods with undirected neighborhoods.
\begin{property}\label{prop:sep_undirected}
    \hfill
    \begin{compactitem}
        \item \itemtitle{Boolean}
            The number of two-hop red neighbors of $v$
            equals the number of two-hop blue neighbors of $v$.
        \item \itemtitle{Numerical}
            The number of two-hop red neighbors of $v$.
    \end{compactitem}
\end{property}

It is straightforward that the Boolean and numerical queries of this property are expressible in $\bgSMMP$.

It remains to show that neither can be expressed in $\onebgMMP$.
For this purpose, we use the undirected version of the $(n_1,n_2)$-bipolar graph.
It consists of a root vertex $v$, two intermediate vertices $u_1$ and $u_2$,
and two families of vertices $w_{t,i}$, for $t \in \set{1, 2}$ and $1 \le i \le n_t$.
The undirected edges are precisely those connecting $v$ to $u_1$ and $u_2$, and $u_t$ to $w_{t, i}$.
The unary predicates on the vertices are inherited from the directed bipolar graph.

In other words, the undirected neighborhood of each vertex
is the union of its incoming and outgoing neighborhoods in the corresponding directed construction.
Since the directed bipolar graph contains no pair of oppositely directed edges between the same two vertices,
this transformation preserves the relevant neighborhood counts.

The proof of the invariant in Lemma~\ref{lemma:invariant_oneblMMP} can then be adapted directly.
In particular, the interpretation of every formula remains constant
at vertices of each type within each rectangle of a suitable finite partition of the parameter space.
Consequently, the same pigeonhole argument establishes that
neither query of Property~\ref{prop:sep_undirected} can be expressed in $\onebgMMP$.

Together with the expressibility of these queries in $\bgSMMP$,
this establishes the corresponding expressive separation for undirected graphs.

\subsection{Satisfiability results}
We show that the satisfiability problem for $\blSMMP$ over undirected graphs is undecidable
by adapting the reduction in Section~\ref{sec:undec_blSMMP} for directed graphs. Note that this implies
undecidability for the variant of $\mplang$ with $\trrelu$ and $\id$ activations, by the effective expressiveness equivalences given earlier.  It also implies undecidability for satisfiability of the corresponding set of GNNs over undirected graphs.
We first recall the main idea of the original construction.

The reduction uses a distinguished vertex $v$ to encode an assignment.
Its outgoing neighbors obtain this assignment through incoming aggregation,
and $v$ subsequently collects the results through outgoing aggregation.
To ensure that each outgoing neighbor of $v$ receives exactly
the assignment encoded at $v$, the construction imposes
\begin{equation*}
    \forall^{\modalout}
    \left(
        \atomterm{\modalinc}{\top}=1
    \right).
\end{equation*}
This guarantees that every outgoing neighbor of $v$ has exactly one incoming neighbor, namely $v$.

This condition cannot be used directly over undirected graphs,
since a neighbor of $v$ may have several neighbors, corresponding to both incoming and outgoing neighbors in the original directed construction.
We therefore replace it with the following condition:
\begin{equation*}
    \left(
        \theta
        \to
        \forall^{\modallocal} \left(\atomterm{\modallocal}{\theta} = 1\right)
    \right)
    \land
    \left(
        \neg\theta
        \to
        \forall^{\modallocal} \left(\atomterm{\modallocal}{\theta} = 0\right)
    \right)
\end{equation*}
where $\theta := \bigvee_{i \in \intsinterval{n}} \termass{i} \ge 1$.
Here, $(\cG,v)\models\theta$ holds if and only if $v$
carries a nontrivial assignment.
The overall formula ensures that if $v$ carries a nontrivial
assignment, then every neighbor $u$ of $v$ has exactly one
neighbor carrying a nontrivial assignment, namely $v$.
Otherwise, if $v$ carries a trivial assignment,
none of its neighbors has a neighbor carrying a nontrivial assignment.

Consequently, when a neighbor $u$ aggregates information from its undirected neighborhood,
it receives exactly the assignment encoded at $v$,
without interference from other vertices carrying nontrivial assignments.

Importantly, the additional condition uses only basic walk concatenation and therefore remains expressible in 
$\blSMMP$.
Thus, replacing the original directed condition with this undirected condition preserves the restriction imposed on the formulas used in the reduction.

The remainder of the reduction can be adapted analogously.
In particular, the outgoing and incoming aggregation steps are replaced by undirected local aggregation,
while the additional condition ensures that the assignment propagation remains correct.

\end{document}